\documentclass[
  aps,
  prx,
  reprint,
  superscriptaddress,
  longbibliography,
  floatfix
]{revtex4-2}

\usepackage[english]{babel}
\usepackage{amsmath,amssymb,mathtools,bm,mathrsfs}
\usepackage{graphicx}
\usepackage{afterpage}
\usepackage{booktabs}
\newlength{\tabw}
\usepackage{microtype}
\usepackage{physics}
\usepackage{xcolor}
\usepackage[
  breaklinks=true,
  colorlinks=true,
  linkcolor=darkgreen,
  citecolor=darkgreen,
  filecolor=darkgreen,
  urlcolor=darkgreen
]{hyperref}

\graphicspath{{./}}

\definecolor{darkgreen}{RGB}{0, 72, 0}

\begin{document}
\title{Genesis of non-Hermitian spectral scaling}
\author{Si-Yu Yuan}
\affiliation{Department of Physics, National University of Singapore, Singapore 117542}

\author{Wen-Tan Xue}
\affiliation{Department of Physics, National University of Singapore, Singapore 117542}

\author{Ching Hua Lee}
\email{phylch@nus.edu.sg}
\affiliation{Department of Physics, National University of Singapore, Singapore 117542}

\date{\today}

\begin{abstract}
Open boundaries can strongly reshape non-Hermitian spectra through the non-Hermitian skin effect.
Non-Bloch band theory predicts the bulk spectrum in the thermodynamic limit (TDL), but gives
no length scale for how a finite chain approaches it, and the convergence is usually assumed
to be monotonic and rapid. We show that large deviations from the TDL predictions naturally arise and can
persist over a wide range of lengths, and trace the genesis of this spectral scaling to the
competition between boundary matching and bulk propagation.
Matching the bulk modes at both boundaries of a multiband chain gives an exact expansion of the
characteristic determinant, whose zeros give the complete spectrum at every length. Each term
pairs a boundary prefactor, which enters once and drops out of the TDL bands, with a bulk
propagation multiplier raised to the chain length. The finite-chain spectrum forms near the
\emph{spectral watershed}, where the largest terms tie in magnitude. A small prefactor on the
term with the largest multiplier delays its dominance in the expansion until a crossover length,
keeping the watershed far from the TDL bands. Such small prefactors commonly emerge in weakly
coupled multiband systems, where the crossover length grows logarithmically as the coupling
vanishes. When the competing terms switch as the chain grows, the spectral loop can even
contract and re-expand, which we call \emph{spectral breathing}.
Away from the bulk spectrum, an isolated zero of the leading-order boundary prefactor acts as a
\emph{spectral sink}. It fixes the limiting edge-state eigenenergy even when edge states are
absent or not yet detached from the bulk spectrum in shorter chains. These length scales bridge
asymptotic theories and real devices, guiding the interpretation and engineering of
boundary-sensitive spectral features in photonic, acoustic, mechanical, and related platforms.
\end{abstract}

\maketitle

\section{Introduction}
\label{sec:introduction}

Non-Hermitian systems can respond strongly to a change of boundary
conditions~\cite{Lee2016nonH,Kim2026DirectGBZ,Koekenbier2026LocalPerturbations,Edvardsson2022Sensitivity,Koch2020Stability,ZhongKimChenLuDingJing2025GreenFunction}.  Opening the boundaries of a periodic lattice can move an
extensive number of eigenvalues and cause bulk eigenstates to accumulate
near a boundary~\cite{xiong2018does,MartinezAlvarez2018Robust,lee2019anatomy,borgnia2020nonH,zhang2022universal,Wang2023GeometryDependent}.
This accumulation, known as the non-Hermitian skin effect (NHSE),
is a manifestation of the system's boundary sensitivity
\cite{HatanoNelson1996Localization,HatanoNelson1997Vortex,
yao2018edge,okuma2020quantum,zhang2022review,OkumaSato2023Review,Ghatak2020ActiveMechanical}.  Its observation in photonic, electrical,
and synthetic lattices has made the spectrum of a finite open sample
an important question for both band theory and experiment
\cite{Xiao2020QuantumDynamics,Helbig2020Topolectrical,
Weidemann2020LightFunneling,Hofmann2020ReciprocalSkin,Liu2021ElectricalCircuit,Liang2022dynamic,Zou2021HybridCircuit,Wang2025CoupledExceptional}.

In one dimension, non-Bloch band theory replaces the conventional Brillouin zone with a
generalized Brillouin zone (GBZ) of complex wavevectors.  Evaluating the bulk dispersion on
the GBZ gives the open-boundary bulk spectrum in the thermodynamic limit (TDL), and the GBZ
also sets the skin localization length
\cite{yokomizo2019non,YokomizoMurakami2020PTEP,yang2020nonhermitian,fu2023anatomy,Ammari2024Foundations}.
The dispersion at complex wavevectors has been measured in photonic and acoustic
lattices~\cite{Yang2026ComplexMomentum,Zhong2026NonBlochSupercells}.  The
complementary amoeba formulation expresses the limiting density of states (DOS) through a
potential in the complex-energy plane \cite{wang2024amoeba,kaneshiro2025symplecticamoeba}.  For a
finite chain, the corresponding spectral potential represents each eigenvalue as a point charge,
giving an electrostatic description of non-Hermitian spectra~\cite{yang2022designing,lin2023topological} [Fig.~\ref{fig:expansion}(a)].

\begin{figure}[!t]
\centering
\includegraphics[width=\columnwidth]{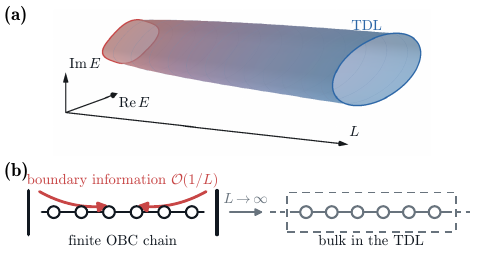}
\caption{
Spectral scaling in an open non-Hermitian chain (schematic).
(a) As the chain grows at fixed hoppings and OBCs, the spectrum changes shape
from the short-chain loop (red) to its TDL form (blue).
At a given energy, the pre-asymptotic regime lasts as long as a non-asymptotic subset
gives the largest term in the characteristic determinant.  A small
boundary prefactor for the asymptotic term can delay its takeover.
(b) Bulk propagation accumulates over $L$ cells, while the boundary
prefactor enters once (red arrows).  Its log magnitude contributes
an $\mathcal{O}(1/L)$ correction to the bulk growth rate per cell.
}
\label{fig:fig1}
\end{figure}

The TDL bands tell us where the bulk spectrum of an open chain ends up, but give no length scale
for how it gets there.  Here spectral scaling refers to how the spectrum changes with
system size at fixed hopping matrices and open boundary conditions (OBCs).
Figure~\ref{fig:fig1}(a) illustrates this evolution from the spectrum of a short chain
(red) to its TDL form (blue).
The length needed to approach the TDL bands is usually assumed to be short. In the Hatano--Nelson chain, every OBC
eigenvalue lies on the TDL band at every length, and non-Bloch band theory is routinely
compared with chains only a few tens of cells long.  Yet in a growing range of models,
boundary sensitivity lets the system size alone reshape the spectrum~\cite{Poddubny2024Mesoscopic}.  Spectral loops contract
or expand over a wide range of lengths [Fig.~\ref{fig:fig1}(a)], a behavior known as
finite-size scaling in non-Hermitian
spectra~\cite{li2020critical,yokomizo2021scaling,qin2023universal,Siu2023TerminalCoupling,Wang2026OnsiteCriticality},
edge states can be absorbed into the bulk~\cite{Yuan2026Endocytosis}, and size-dependent
boundary effects have been observed in nonreciprocal
circuits~\cite{Su2023SizeDependentCircuit,Guo2024ScaleTailoredCircuit} and in
mechanical lattices~\cite{WangChen2025BoundaryAndSize}. Each of these effects
has been analyzed on its own terms. Together they call for a common description of how far a finite-chain spectrum
departs from its TDL form and over what range of lengths.

\begin{figure}[!t]
\centering
\includegraphics[width=\columnwidth]{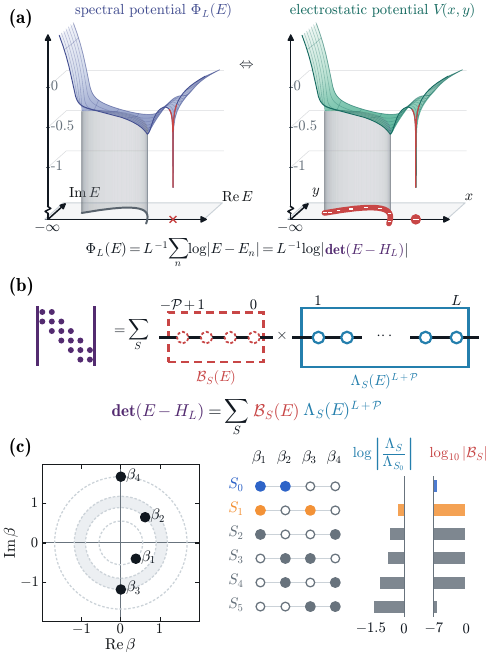}
\caption{
From the spectral potential to the root-subset expansion.
(a) Schematic electrostatic representation of the spectral potential
$\Phi_L(E)$ by $V(x,y)$, with $E=x+iy$
[Eq.~\eqref{eq:spectral-potential}] \cite{yang2022designing}.  In the
electrostatic picture, the isolated eigenvalue (cross) corresponds to a
point charge and the spectral arc (gray) to a line charge.
(b) Each term in Eq.~\eqref{eq:expansion} is the product of a length-independent
boundary prefactor $\mathcal B_S$ (red) and the power $\Lambda_S^{L+\mathcal P}$ of the
propagation multiplier (blue).  Dashed circles mark truncated sites.
(c) Roots and subset contributions for Eq.~\eqref{eq:main_fig1_model} at
$\delta=10^{-3}$ and $E_1=0.5+0.25i$.  Dashed circles indicate root
magnitudes.  The shaded annulus lies between $|\beta_2|$ and $|\beta_3|$ and closes where the GBZ
condition $|\beta_2|=|\beta_3|$ holds.
Each row shows one term.  Filled dots mark the two modes chosen for matching
at the left boundary and open dots mark the two chosen for the right.  The rows $S_0,S_1,\ldots$
are ordered by decreasing $|\Lambda_S|$.  The left and right bars give $\log|\Lambda_S/\Lambda_{S_0}|$
[Eq.~\eqref{eq:main_Lambda_product}] and $\log_{10}|\mathcal B_S|$
[Eq.~\eqref{eq:main-proj-gf}], respectively.  The largest multiplier
belongs to $S_0$ (blue), whose prefactor is $\mathcal{O}(10^{-6})$.
}
\label{fig:expansion}
\end{figure}

The departures can be far larger than one would expect (Appendix~\ref{app:phenomena}).  In a
weakly coupled two-band chain, the spectral loop continues to expand over a range of lengths
set by the interorbital coupling [Fig.~\ref{fig:fig2}(f)].  In a three-band chain [Eq.~\eqref{eq:main-triband-model}],
the largest $|\operatorname{Im}E|$ falls by more than half as the chain grows, taking it
farther from its TDL value before the loop expands again [Fig.~\ref{fig:fig3}(c)].
In another two-band chain [Eq.~\eqref{eq:main_topo_model}], two levels approach a common edge-state energy, yet their
trajectories under a flux cycle are still connected to the bulk in short chains. Such behavior follows from competition among multiple bulk
modes~\cite{meng2025generalized} and appears more generically in higher
dimensions~\cite{zhang2025algebraic,XingXiongHu2026GeometryAdaptive}.
This naturally raises a question: what sets the length scales for these changes, and can we
predict them from the hopping matrices and boundary conditions?

In this work, we answer this question with a unified framework in which boundary matching and
bulk propagation together set these pre-asymptotic length scales.
For a chain with any number of bands and any finite hopping range, an eigenvalue at a trial
energy $E$ requires a nonzero superposition of the bulk modes at $E$ to satisfy both boundary
conditions.  Increasing the system size changes the relative amplitudes and phases with which
these modes reach the opposite boundary, so a superposition that satisfies both conditions at
one length can fail at another.  Exact boundary matching already gives spectral information about finite
systems~\cite{Alase2017,KunstDwivedi2019Transfer,guo2021exact,qin2023universal,Cobanera2017Corner}.  We combine it
with the finite-band Toeplitz determinant identity of Widom and its scalar
antecedents~\cite{BaxterSchmidt1961Toeplitz,Day1975RationalToeplitz,widom1974asymptotic,widom1976asymptotic,bottcher2005banded}
to expand the characteristic determinant $D_L(E)=\det(E-H_L)$ of the $L$-cell open chain,
whose zeros are all its eigenvalues, as an exact sum.  Each term corresponds to one choice of bulk modes for boundary matching:
a subset $S$ for the left boundary conditions [filled dots in Fig.~\ref{fig:expansion}(c)]
and the remaining modes for the right [open dots].  Its boundary prefactor [red in Fig.~\ref{fig:expansion}(b)]
is the determinant of the projected Green's function (proj-GF) for $S$, and the power of the bulk
propagation multiplier [blue] carries all of the term's dependence on $L$. We first developed
a physical interpretation of this expansion in our study of edge-state
endocytosis~\cite{Yuan2026Endocytosis}.  Here the focus moves from a single
edge state to the scaling of the whole spectrum with chain length.

For each nonzero term, propagation repeats the same factor from cell to cell, so its log magnitude
changes linearly with $L$.  The boundary prefactor enters only once, so its contribution per cell
is of order $1/L$ [Fig.~\ref{fig:fig1}(b)].  The GBZ condition and the amoeba potential are both
obtained after $L\to\infty$, so they retain the bulk growth rates
[left bars in Fig.~\ref{fig:expansion}(c)] while the contribution per cell from a
nonzero prefactor [right bars] vanishes. A prefactor zero removes the term at that energy for every $L$.
At finite lengths, however, a small nonzero prefactor can delay the dominance of
the term with the largest propagation rate, and different terms can lead over successive
ranges of $L$.  The pre-asymptotic regime
at a given energy is the range of lengths over which a non-asymptotic subset gives the largest
term [Fig.~\ref{fig:fig1}(a)].  It ends at the last crossover, when the
asymptotic term takes over.  The TDL bands alone give none of these crossover lengths
(Table~\ref{tab:genesis}).

At an eigenvalue, the terms in $D_L(E)$ cancel, so the magnitude of any one term cannot exceed
the sum of the magnitudes of all the others~\cite{Purbhoo2008Lopsidedness}. At fixed $L$, the curves in the complex energy plane where at least two nonzero terms tie
for the largest magnitude form the \emph{spectral watershed} [Fig.~\ref{fig:watershed-3d}(a)].
At each length, the watershed separates regions of the complex energy plane
in which different terms of $D_L(E)$ have the largest magnitude. Following the watershed as
$L$ varies shows where these terms compete and helps explain the pre-asymptotic scaling of the spectral loop in Fig.~\ref{fig:fig1}(a).

The boundary prefactors also tell us when the pre-asymptotic regime lasts long.  A prefactor
becomes small when the bulk modes selected by a term carry too little weight on some of the
orbitals constrained at a boundary.  This arises naturally when a lattice consists of weakly
coupled orbital blocks.  At decoupling, each mode lives on a single block, so a term that draws
too many modes from one block leaves another block underrepresented at the boundary, and its
boundary prefactor vanishes.  When coupling restores the missing orbital components, the prefactor grows from
zero as a power of the coupling, as for the blue term in
Fig.~\ref{fig:expansion}(c).  For any number of blocks and any finite hopping range,
counting the missing orbital directions identifies subsets whose prefactors must vanish at decoupling.
For two blocks, when the coupling restores the missing directions at first order in both
boundary determinants, the count also gives the leading power of the prefactor.
If the competing propagation rates remain separated as the blocks decouple, this power
and the difference of rates together fix the slope of the logarithmic crossover length.
Logarithmic lengths of this kind are known for the critical NHSE~\cite{yokomizo2021scaling,qin2023universal}.
In the coupled Hatano--Nelson chain, exactly evaluated crossover lengths follow the predicted slope.

With more bands or longer hopping ranges, the dominant term can change several times, and terms with intermediate
propagation rates can be skipped because of their prefactors.  As the competing terms change,
the spectral loop can follow a different branch of the watershed and reverse direction.
Its imaginary extent can then move away from its TDL value before approaching it again. We
call this nonmonotonic pre-asymptotic evolution \emph{spectral breathing}.

The expansion also locates edge states. Outside the limiting bulk bands, an isolated zero
of the prefactor of a uniquely leading multiplier attracts finite-chain
eigenvalues~\cite{BerahaKahaneWeiss1975Limits,Sokal2004ChromaticRoots}, which converge to it
exponentially with length. We call such a zero a spectral sink [Fig.~\ref{fig:watershed-3d}(b)].
Such a leading-order prefactor zero follows from the bulk roots and the boundary conditions alone.
Like all finite-chain eigenvalues, edge-state eigenvalues lie close to the watershed.
A ring of the watershed around the sink contracts onto it as the chain grows.
In short chains, the edge levels can be absent before a ring forms around the sink.
While the watershed branch around the sink is still connected to the bulk branch,
the edge levels can remain embedded in the bulk spectrum. In our example, the edge states
separate from the bulk spectrum at a critical system size. At this transition, the spectral
winding under a synthetic flux (the phase of the interorbital coupling) changes from zero
to one between consecutive system sizes.

Section~\ref{sec:key-concepts} reviews boundary matching and the spectral potential, and
Sec.~\ref{sec:subset-expansion} constructs the exact finite-chain spectral equation.
Sections~\ref{sec:finite-geometry} and~\ref{sec:structural-suppression} introduce the spectral
watershed and derive the crossover length and its coupling dependence.
Section~\ref{sec:breathing} follows spectral breathing in a three-band chain, and
Sec.~\ref{sec:delayed-topology} follows the emergence of edge states and the flux winding.  We
conclude in Sec.~\ref{sec:conclusion}.  The appendices give the proofs, extensions to singular
hoppings and root degeneracies, numerical procedures, and model details.

\section{Boundary matching and the spectral potential}
\label{sec:key-concepts}

We first review how boundary matching determines the spectrum of a finite open chain
and how the spectral potential describes the same spectrum in the complex energy plane.
An eigenstate is a superposition of bulk modes at its energy,
growing and decaying alike, with weights fixed by the conditions at both boundaries~\cite{Alase2017,KunstDwivedi2019Transfer,ImuraTakane2019Generalized}.
We illustrate this matching in the Hatano--Nelson chain~\cite{HatanoNelson1996Localization,YokomizoMurakami2020PTEP}.
Chains of different lengths have different numbers of eigenvalues.  The spectral potential
$\Phi_L(E)=L^{-1}\log|D_L(E)|$ lets us compare their spectra at the same energy
$E$~\cite{yang2022designing,xiong2024graph,wang2024amoeba}.  Section~\ref{sec:subset-expansion}
expands $D_L(E)$ to show how boundary matching can delay the approach of $\Phi_L(E)$
to its thermodynamic limit.
We work with invertible longest-range hoppings and
distinct characteristic roots, and Appendix~\ref{app:degree-deficient} treats singular
hoppings and root degeneracies.

\subsection{Matching bulk modes at open boundaries}

To construct an eigenstate under open boundary conditions, we first find
the bulk modes available at a chosen energy.  Consider a one-dimensional
$\mathcal M$-band Bloch Hamiltonian with finite-range hopping,
\begin{equation}
h(\beta)=\sum_{n=-\mathcal P}^{\mathcal Q}a_n\beta^n,
\qquad a_n\in\mathbb C^{\mathcal M\times\mathcal M}.
\label{eq:bloch_h}
\end{equation}
Here $\mathcal M$ is the number of orbitals per cell, which also gives
the number of Bloch bands.  The right and left hopping ranges are
$\mathcal P$ and $\mathcal Q$, respectively.  We write the Bloch factor $\beta=e^{ik}$
with complex wavevector $k$.  The $L$-cell OBC Hamiltonian acts as
$ (H_L\psi)_x=\sum_n a_n\psi_{x+n}$, with $\psi_x=0$ outside
$1\leq x\leq L$.  We initially assume $\mathcal P,\mathcal Q\geq1$ and
$\det a_{-\mathcal P}\det a_{\mathcal Q}\neq0$.  Multiplying
\begin{equation}
\det[E-h(\beta)]=0
\label{eq:char_eq_main}
\end{equation}
by $\beta^p$, where $p=\mathcal M\mathcal P$, clears its
negative powers and gives a polynomial of degree $p+q$, with
$q=\mathcal M\mathcal Q$.  The invertible longest-range hoppings ensure
that its $p+q$ roots are finite and nonzero.
Order them by magnitude, $\lvert\beta_1\rvert\leq\cdots\leq
\lvert\beta_{p+q}\rvert$.  At eigenenergies $E$ of $H_L$, the eigenstate is a superposition of these bulk modes,
\begin{equation}
\psi_x=\sum_{j=1}^{p+q}c_j\beta_j^x u_j.
\label{eq:main-bulk-modes}
\end{equation}
For mode $j$, $u_j$ is the intracell wavefunction satisfying
$[E-h(\beta_j)]u_j=0$, and $c_j$ is the coefficient of that mode in the superposition.  The factor $\beta_j$ multiplies the mode as $x$
increases by one cell.  The left and right boundaries truncate hoppings at the first
$\mathcal P$ and last $\mathcal Q$ cells, respectively
\cite{Alase2017,KunstDwivedi2019Transfer,ImuraTakane2019Generalized,
GohbergLancasterRodman2009MatrixPolynomials}.

The superposition satisfies the bulk recurrence for every choice of $c_j$.
At each boundary, the sum of the omitted hopping terms must vanish, which imposes
constraints on the $c_j$ and admits a nonzero solution precisely at
an eigenvalue.  There are $p=\mathcal M\mathcal P$ amplitudes
on the left truncated sites $x=1-\mathcal P,\ldots,0$ and $q=\mathcal M\mathcal Q$
on the right truncated sites $x=L+1,\ldots,L+\mathcal Q$.  Increasing $L$
changes the propagation between the two boundaries while keeping $p$ and $q$ fixed.

A root with $|\beta_j|>1$ grows in the chosen coordinate direction,
whereas one with $|\beta_j|<1$ decays.  The magnitude $|\beta_j|$ determines
how the amplitude of mode $j$ varies along the chain.  Its coefficient $c_j$
in a finite-chain eigenstate is fixed relative to the other coefficients by
the boundary conditions at both boundaries.  Both types of modes are permitted
on a finite interval.  This is why retaining only the Bloch roots, those with $|\beta_j|=1$, generally does not reconstruct a
finite-chain eigenstate.

For a concrete example, take the one-orbital Hatano--Nelson (HN) chain
$h(\beta)=t_R\beta^{-1}+t_L\beta$, with $t_R,t_L>0$.
The bulk equation is
$E\psi_x=t_R\psi_{x-1}+t_L\psi_{x+1}$, and the two Bloch factors obey
$t_L\beta^2-E\beta+t_R=0$.  The open boundary conditions require
$\psi_0=\psi_{L+1}=0$.  For distinct roots the first condition
sets $c_2=-c_1$, and the second gives
\begin{equation}
\psi_x=c_1(\beta_1^x-\beta_2^x),\qquad
\left(\frac{\beta_1}{\beta_2}\right)^{L+1}=1.
\label{eq:hn_open_quantization}
\end{equation}
For this chain, the boundary conditions therefore fix $\beta_1/\beta_2$
to be an $(L+1)$th root of unity, so the two roots have equal magnitudes
and their relative phase is quantized.  Since $\beta_1\beta_2=t_R/t_L$, their common
magnitude is $\sqrt{t_R/t_L}$.  The resulting standing wave has an
exponential envelope concentrated near the right edge for $t_R>t_L$
and near the left edge for $t_R<t_L$.  This elementary NHSE example
shows how the boundary conditions determine both the spectral condition and the
spatial envelope \cite{HatanoNelson1996Localization,YokomizoMurakami2020PTEP}.

\subsection{The spectral potential and its thermodynamic limit}

Boundary matching determines the eigenvalues at a chosen length.  Comparing
different lengths also requires a description that accommodates changes
in both their number and positions.  The determinant $D_L(E)=\det(E-H_L)$ retains all finite-chain
eigenvalues, counted with their algebraic multiplicities.  If $E_n$ are the $L\mathcal M$ OBC eigenvalues
of $H_L$, the spectral potential of the $L$-cell chain is
\begin{equation}
\Phi_L(E)=\frac1L\log|D_L(E)|
=\frac1L\sum_{n=1}^{L\mathcal M}\log|E-E_n|.
\label{eq:spectral-potential}
\end{equation}
Its Laplacian gives the DOS,
$(2\pi)^{-1}\nabla_E^2\Phi_L=L^{-1}\sum_n\delta^{(2)}(E-E_n)$.
Writing $E=x+iy$, we can read $V(x,y)=\Phi_L(E)$ as an electrostatic potential on
the energy plane [Fig.~\ref{fig:expansion}(a)].  In Poisson's equation
$-\nabla^2 V=2\pi\rho_{\mathrm{el}}$, each eigenvalue acts as a point charge of
$-1/L$~\cite{yang2022designing,xiong2024graph,wang2024amoeba}.  Its weight in the DOS
is $1/L$, so the total spectral weight per cell is $\mathcal M$ at every length.

In the TDL, the potential keeps the bulk DOS but loses isolated
edge-state eigenenergies.  A finite number of edge states carries total weight
of order $1/L$, which disappears from the DOS as the
chain grows.  The limiting bulk DOS therefore does not tell us whether,
or at what chain length, an edge-state energy becomes distinguishable
from the bulk spectrum.  For the finite-chain problem we keep $D_L$ itself, whose
zeros give every eigenvalue.  Its exact decomposition in the next section
will identify the boundary information that is lost when only the potential
in the TDL is retained.  In the coupled Hatano--Nelson chain at $E_1$, the spectral potential stays below its
TDL value while an asymptotically subleading term dominates [Fig.~\ref{fig:fig2}(g)].

\section{Root-subset expansion of the finite-chain determinant}
\label{sec:subset-expansion}

What the TDL discards can govern a chain over a long range of lengths.  A small boundary prefactor can delay the dominance of the term with the largest
propagation multiplier.  In weakly coupled systems, this crossover length can grow
logarithmically as the coupling vanishes
(Secs.~\ref{sec:finite-geometry} and~\ref{sec:structural-suppression}).  As the competing terms change with length,
a spectral loop can contract and then re-expand
(Sec.~\ref{sec:breathing}).  In a bulk gap where one propagation multiplier is uniquely leading, an isolated zero
of its prefactor fixes the limiting edge-state eigenenergy (Sec.~\ref{sec:delayed-topology}).

We now write an exact finite-chain spectral equation that separates
bulk propagation from the matching of bulk modes at the two boundaries,
and thus keeps everything the TDL discards.
The identity itself goes back to Widom and its scalar
antecedents~\cite{BaxterSchmidt1961Toeplitz,Day1975RationalToeplitz,widom1974asymptotic,widom1976asymptotic},
and we introduced the physical reading of its terms used here in
Ref.~\cite{Yuan2026Endocytosis}, which followed a single edge state.
Here we use the same expansion to trace spectral scaling to the competition between
boundary prefactors and bulk propagation.
The equation expresses $D_L$ as a sum over choices of bulk
roots, called root subsets.  After explaining these choices, their
prefactors, and their thermodynamic limit, we use chains with one and two orbitals per cell to show
how small boundary prefactors change the length dependence.

\begin{figure*}[!bt]
\centering
\includegraphics[width=0.75\textwidth]{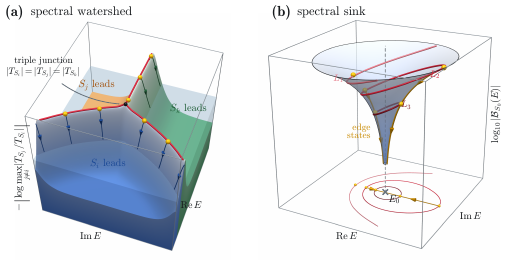}
\caption{
Spectral watershed and spectral sink.
(a) Height $-|\log\max_{j\neq i}|T_{S_j}/T_{S_i}||$
[Eq.~\eqref{eq:height_expand}] of the cHN chain [Eq.~\eqref{eq:main_fig1_model},
$\delta=10^{-3}$] at $L=50$ near the triple junction on the real axis in
Fig.~\ref{fig:watershed}(a2).  The height is obtained at each energy $E$ by choosing any $S_i$ with
$|T_{S_i}|=\max_S|T_S|$ and taking the maximum over the remaining terms in the numerator.
Colors identify the term of largest magnitude in each basin.  Along the red crest
between two basins, their leading terms have equal magnitude [Eq.~\eqref{eq:main-weighted-gbz}],
so the height reaches its maximum value of zero.  Water fills the basins up to $-\log[\binom{p+q}{p}-1]$.
Arrows sketch paths of opposite phase for the two competing terms as they descend from the crests.
Yellow spheres are exact eigenvalues.  The vertical scale is compressed away from the crests and the surface is smoothed.
(b) $\log_{10}|\mathcal B_{S_0}(E)|$ [Eq.~\eqref{eq:main-proj-gf}] of the two-band chain of Eq.~\eqref{eq:main_topo_model}
near its double zero $E_0=1/3$.  Red curves show the watershed $|T_{S_0}|=|T_{S_1}|$
[Eq.~\eqref{eq:main-weighted-gbz} with $S_0=\{1,2\}$ and $S_1=\{1,3\}$] at
$L_1=30$, $L_2=34$, and $L_3=40$, with their projections below.
The curve is open at $L_1$ and closes around $E_0$ from $L_2$ on.
Yellow spheres mark the edge-state eigenvalues, which approach $E_0$ (dashed line)
along the real-axis profile (gold) as the ring contracts.
}
\label{fig:watershed-3d}
\end{figure*}

\subsection{Exact expansion over root subsets}
\label{sec:expansion-identity}

Since the hopping from $y$ to $x$ depends only on $y-x$, open chains of different
lengths are finite sections of the same block-Toeplitz matrix with symbol $h(\beta)$
[Eq.~\eqref{eq:bloch_h}].  For a chain of length $L$,
$H_L=\mathcal T_L[h(\beta)]=(a_{y-x})_{x,y=1}^{L}$, so
$D_L(E)=\det\mathcal T_L[E-h(\beta)]$.

At fixed complex energy $E$, solve the characteristic equation
Eq.~\eqref{eq:char_eq_main} and order its $p+q$ roots by magnitude.  A root
subset $S\subset\{1,\ldots,p+q\}$ is an unordered choice of exactly
$p$ roots. The boundary matrix collects the coefficients of the bulk modes in the
left and right boundary equations, with one column per mode. Expanding its
determinant along the $p=\mathcal M\mathcal P$ left-boundary rows selects $p$
columns for the left boundary and the remaining $q$ for the right.  Each subset
$S$ of left-boundary columns labels one term in the determinant expansion.
The finite-chain eigenstate is constructed from the full set of $p+q$ bulk
modes as in Eq.~\eqref{eq:main-bulk-modes}.  With the normalization $D_L(E)=\det(E-H_L)$,
the expansion reads
\begin{equation}
\begin{aligned}
D_L(E)&=\sum_{|S|=p}T_S(E,L),\qquad L\geq1,\\
T_S(E,L)&\coloneqq\mathcal B_S(E)\Lambda_S(E)^{L+\mathcal P}.
\end{aligned}
\label{eq:expansion}
\end{equation}
Here the boundary prefactor $\mathcal B_S$ is the determinant of the
proj-GF on the $\mathcal P$-cell boundary strip,
\begin{equation}
\mathcal B_S(E)=\det\left[\frac{1}{2\pi i}\oint_{\Gamma_S}
\beta^{\mu-\nu}\bigl(E-h(\beta)\bigr)^{-1}\frac{d\beta}{\beta}
\right]_{\mu,\nu=0}^{\mathcal P-1},
\label{eq:main-proj-gf}
\end{equation}
where $\mu$ and $\nu$ label the cells of the strip and the
counterclockwise contour $\Gamma_S$ encloses the origin and exactly the
roots in $S$.  The propagation multiplier for the same subset is
\begin{equation}
\Lambda_S(E)=(-1)^p\det[-a_{-\mathcal P}]
\prod_{s\in S}\beta_s(E)^{-1}.
\label{eq:main_Lambda_product}
\end{equation}
At each energy we label the subsets $S_0,S_1,\ldots$ by decreasing $|\Lambda_S|$.
When $|\beta_p|<|\beta_{p+1}|$, the $p$ roots of smallest magnitude form the
unique subset with the largest $|\Lambda_S|$, namely $S_0=\{1,\ldots,p\}$.
Together these expressions give every term of Eq.~\eqref{eq:expansion} from $h(\beta)$.
Appendix~\ref{app:finite-section} derives the normalization and the proj-GF formula.
The boundary prefactor $\mathcal B_S$ vanishes if the modes in $S$ give linearly
dependent columns at the left boundary or the remaining modes give linearly dependent
columns at the right boundary. At fixed $E$, each term obeys
$T_S(E,L+1)=\Lambda_S(E)T_S(E,L)$, while the boundary prefactor enters only
once [Fig.~\ref{fig:expansion}(b)].  Computed once from the bulk
roots at each energy, the prefactors and multipliers give $D_L(E)$ at
every length.  At fixed $E$, a nonzero prefactor contributes
$L^{-1}\log|\mathcal B_S|$ to the log magnitude per cell.  This contribution vanishes
as $L\to\infty$, whereas a zero of $\mathcal B_S$ removes the term at that energy.  The delays, the breathing, and the late emergence of edge states found
below all come from what this limit discards.

Expanding along the left-boundary rows selects the columns indexed by $S$
from those rows and the complementary columns from the right-boundary rows.
Their two minors give $\mathcal B_S$ up to a nonzero factor independent of $L$,
\begin{equation}
\mathcal B_S(E)\propto\det\mathcal L_S\,\det\mathcal R_{S^c}.
\label{eq:boundary-weight-two-ends}
\end{equation}
With $x=1-\mathcal P$ as the reference site, the mode with intracell wavefunction $u_j$
takes the form $\beta_j^{x+\mathcal P-1}u_j$.
Evaluating the modes in $S$ on the left truncated sites $x=1-\mathcal P,\ldots,0$
gives $\mathcal L_S\coloneqq[\beta_j^r u_j]_{0\le r<\mathcal P,\;j\in S}$, one column per mode.
On the right truncated sites $x=L+1,\ldots,L+\mathcal Q$, the powers of $\beta_j$
start at $L+\mathcal P$.  Factoring $\beta_j^{L+\mathcal P}$ out of each column $j\in S^c$ leaves
$\mathcal R_{S^c}\coloneqq[\beta_j^r u_j]_{0\le r<\mathcal Q,\;j\in S^c}$.

For example, in a nearest-neighbor chain with two orbitals per cell,
both orbital amplitudes must vanish at $x=0$ and at $x=L+1$.
For $S=\{1,3\}$, the left boundary columns are $u_1,u_3$.
After factoring out propagation, the right boundary columns are $u_2,u_4$.
Thus
\begin{equation}
\mathcal B_{\{1,3\}}(E)\propto
\det[\,u_1\;\;u_3\,]\,\det[\,u_2\;\;u_4\,].
\label{eq:two-orbital-boundary-pair}
\end{equation}
If the two columns in either determinant are proportional, that determinant vanishes.
This particular term then makes no contribution to $D_L(E)$ at any length.

\subsection{The thermodynamic limit of the expansion}
\label{sec:expansion-tdl}

In the TDL, the expansion reduces to the two
standard descriptions.  A uniquely leading multiplier with a nonzero
prefactor determines the limiting spectral potential
$\Phi_\infty(E)=\lim_{L\to\infty}\Phi_L(E)$ away from the bulk bands.
This potential has the Ronkin representation of the amoeba formulation
\cite{wang2024amoeba}: an angular average of
$\log|\det[E-h(\beta)]|$, minimized over the radius of $\beta$.
Generic competition of equal-magnitude leading multipliers recovers the
GBZ condition $|\beta_p|=|\beta_{p+1}|$ \cite{yokomizo2019non}.  The
prefactors matter in two further cases: an isolated prefactor zero can
select an edge-state eigenenergy~\cite{KoekenbierSchulzBaldes2024Transfer}, and if the prefactor of the largest multiplier vanishes
identically, the surviving terms determine the limit. The exact sum
retains every prefactor and phase at finite length. For scalar banded Toeplitz matrices,
eigenvalue asymptotics describe the approach to the limiting bands near simple points~\cite{Bogoya2025SimplePoints,Bogoya2025Tetradiagonal}.
Appendix~\ref{app:envelope} gives the controlled asymptotic correction
and the Ronkin/GBZ reduction, and Sec.~\ref{sec:delayed-topology} treats
isolated edge states.  Table~\ref{tab:genesis} summarizes how each spectral
feature depends on length and what survives in the TDL.

\subsection{Prototypical examples}
\label{sec:expansion-examples}

We can now check the expansion against the HN boundary condition derived
in Sec.~\ref{sec:key-concepts}.  Here $p=q=1$, so there are
two one-root subsets.  For these two terms,
$\Lambda_{\{j\}}=t_R/\beta_j$ and
$\mathcal B_{\{1\}}=-\mathcal B_{\{2\}}
=[t_R(\beta_1^{-1}-\beta_2^{-1})]^{-1}$.
Substitution into the expansion yields
\begin{equation}
D_L(E)=t_R^L
\frac{\beta_1^{-(L+1)}-\beta_2^{-(L+1)}}
{\beta_1^{-1}-\beta_2^{-1}}.
\label{eq:scalar-two-subsets}
\end{equation}
At $L=1$ this gives $D_1(E)=E$, checking the normalization.
Its zeros require
$(\beta_1/\beta_2)^{L+1}=1$.  Together with
$\beta_1\beta_2=t_R/t_L$, this recovers
$E_n=2\sqrt{t_Rt_L}\cos[n\pi/(L+1)]$, $n=1,\ldots,L$
\cite{HatanoNelson1996Localization,YokomizoMurakami2020PTEP,Noschese2013Tridiagonal}.
This reproduces the standing-wave condition for open boundaries.  Because the two
prefactors have equal magnitudes, cancellation requires equal root
magnitudes, while relative phases quantize the energies.  Increasing $L$ fills the same real band more densely.
For a wider class of scalar chains with real OBC spectra, finite-size quantization on the GBZ
also determines how the eigenvalues sample the limiting band~\cite{DeBruijnHiltunen2026FiniteToeplitz}.

\begin{table*}[tbp]
\caption{Spectral scaling from the root-subset expansion,
Eq.~\eqref{eq:expansion}.  At fixed $E$, each term depends on $L$ through $\Lambda_S^{L+\mathcal P}$.
When $|\beta_p|<|\beta_{p+1}|$ and $\mathcal B_{S_0}\ne0$, $L^\ast_{\rm last}$ is the length
beyond which $T_{S_0}$ has the largest magnitude.  Here
$\rho<1$ bounds $|\Lambda_S/\Lambda_{S_0}|$ for $S\neq S_0$ near the prefactor
zero, and $m$ is its multiplicity.}
\label{tab:genesis}
\setlength{\tabcolsep}{6pt}
\setlength{\tabw}{\dimexpr\textwidth-4\tabcolsep\relax}
\begin{tabular}{@{}p{0.195\tabw}p{0.395\tabw}p{0.41\tabw}@{}}
\toprule
 & Finite length $L$ & Thermodynamic limit (existing theories)\tabularnewline
\midrule
Bulk spectrum & near the spectral watershed, where at least two terms tie for the largest magnitude: $-\bigl|\log\max_{j\ne i}|T_{S_j}/T_{S_i}|\bigr|=0$ for a largest nonzero term $T_{S_i}$ [Fig.~\ref{fig:watershed-3d}(a), Sec.~\ref{sec:finite-geometry}] & limiting bulk branch of the watershed, the non-Bloch bands $|\beta_p|=|\beta_{p+1}|$ (Sec.~\ref{sec:subset-expansion})\tabularnewline
Spectral potential & when one term $T_S$ dominates the sum, $\Phi_L(E)\simeq L^{-1}\log|T_S|$ (Sec.~\ref{sec:finite-geometry}) & away from the spectrum, Ronkin minimum $\log|\Lambda_{S_0}|$ where $\mathcal B_{S_0}\not\equiv0$ (Sec.~\ref{sec:subset-expansion})\tabularnewline
Edge states & converge to a spectral sink, an isolated zero of $\mathcal B_{S_0}$, as $\mathcal O(\rho^{L/m})$ [Fig.~\ref{fig:watershed-3d}(b), Sec.~\ref{sec:delayed-topology}], while an edge state supported by a zero of a subleading $\mathcal B_S$ can merge into the bulk spectrum as $L$ grows (endocytosis)~\cite{Yuan2026Endocytosis} & isolated zeros of $\mathcal B_{S_0}$ (Sec.~\ref{sec:delayed-topology})\tabularnewline
Growth with $L$ & tracking the watershed as $L$ increases identifies which terms compete and where the spectrum can expand or contract (Secs.~\ref{sec:finite-geometry} and~\ref{sec:breathing}) & ---\tabularnewline
Asymptotic dominance & a small $|\mathcal B_{S_0}|$ can delay the dominance of $T_{S_0}$ to $L^\ast_{\rm last}$, which can grow logarithmically as the orbital blocks decouple [Eq.~\eqref{eq:main-structural-delay}] & ---\tabularnewline
\bottomrule
\end{tabular}
\end{table*}

Adding an orbital illustrates how boundary prefactors enter a multiband
expansion.  Consider a chain with two orbitals per unit cell.  At zero
interorbital coupling, hopping between like orbitals in neighboring cells
gives two independent Hatano--Nelson chains.  The coupled Hatano--Nelson (cHN) model,
of the type used to study the critical NHSE
\cite{li2020critical,qin2023universal,RafiUlIslam2022CriticalHybridization}, is
\begin{equation}
h(\beta)=
\begin{pmatrix}
\frac12+\frac12\beta+\beta^{-1}&\delta\\
\delta&-\frac12+\beta+\frac12\beta^{-1}
\end{pmatrix}.
\label{eq:main_fig1_model}
\end{equation}
The diagonal entries have onsite shifts $\pm1/2$ and opposite hopping
asymmetries, and $\delta$ couples the orbitals in each cell.
There are four characteristic roots, with $p=q=2$, and six ways to select
the two roots in $S$. Each subset has multiplier
$\Lambda_S=1/(2\prod_{s\in S}\beta_s)$.  At $\delta=0$, each mode has amplitude on
only one orbital.  If $S$ contains both modes of one orbital,
$S^c$ contains both modes of the other.  The two columns are then
proportional at each boundary, so $\mathcal B_S=0$.  The four subsets
with one root from each orbital survive, as one can also see by
multiplying the two independent scalar HN determinants.

Weak coupling restores the two missing terms with small prefactors.
At $\delta=10^{-3}$ and $E_1=0.5+0.25i$, the larger boundary prefactor
favors $\{1,3\}$ at short lengths.  As $L$ increases, $\{1,2\}$ overtakes
it because its propagation multiplier has larger magnitude.
Appendix~\ref{app:chn-coefficients} lists all six prefactor magnitudes.
Section~\ref{sec:finite-geometry} determines the crossover length, and
Sec.~\ref{sec:structural-suppression} supplies further details on how the prefactor of
$\{1,2\}$ scales with $\delta$ as the orbitals approach the decoupling limit.

Figure~\ref{fig:expansion}(c) shows all six choices for the cHN chain at this energy,
ranked by $|\Lambda_S|$.
In the complex $\beta$ plane, whose dashed circles mark the root magnitudes, $S_0=\{1,2\}$
contains the two smallest-magnitude roots, and $S_1=\{1,3\}$ exchanges
$\beta_2$ for $\beta_3$ across the shaded annulus, so $|\Lambda_{S_1}/\Lambda_{S_0}|=|\beta_2/\beta_3|$.
On the TDL bands, the GBZ condition $|\beta_2|=|\beta_3|$ closes the annulus, and these two
multipliers have equal magnitudes.
All four modes remain in the complete boundary problem.  The zeros of
the complex sum give the eigenvalues, and the log magnitude of that
sum per cell gives $\Phi_L(E)$ [Eq.~\eqref{eq:spectral-potential}].

Figure~\ref{fig:expansion}(c) illustrates why the term with the largest
multiplier can remain small over a range of lengths.  In each row, the
left bar gives $\log|\Lambda_S/\Lambda_{S_0}|$ and the right bar
$\log_{10}|\mathcal B_S|$.  At the energy shown, the $S_0$ row (blue) has
the largest multiplier, but its prefactor bar shows a magnitude
$\mathcal{O}(10^{-6})$, whereas $S_1$ (orange) has an $\mathcal{O}(1)$
prefactor.  Increasing $L$ favors $S_0$
relative to $S_1$ at a rate given by the logarithmic width of the annulus,
$\log|\beta_3/\beta_2|\approx0.28$ per cell, but at short lengths the larger boundary prefactor of
$S_1$ still gives it the larger contribution.  At fixed $E$ we can thus
follow the crossover by comparing term magnitudes as $L$ increases.
To find an eigenvalue at fixed $L$, we vary $E$ until the complex terms
cancel.

\section{Delayed convergence and the spectral watershed}
\label{sec:finite-geometry}

To see what delays the approach to the TDL spectrum, we compare how the magnitudes of
the determinant terms change with chain length. For each nonzero term in
Eq.~\eqref{eq:expansion}, $\log|T_S|=\log|\mathcal B_S|+(L+\mathcal P)\log|\Lambda_S|$
is linear in $L$ [Fig.~\ref{fig:fig2}(d),(h)].  A small boundary prefactor can suppress
the term with the largest $|\Lambda_S|$ in short chains.  The length at which its line
overtakes the last competing line gives the crossover to asymptotic dominance.  In the coupled Hatano--Nelson chain, the spectral
loop grows outward along contours of equal crossover length [Fig.~\ref{fig:fig2}(f)].  A second
chain with equally weak coupling, but no small prefactor, converges directly
[Fig.~\ref{fig:fig2}(b)].

\subsection{Subset competition and the spectral watershed}
\label{sec:hull-control}

\begin{figure}
\centering
\includegraphics[width=\columnwidth]{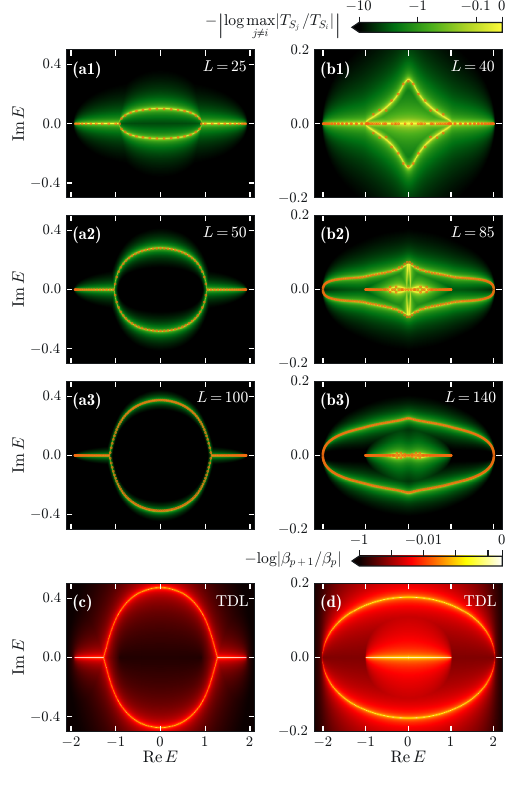}
\caption{Spectral watershed at three lengths and in the TDL.
In (a1)--(a3) and (b1)--(b3), choose at each $(E,L)$ any $S_i$ with $|T_{S_i}|=\max_S|T_S|$.
The height $-\bigl|\log\max_{j\ne i}|T_{S_j}/T_{S_i}|\bigr|$
[Eq.~\eqref{eq:height_expand}] reaches its maximum of zero (yellow) where the two
largest magnitudes are equal. Darker colors indicate a larger ratio between them.  Orange rings mark OBC eigenvalues.
(a1)--(a3) cHN chain [Eq.~\eqref{eq:main_fig1_model}, $\delta=10^{-3}$]
at $L=25,50,100$.  (b1)--(b3) Three-band chain [Eq.~\eqref{eq:main-triband-model},
parameters of Fig.~\ref{fig:fig3}] at $L=40,85,140$.
(c),(d) TDL height $-\log|\beta_{p+1}/\beta_p|$ [Eq.~\eqref{eq:height_gbz}]
for the cHN and three-band chains, respectively, evaluated from the bulk roots at each energy. The non-Bloch bands
$|\beta_p|=|\beta_{p+1}|$ appear white.}
\label{fig:watershed}
\end{figure}

To identify the largest determinant term at each length, we compare
the logarithmic magnitudes of all terms at fixed $E$,
\begin{equation}
\mathcal H_S(E,L)\coloneqq\log|\mathcal B_S(E)|
+(L+\mathcal P)\log|\Lambda_S(E)|.
\label{eq:HS_def}
\end{equation}
If $\mathcal B_S=0$, that term is absent and we set
$\mathcal H_S=-\infty$.  Each remaining logarithmic magnitude is a straight line
in $L+\mathcal P$, with slope $\log|\Lambda_S|$ and intercept
$\log|\mathcal B_S|$.  The upper envelope of these lines identifies
the largest term and the lengths at which its identity changes
[Fig.~\ref{fig:fig2}(d),(h)].  A subset
with a smaller slope can dominate for a significant length interval if its prefactor is
sufficiently larger.

To define a crossover length at fixed $E$, suppose $S_0$ has the
unique largest $|\Lambda_S|$ and $\mathcal B_{S_0}\ne0$.  Let
$L^\ast_{\rm last}(E)$ denote the length at which the dominant term on the
upper envelope changes for the last time, or zero if $S_0$ leads at all positive lengths.
Above this length $S_0$ stays largest at that energy.  Just past the
crossing, the two competing terms can still be nearly equal in magnitude,
so retaining $S_0$ alone becomes accurate only once its lead has grown.
Even then, the spectral potential still carries the boundary prefactor in
a $1/L$ correction.  Keeping only $S_0$ in Eq.~\eqref{eq:expansion} gives
$\Phi_L\simeq\log|\Lambda_{S_0}|
+[\log|\mathcal B_{S_0}|+\mathcal P\log|\Lambda_{S_0}|]/L$, which approaches
$\Phi_\infty=\log|\Lambda_{S_0}|$ only slowly when $\mathcal B_{S_0}$ is small.

To locate an eigenvalue at fixed $L$, we also need the complex phases. Choose any
largest term $T_{S_i}$ with $|T_{S_i}|>0$. Then Eq.~\eqref{eq:expansion} gives
\begin{equation}
D_L(E)=0
\quad\Longleftrightarrow\quad
\sum_{j\ne i}\frac{T_{S_j}}{T_{S_i}}=-1.
\label{eq:main-subset-cancellation}
\end{equation}
When all terms except the two largest have a small total magnitude compared with
$|T_{S_i}|$, the two largest must be nearly equal in magnitude and nearly
opposite in phase at an eigenvalue.

At fixed $L$, the spectral watershed separates regions of the complex energy plane
in which different terms lead. On the watershed two or more nonzero terms tie for the largest
magnitude, $\max_{j\ne i}|T_{S_j}|=|T_{S_i}|$. At a positive $L^\ast_{\rm last}(E)$,
$S_0$ ties with at least one competitor and no term is larger. The white
contours $L^\ast_{\rm last}(E)=L$ in Fig.~\ref{fig:fig2}(f) therefore lie on the watershed.
At an eigenvalue, the remaining $\binom{p+q}{p}-1$ terms must cancel $T_{S_i}$ as vectors in
the complex plane. Since their vector sum is $-T_{S_i}$, the largest of them has magnitude
at least $|T_{S_i}|/[\binom{p+q}{p}-1]$. The height therefore satisfies
\begin{equation}
-\log\!\left[\binom{p+q}{p}-1\right]
\leq\log\max_{j\ne i}\left|\frac{T_{S_j}}{T_{S_i}}\right|\leq0.
\label{eq:watershed-height-bound}
\end{equation}
Away from the watershed, the height drops in proportion to $L$. Near a smooth
watershed segment where $T_{S_i}$ ties with $T_{S_j}$,
$\log|T_{S_j}/T_{S_i}|=\log|\mathcal B_{S_j}/\mathcal B_{S_i}|
+(L+\mathcal P)\log|\Lambda_{S_j}/\Lambda_{S_i}|$, and only the second part
scales with $L$. Where $\log|\Lambda_{S_j}/\Lambda_{S_i}|$ has a nonzero gradient
across the segment, the height at a distance $|n|$ from it is therefore at most
$-cL|n|$ for large $L$, with $c>0$ independent of $L$.
Equation~\eqref{eq:watershed-height-bound} then confines the eigenvalues
to within a distance $\mathcal O(1/L)$ of the watershed.
Accordingly, the bright bands along the watershed in Fig.~\ref{fig:watershed}(a1)--(a3)
and (b1)--(b3) narrow and sharpen as $L$ grows.

When the two largest terms differ by
exchanging one root, $\beta_a$ in $S_i$ for $\beta_b$ in $S_j$, their
equal-magnitude condition reads
\begin{equation}
\left|\frac{\beta_b(E)}{\beta_a(E)}\right|^{L+\mathcal P}
=\left|\frac{\mathcal B_{S_j}(E)}{\mathcal B_{S_i}(E)}\right|.
\label{eq:main-weighted-gbz}
\end{equation}
This condition locates the red crests between adjacent basins in Fig.~\ref{fig:watershed-3d}(a)
and the red curves at successive lengths in Fig.~\ref{fig:watershed-3d}(b).
Along each curve, the difference $\log|\beta_b|-\log|\beta_a|$ equals
$\log|\mathcal B_{S_j}/\mathcal B_{S_i}|/(L+\mathcal P)$.  Where the
prefactor ratio stays bounded above and away from zero, this
difference vanishes as $L$ grows. Under this condition, a branch that exchanges
the two central roots approaches the GBZ condition $|\beta_p|=|\beta_{p+1}|$.
The prefactor ratio thus gives a finite-length deformation of the kind found
for the critical NHSE~\cite{qin2023universal}. In the two-band example of
Sec.~\ref{sec:delayed-topology}, $\mathcal B_{S_0}$ vanishes at $E_0$ while
$\mathcal B_{S_1}$ remains nonzero. There the branch exchanging $\beta_2$
and $\beta_3$ closes around the spectral sink and contracts onto $E_0$
[Fig.~\ref{fig:watershed-3d}(b)].

Figure~\ref{fig:watershed-3d}(a) draws $-|\log\max_{j\neq i}|T_{S_j}/T_{S_i}||$ as a height above the
energy plane.  Here $T_{S_i}$ is the largest term at each energy and the maximum runs over all
other terms, so the height is the log ratio of the second-largest magnitude to the largest.
The height reaches its maximum value of zero on the watershed, where these two magnitudes are equal. Throughout each
basin the same term is largest. The height drops further below zero as the ratio of
its magnitude to the second largest increases.  In the cHN chain at $L=50$, three ridges of the watershed meet on the real axis.  We call this point a triple junction, because three terms tie there.  The water level $-\log[\binom{p+q}{p}-1]$ marks the lower bound on the height
at an eigenvalue. Every eigenvalue shown (yellow sphere) must therefore lie on
or above this level. The arrows sketch curves along which the two competing terms
have opposite phases.
Where the other terms are small, eigenvalues lie near the intersections of these curves with the crest.

Figure~\ref{fig:watershed} shows the watershed in two chains at three representative lengths
and in the TDL. The color maps plot the finite-chain height in Eq.~\eqref{eq:height_expand}
and its TDL limit per cell in Eq.~\eqref{eq:height_gbz}, with bright crests on the watershed
and darker basins. The orange rings marking the exact eigenvalues cluster near the bright crests.
In the cHN chain [Fig.~\ref{fig:watershed}(a1)--(a3)], the watershed consists of a closed loop
and two branches on the real axis, which meet at junctions where three terms tie.  As $L$
grows, the loop moves outward toward the TDL loop of Fig.~\ref{fig:watershed}(c) and its
bright band narrows.  In the
three-band chain, the loop contracts in the imaginary direction from
Fig.~\ref{fig:watershed}(b1) to (b2) and expands again in (b3).
This reversal is the spectral breathing analyzed in Sec.~\ref{sec:breathing}.

The height per cell connects the finite-chain watershed to the GBZ condition.  Because $T_{S_i}$ leads, the
height equals $\log\max_{j\neq i}|T_{S_j}/T_{S_i}|$, and Eq.~\eqref{eq:HS_def} gives
\begin{equation}
\begin{aligned}
&-\bigl|\log\max_{j\neq i}|T_{S_j}/T_{S_i}|\bigr| \\
&=\max_{j\neq i}\left[\log\left|\frac{\mathcal B_{S_j}}{\mathcal B_{S_i}}\right|
+(L+\mathcal P)\log\left|\frac{\Lambda_{S_j}}{\Lambda_{S_i}}\right|\right].
\end{aligned}
\label{eq:height_expand}
\end{equation}
Dividing by $L+\mathcal P$ removes the contribution of each nonzero prefactor
in the limit $L\to\infty$.  By Eq.~\eqref{eq:main_Lambda_product}, the subsets
$\{1,\ldots,p\}$ and $\{1,\ldots,p-1,p+1\}$ give the two largest multiplier
magnitudes, which coincide when $|\beta_p|=|\beta_{p+1}|$.  When both prefactors are nonzero,
\begin{equation}
-\lim_{L\to\infty}\frac{1}{L+\mathcal P}
\bigl|\log\max_{j\ne i}|T_{S_j}/T_{S_i}|\bigr|
=-\log\left|\frac{\beta_{p+1}(E)}{\beta_p(E)}\right|.
\label{eq:height_gbz}
\end{equation}
This limiting height reaches its maximum of zero on the non-Bloch bands,
where $|\beta_p|=|\beta_{p+1}|$ [Fig.~\ref{fig:watershed}(c),(d)].
At finite $L$ the prefactors shift the equal-magnitude curves and can change
which terms compete.

\subsection{A spectral loop that advances along crossover-length contours}
\label{sec:delayed-selection}

\begin{figure*}
\centering
\includegraphics[width=\textwidth]{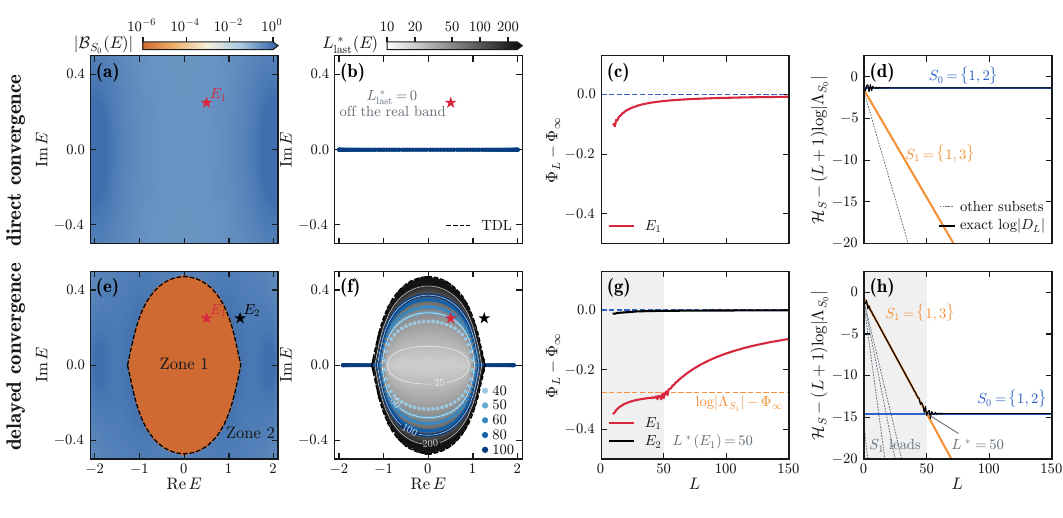}
\caption{
A small boundary prefactor delays convergence of the OBC spectrum to its TDL form.
Both chains have $\delta=10^{-3}$, with Eq.~\eqref{eq:main_fig2_direct_model}
in the top row and the cHN chain of Eq.~\eqref{eq:main_fig1_model} in the bottom row.
(a),(e) Magnitude $|\mathcal B_{S_0}|$ of the proj-GF determinant
[Eq.~\eqref{eq:main-proj-gf}] for the
asymptotically leading term $S_0=\{1,2\}$.  In (e), the dashed TDL loop separates the region of suppressed prefactor magnitude
(Zone~1) from the exterior (Zone~2). At $E_1$, the prefactor is of order one in (a)
but of order $10^{-6}$ in (e).
Stars mark $E_1=0.5+0.25i$ and $E_2=1.25+0.25i$.
(b),(f) Last crossover length $L^\ast_{\rm last}(E)$ on a logarithmic gray scale.
At each $E$ we take the largest positive crossing $L^\ast(E)$ of $S_0$ with any
other term of nonzero prefactor and smaller $|\Lambda_S|$ [Eq.~\eqref{eq:Lstar_def}],
or zero if there is no such crossing. In (b) $L^\ast_{\rm last}=0$ off the real band.
The gray scale is white below its first tick. On the real axis, the maps in (a),(b),(e),(f)
use the adjacent grid row because equal root magnitudes can make $S_0$ ambiguous there.
Blue dots show the OBC eigenvalues for $L=40,50,60,80,100$ (light to dark).
In (f) the loops follow the white contours $L^\ast_{\rm last}(E)=L$,
which lie on the spectral watershed (Sec.~\ref{sec:hull-control}),
toward the dashed TDL loop $|\Lambda_{S_0}|=|\Lambda_{S_1}|$.
(c),(g) Spectral potential [Eq.~\eqref{eq:spectral-potential}] relative to its TDL value at the marked
energies.  In (g) the orange dashed line marks
$\log|\Lambda_{S_1}(E_1)|-\Phi_\infty(E_1)$, the plateau level set by $S_1$ in the
shaded interval, where $S_1$ leads as in (h).
(d),(h) Logarithmic magnitudes $\mathcal H_S$ [Eq.~\eqref{eq:HS_def}] of all six terms and $\log|D_L(E)|$ [black, Eq.~\eqref{eq:expansion}] at $E_1$, after subtracting
$(L+1)\log|\Lambda_{S_0}|$.  In (h), $S_1=\{1,3\}$ leads in the shaded
interval and $S_0$ takes over at $L^\ast(E_1)=50.04$.
}
\label{fig:fig2}
\end{figure*}

Consider two subsets $S_i,S_j$ at a fixed energy with
$|\Lambda_{S_i}|>|\Lambda_{S_j}|$ but
$|\mathcal B_{S_i}|\ll|\mathcal B_{S_j}|$.  Equality of the two
magnitudes occurs at
\begin{equation}
L^\ast(E)=
\frac{\log|\mathcal B_{S_j}(E)/\mathcal B_{S_i}(E)|}
{\log|\Lambda_{S_i}(E)/\Lambda_{S_j}(E)|}
-\mathcal P.
\label{eq:Lstar_def}
\end{equation}
At $L^\ast(E)$ the two terms have equal magnitude.  For $E$ to be an
eigenenergy, their phases must allow the full sum in Eq.~\eqref{eq:expansion}
to cancel.  Moreover, a chain contains an integer number of cells $L$,
whereas $L^\ast(E)$ can lie between two successive lengths.
To follow an entire spectral loop, we compare this crossover length at
different energies, as in Fig.~\ref{fig:fig2}(f).

Return to the cHN model in Eq.~\eqref{eq:main_fig1_model} at
$\delta=10^{-3}$.
At $E_1=0.5+0.25i$, the asymptotic term
$S_0=\{1,2\}$ has a small boundary prefactor.  The term
$S_1=\{1,3\}$ dominates first, and Eq.~\eqref{eq:Lstar_def} gives
$L^\ast(E_1)=50.04$, so $S_0$ first dominates at $L=51$
[Fig.~\ref{fig:fig2}(h)].  There the orange line of $S_1$ lies above the
blue line of $S_0$ in the shaded interval and meets it at $L^\ast$.  The
exact $\log|D_L|$ (black) follows the upper line and oscillates near the
crossing, where the two comparable terms partially cancel.  The spectral
potential records the same delay [Fig.~\ref{fig:fig2}(g)].  In the shaded
interval, $\Phi_L(E_1)$ stays near $\log|\Lambda_{S_1}(E_1)|$ (orange
dashed), about $0.28$ below $\Phi_\infty(E_1)$.  Beyond $L^\ast$ it rises
toward $\Phi_\infty$, but the $1/L$ correction from the small
$\mathcal B_{S_0}$ still holds it about $0.1$ below at $L=150$.
At $E_2=1.25+0.25i$, the asymptotic term
already dominates at every positive length,
so $\Phi_L(E_2)$ approaches its TDL value directly (black curve).
Figure~\ref{fig:fig2}(e) shows why the two probe energies behave differently.
In Zone~1, the orange region inside the dashed TDL loop, the two smallest-magnitude roots belong to
the same orbital at decoupling.  Weak coupling gives their subset a
prefactor of magnitude $\mathcal{O}(10^{-6})$ (Sec.~\ref{sec:structural-suppression}).
In Zone~2 its prefactor is $\mathcal{O}(1)$.  Panel (f) shows how
$L^\ast_{\rm last}(E)$ grows across Zone~1 toward the TDL loop
$|\beta_2|=|\beta_3|$, with darker gray for longer lengths.  As $L$
increases, the blue spectral loops follow the white contours $L^\ast_{\rm last}(E)=L$
of the spectral watershed toward the TDL loop.  The contour for $L=50$ passes near $E_1$.

For comparison, take a two-orbital chain with identical diagonal dispersions
and the same coupling $\delta$ between the orbitals,
\begin{equation}
h(\beta)=
\begin{pmatrix}
\frac43\beta+\frac{3}{4\beta}&\delta\\
\delta&\frac43\beta+\frac{3}{4\beta}
\end{pmatrix},
\qquad \delta=10^{-3}.
\label{eq:main_fig2_direct_model}
\end{equation}
A constant orbital transformation diagonalizes this model into two scalar
HN chains with onsite shifts $\pm\delta$.  Their exact energies are
$E_{n,\pm}=\pm\delta+2\cos[n\pi/(L+1)]$, $n=1,\ldots,L$.
Increasing $L$ therefore samples the same two real bands more densely.
At the same probe energy $E_1$, the prefactor magnitude $|\mathcal B_{S_0}|$
is $\mathcal{O}(1)$ in this model [Fig.~\ref{fig:fig2}(a)], whereas it is $\mathcal{O}(10^{-6})$ in the cHN chain [Fig.~\ref{fig:fig2}(e)].
In the former model, comparing the term magnitudes off the real band
always gives $L^\ast_{\rm last}=0$
[Fig.~\ref{fig:fig2}(b)].  The spectral potential
approaches its TDL value directly [Fig.~\ref{fig:fig2}(c)], and $S_0$ leads
at every length [Fig.~\ref{fig:fig2}(d)].  Thus weak coupling alone does
not ensure a delayed crossover.  The relevant quantity is the prefactor
of the asymptotically largest bulk multiplier.

\section{Pre-asymptotic spectral scaling at weak coupling}
\label{sec:structural-suppression}

At decoupling, each bulk mode occupies a single orbital block. If the modes
assigned to either boundary give a rank-deficient matching matrix, the
corresponding determinant in Eq.~\eqref{eq:boundary-weight-two-ends} vanishes,
and so does the boundary prefactor. Weak coupling mixes the orbital blocks
and can restore full rank. We count the powers of coupling needed to do so and use the
crossover formula to determine how the suppression sets a length scale.
We then test the prefactor power and the crossover slope independently in
the coupled Hatano--Nelson chain.

\subsection{Block-complete subsets and the \texorpdfstring{$\kappa^{2d}$}{kappa\textasciicircum 2d} prefactor-scaling law}
\label{sec:main-rank-lifting}
\label{sec:main-block-balance}

We determine which prefactors vanish at decoupling by counting the
independent columns supplied by each orbital block.
For a general multiband chain, write $h(\beta,\kappa)$ for the Bloch Hamiltonian at coupling $\kappa$
between orbital blocks, and suppose a $\beta$-independent basis transform gives
\begin{equation}
h(\beta,0)=\operatorname{diag}
[h^{(1)}(\beta),\ldots,h^{(N_{\rm b})}(\beta)],
\qquad \sum_jm_j=\mathcal M,
\label{eq:main-reducible-blocks}
\end{equation}
where block $j$ has $m_j$ orbitals.  Write $S^{(j)}$ for the
indices in $S$ whose roots belong to block $j$.  At each simple root
$\beta_s$, let $\widetilde v_s^{\mathsf T}$ be the left null row of
$E-h(\beta_s)$, the row vector with
$\widetilde v_s^{\mathsf T}[E-h(\beta_s)]=0$.  The residue of
$[E-h(\beta)]^{-1}$ at a simple root has rank one~\cite{Guettel2017Nonlinear}, and we normalize
$\widetilde v_s^{\mathsf T}$ so that
$u_s\widetilde v_s^{\mathsf T}=\operatorname*{Res}_{\beta=\beta_s}
[E-h(\beta)]^{-1}$.
To count the contribution of each selected root at both boundaries,
we define the $p\times p$ matrix $R_S$ by
$(R_S)_{s\nu}\coloneqq\beta_s^{-(\nu+1)}\widetilde v_s^{\mathsf T}$,
with row $s\in S$ and block column $\nu=0,\ldots,\mathcal P-1$.
With this normalization, $\det R_S$ includes the proportionality factor
in Eq.~\eqref{eq:boundary-weight-two-ends}, giving
$\mathcal B_S=\det\mathcal L_S\det R_S$
(Appendix~\ref{app:proof-equivalence}).
Each selected root in $S^{(j)}$ supplies one column of $\mathcal L_S$ and
one row of $R_S$, both supported in orbital block $j$.
For the two determinants to be nonzero, block $j$ must supply
$m_j\mathcal P$ independent columns and as many independent rows.
A necessary condition
for a nonzero prefactor is
\begin{equation}
|S^{(j)}|=m_j\mathcal P
\quad\text{for every }j.
\label{eq:main-block-balance}
\end{equation}
If this root-counting condition fails, both $\mathcal L_S$ and $R_S$
are rank deficient and $\mathcal B_S(E,0)=0$.  If it holds, the prefactor
factorizes into those of the separate blocks and is generically nonzero,
although an individual block can still have a prefactor zero.
We call a subset that satisfies Eq.~\eqref{eq:main-block-balance} block-complete: each decoupled block supplies a complete set of roots, one for each of its $m_j\mathcal P$ orbital components on the boundary strip.

For the cHN chain, $m_j=\mathcal P=1$, so Eq.~\eqref{eq:main-block-balance}
requires one root from each orbital.  Four of the six subsets satisfy this condition.

Now introduce couplings of order $\kappa$ between the blocks.
Consider a subset of a two-block chain for which $\mathcal L_S$ and $R_S$ both have
rank $p-d$ at $\kappa=0$.  Each null space then has dimension $d>0$.
For distinct characteristic roots, the right null vectors acquire
components in the other block at order $\kappa$.  A nonzero term in $\det\mathcal L_S$ must use corrections to at least $d$ columns,
since any $p-d+1$ unperturbed columns are linearly dependent.
The same argument for the rows of $R_S$ gives at least $d$ factors of $\kappa$ in its determinant.
Multiplying the two determinants gives
\begin{equation}
\mathcal B_S(E,\kappa)=\mathcal{O}(\kappa^{2d}).
\label{eq:main-rank-defect-scaling}
\end{equation}
For example, take $S=\{1,2\}$ in a nearest-neighbor two-orbital chain
and suppose both roots belong to the first orbital at decoupling.
The second orbital then gives a zero row in $\mathcal L_S=[u_1,u_2]$
and a zero column in $R_S$.  Weak coupling makes the entries of that
row and that column $\mathcal{O}(\kappa)$.  Each determinant is linear
in the corresponding row or column, so their product
$\mathcal B_S=\det\mathcal L_S\det R_S$ is $\mathcal{O}(\kappa^2)$.
For a rank deficit $d$, the leading power of $\mathcal B_S$ is $2d$
if the coefficients of $\kappa^d$ in $\det\mathcal L_S$ and $\det R_S$
are both nonzero.  Additional symmetry or
vanishing matrix elements can postpone the first nonzero order~\cite{Soderstrom1999SingularValues}.
Appendix~\ref{app:block-underfill} derives the result from the block resolvent
and discusses more than two blocks.

\begin{figure}[tbp]
\centering
\includegraphics[width=\columnwidth]{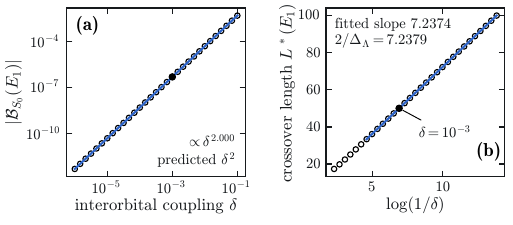}
\caption{
Coupling dependence of the leading-order boundary prefactor $\mathcal B_{S_0}$ and crossover
length for Eq.~\eqref{eq:main_fig1_model} at $E_1=0.5+0.25i$.
(a) The fitted exponent of $|\mathcal B_{S_0}|$ is $2.000$, as predicted
by Eq.~\eqref{eq:main-rank-defect-scaling} for a rank deficit $d=1$.
(b) The crossover between $S_1=\{1,3\}$ and $S_0=\{1,2\}$ has slope
$7.2374$ against $\log(1/\delta)$, compared with $7.2379$ predicted by
Eq.~\eqref{eq:main-structural-delay}.
Open circles give numerical values.  Blue lines show the fits over
$10^{-6}\leq\delta\leq10^{-1}$ in (a) and $10^{-6}\leq\delta\leq10^{-2}$
in (b).  Filled circles mark $\delta=10^{-3}$,
where $L^\ast=50.04$.
}
\label{fig:mechanism-evidence}
\end{figure}

If a block-complete term $S_j$ has a nonzero prefactor at decoupling and the
leading power of $\kappa$ in $\mathcal B_{S_0}$ is $2d$, then
$|\mathcal B_{S_j}/\mathcal B_{S_0}|$ grows as
$|\kappa|^{-2d}$.  Assume that the difference of their logarithmic
propagation rates stays positive as $\kappa\to0$,
$\Delta_\Lambda=\lim_{\kappa\to0}
\log|\Lambda_{S_0}/\Lambda_{S_j}|>0$.  Equation~\eqref{eq:Lstar_def} then yields
\begin{equation}
L^\ast=\frac{2d}{\Delta_\Lambda}
\log\frac1{|\kappa|}+\mathcal{O}(1).
\label{eq:main-structural-delay}
\end{equation}
When these two terms form the last crossing of the upper envelope,
Eq.~\eqref{eq:main-structural-delay} gives the length at which $S_0$
overtakes its last competitor at this energy.

The two-band model already introduced in
Eq.~\eqref{eq:main_fig1_model} tests both predictions with
$\kappa=\delta$.  At
$E_1=0.5+0.25i$ and $\delta=0$, the two smallest-magnitude roots
belong to the second orbital.  Thus $S_0=\{1,2\}$ lacks one direction
in the first orbital, while $S_1=\{1,3\}$, with one root from each orbital, is block-complete.
Evaluating all six terms gives
$|\mathcal B_{S_0}|\propto\delta^{2.000}$ over
$10^{-6}\leq\delta\leq10^{-1}$
[Fig.~\ref{fig:mechanism-evidence}(a)].  The fitted crossover slope
against $\log(1/\delta)$ is $7.2374$, compared with
$2/\Delta_\Lambda=7.2379$ from the independently evaluated root
products [Fig.~\ref{fig:mechanism-evidence}(b)].  At
$\delta=10^{-3}$, the crossing is $L^\ast=50.04$, as in
Fig.~\ref{fig:fig2}.

\subsection{Conditions for a late change of dominant term}
\label{sec:main-structural-scope}

In the two-band example, weak coupling between the orbitals delays the
crossover.  The exact determinant expansion applies more generally.  Near decoupling, $|\mathcal B_{S_1}/\mathcal B_{S_0}|$ can be large.
Equation~\eqref{eq:Lstar_def} also allows a late crossover when this
ratio is modest: if $|\Lambda_{S_0}/\Lambda_{S_1}|$ is only slightly
larger than one, the initially smaller term gains little per cell.

Direct coupling between the two orbitals makes each boundary determinant
contribute one power of $\kappa$.  With several
blocks, a mode may reach a block only through an intermediate block.
If both couplings are proportional to $\kappa$, the mode component
generated by that path is of order $\kappa^2$.  The leading power of
$\mathcal B_{S_0}$ is the sum of the leading powers of
$\det\mathcal L_{S_0}$ and $\det R_{S_0}$ and can therefore exceed $2d$.
If the competing prefactor remains nonzero at decoupling and
$\Delta_\Lambda>0$, this sum replaces $2d$ in
Eq.~\eqref{eq:main-structural-delay}.

Logarithmic critical-length estimates already appear in analytical
treatments of the critical NHSE \cite{yokomizo2021scaling,qin2023universal}.
A rank deficit $d$ in each boundary determinant gives a lower bound of $2d$ on the
leading power of the prefactor. When first-order mixing restores all $d$ directions
in each determinant, that power is exactly $2d$. If the competing term $S_j$ has a
nonzero prefactor at decoupling and the difference
$\log|\Lambda_{S_0}|-\log|\Lambda_{S_j}|$ tends to $\Delta_\Lambda>0$,
the slope of $L^\ast$ versus $\log(1/|\kappa|)$ is $2d/\Delta_\Lambda$
[Eq.~\eqref{eq:main-structural-delay}].  This crossover need not equal
the critical system size estimated for the onset of complex spectra or of
GBZ scaling with chain length in coupled chains~\cite{LiLiXu2025SizeDependentSkin,RafiUlIslam2025CrossCoupled,Liang2026Squeezing,Wang2026OnsiteCriticality}.
For chains coupled by power-law hopping, the critical length can scale algebraically
with their separation~\cite{Yang2026NonlocalHierarchy}.  Other length-dependent phenomena,
including impurity-induced or hybrid scale-free localization~\cite{Liu2021SingleImpurity},
topological transitions near exceptional points~\cite{YangLee2026ScalingTopology},
and finite-size hybridization of topological edge states, involve different constraints
\cite{Li2021ScaleFreeLocalization,FuZhang2023HybridScaleFree,
LiSunYangLi2024UniversalScalefree,ChenChenZhouXu2019FiniteSize}.
They need not obey Eq.~\eqref{eq:main-rank-defect-scaling}.

\section{A hierarchy of length scales and spectral breathing}
\label{sec:breathing}

The spectral loop of the coupled Hatano--Nelson chain expands toward its TDL form as $L$ grows
(Sec.~\ref{sec:delayed-selection}). Does the imaginary extent of a spectral loop always approach its TDL value
monotonically? With more bands, several terms can dominate in succession before the asymptotic term takes over. In a two-band chain, the number of nonreal eigenvalues can already rise and
fall with length~\cite{Bao2024AnomalousOBC}. In our three-band chain, the loop contracts below
its TDL extent before expanding again, with the hoppings held fixed. We call this nonmonotonic change in
spectral extent spectral breathing.  At a probe energy, the prefactors let only three
of the twenty terms lead, skipping those with intermediate propagation rates.

\subsection{A dominance sequence that skips intermediate terms}
\label{sec:triband-dominance}

\begin{figure}[tbp]
\centering
\includegraphics[width=\columnwidth]{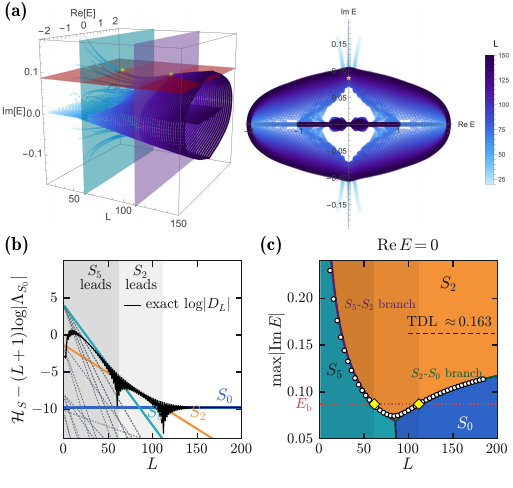}
\caption{
Contraction and re-expansion of the three-band OBC spectrum with length.
Results use Eq.~\eqref{eq:main-triband-model} with $\alpha=\gamma=1/2$,
$t=17/20$, $\varepsilon=10^{-3}$, and probe energy $E_{\rm b}=0.087i$.
(a) Length-resolved spectra and their projection onto the complex-energy
plane, colored by $L$.  The vertical planes mark the two crossovers at
$E_{\rm b}$.  The red plane marks $\operatorname{Im}E=\operatorname{Im}E_{\rm b}$.
(b) Logarithmic magnitudes $\mathcal H_S$ [Eq.~\eqref{eq:HS_def}] of all twenty terms and $\log|D_L(E_{\rm b})|$
(black) at $E_{\rm b}$, after subtracting $(L+1)\log|\Lambda_{S_0}(E_{\rm b})|$.
Its oscillations reflect cancellation among the complex terms.
Across the three intervals in (b),(c) (dark gray, light gray, unshaded),
the leading term at $E_{\rm b}$ changes from $S_5$ to $S_2$ at $L=61.77$
and to $S_0$ at $L=111.68$ [Eq.~\eqref{eq:main-triband-subsets}].
(c) Intersections of the spectral watershed with the imaginary axis as $L$ varies.  Each color
identifies the largest term, with roots followed continuously from
$E_{\rm b}$.  Yellow diamonds mark where the probe line crosses the
$S_5$--$S_2$ (purple) and $S_2$--$S_0$ (green) equal-magnitude curves.
Open circles give $\max|\operatorname{Im}E|$ over the full OBC spectrum
at each sampled length. The dashed line marks the TDL value of this maximum.
}
\label{fig:fig3}
\end{figure}

We weakly couple a third orbital to a two-band block.  The
nearest-neighbor Hamiltonian is
\begin{equation}
h(\beta)=
\begin{pmatrix}
0&\gamma&0\\
\gamma&0&\varepsilon\\
0&\varepsilon&0
\end{pmatrix}+\operatorname{diag}(1,\alpha,1/t)\beta^{-1}
+\operatorname{diag}(\alpha,1,t)\beta,
\label{eq:main-triband-model}
\end{equation}
at $\alpha=\gamma=1/2$, $t=17/20$, and
$\varepsilon=10^{-3}$.  The first two orbitals have opposite
hopping asymmetries and onsite coupling $\gamma$.  The third has
right hopping $1/t$ and left hopping $t$ and couples to the second through $\varepsilon$.
Thus $\varepsilon\to0$ separates a two-orbital block from a scalar
chain.  Choosing three of the six roots gives $\binom{6}{3}=20$ terms in the determinant expansion.
At the probe energy $E_{\rm b}=0.087i$, three subsets support the
upper envelope:
\begin{equation}
S_5=\{1,3,5\},\qquad
S_2=\{1,2,5\},\qquad
S_0=\{1,2,3\}.
\label{eq:main-triband-subsets}
\end{equation}
$S_5$ dominates for $L\leq61$, $S_2$ for $62\leq L\leq111$, and
$S_0$ for $L\geq112$, with intersections at
$L_1^\ast=61.77$ and $L_2^\ast=111.68$
[Fig.~\ref{fig:fig3}(b)].  The sequence $S_5\to S_2\to S_0$ skips the terms
with intermediate $|\Lambda_S|$, whose lines never reach the
upper envelope because of their prefactors.

As in the two-band example, the final delay comes from a rank deficit at
decoupling, with $\kappa=\varepsilon$.  At
$\varepsilon=0$, the third orbital decouples from a two-orbital block.
All three roots in $S_0$ belong to the two-orbital block, so the trace
matrices $\mathcal L_{S_0}$ and $R_{S_0}$ lack the scalar-block direction and
$\mathcal B_{S_0}=\mathcal{O}(\varepsilon^2)$.  The prefactors of the block-complete subsets $S_2$
and $S_5$ remain $\mathcal{O}(1)$.  At $E_{\rm b}$ and $\varepsilon=10^{-3}$,
the prefactor magnitudes decrease along the sequence of dominant subsets,
with
$|\mathcal B_{S_5}|\approx65.8$, $|\mathcal B_{S_2}|\approx0.280$, and
$|\mathcal B_{S_0}|\approx5.63\times10^{-5}$.
The multiplier magnitudes increase in the same sequence, with
$|\Lambda_{S_5}|\approx0.545$, $|\Lambda_{S_2}|\approx0.595$, and
$|\Lambda_{S_0}|\approx0.642$.
Appendix~\ref{app:triband-subsets} lists the roots and prefactors.
Weakening $\varepsilon$ therefore extends the intermediate stage.  In
the weak-coupling regime the first crossover stays nearly fixed, while
each tenfold decrease in $\varepsilon$ postpones the second by about
61 cells.  This widening of the $S_2$ interval is visible in
Fig.~\ref{fig:triband-coupling-windows}(a).

\subsection{Breathing set by a switch of competing terms}
\label{sec:breathing-spectra}

Figure~\ref{fig:fig3}(a) shows the contraction and re-expansion of the
spectral loop with increasing system size. Figure~\ref{fig:fig3}(c) tracks its
imaginary extent by plotting $\max|\operatorname{Im}E|$ over the full OBC
spectrum at each sampled length. Between $L=24$ and $84$, this maximum falls
from $0.158$ to $0.074$, its minimum among the plotted lengths, then rises to $0.103$ at $L=148$.
Setting $\varepsilon=0$ isolates the effect of the weak link to the third
orbital. The scalar chain then has a real spectrum, so the two-orbital block
alone sets the imaginary extent. It decreases at every sampled length,
including those for which the coupled chain re-expands. The two extents nearly coincide
early in the contraction. By the first crossover $L_1^\ast$ at the probe energy,
their difference is already growing while the coupled loop is still contracting.

The loop is narrowest while $S_2$ dominates at the probe energy
[Fig.~\ref{fig:fig3}(b)].  To understand the reversal from contraction
to expansion, we follow
the energies at which the $S_2$ term ties for largest magnitude with
either $S_5$ or $S_0$ as $L$ varies.
These energies form two branches of the
spectral watershed (Sec.~\ref{sec:hull-control}).  Figure~\ref{fig:fig3}(c)
follows their intersections with the imaginary axis as $L$ varies.  Along the horizontal probe
line $\operatorname{Im}E=\operatorname{Im}E_{\rm b}$, the shading tracks
the hierarchy $S_5\to S_2\to S_0$. The $S_5$--$S_2$ branch descends
through the dark gray interval, and the $S_2$--$S_0$ branch ascends
in the light gray interval. The three terms tie at $L\simeq85.25$, close to
where the imaginary extent of the full OBC spectrum turns upward (open circles).
The switch of competing terms explains this reversal.
When $S_0$ takes the lead at the probe energy in the unshaded interval,
$\max|\operatorname{Im}E|$ is still rising toward its TDL value.

The TDL band reaches its maximum $|\operatorname{Im}E|\simeq0.163$ on the
imaginary axis, where $|\beta_3|=|\beta_4|$. The finite-chain extent drops below
this value between $L=22$ and $23$. Further contraction therefore takes the
imaginary extent farther from its TDL value before re-expansion brings it closer again.

Varying $t$ by $\pm5\%$ preserves all three dominance intervals and
shifts the final crossover, whereas decreasing either $\alpha$ or $\gamma$
by about $0.56\%$ closes the $S_2$ interval
(Appendix~\ref{app:triband-stability}). At
$\alpha=0.495$, with the other parameters fixed, the loop still contracts and
re-expands even though the intermediate stage is absent at this probe energy.

\section{Size-dependent detachment of edge states and flux winding}
\label{sec:delayed-topology}

The TDL fixes where an edge state ends up, but not when it becomes visible~\cite{Hou2023FiniteSSHEdge,He2025SizeDependentZeroModes,Rafi2025Recovery}.  In the two-band
chain of this section, we follow the two edge-state energies through a cycle of the interorbital
coupling phase. We call the pair detached when its two trajectories close among themselves
over the cycle [Fig.~\ref{fig:figTopo}(e)]. At $L=33$ they still connect to bulk
trajectories. At $L=34$ they form a separate loop. Their common limiting energy follows from
a zero of the leading-order boundary prefactor.
Suppose $|\Lambda_{S_0}|$ is uniquely largest near an energy outside the limiting bulk
spectrum. Dividing $D_L$ by $\Lambda_{S_0}^{L+\mathcal P}$ leaves $\mathcal B_{S_0}$ plus an exponentially small
correction.  An isolated zero of this prefactor therefore fixes the limiting edge-state
eigenenergy, and the competing terms set how fast the finite-chain eigenvalues approach it.

\subsection{Locating isolated edge-state eigenenergies from prefactor zeros}
\label{sec:edge-criterion}

To determine whether a zero of the leading-order prefactor attracts isolated
finite-chain eigenvalues, we separate that term from the remaining
contributions to the determinant.
For distinct nonzero roots and invertible longest-range hopping matrices,
the factor omitted in Eq.~\eqref{eq:boundary-weight-two-ends} is nonzero.
The prefactor therefore vanishes if and only if
a nonzero combination of modes in $S$ satisfies the left boundary condition,
a nonzero combination in $S^c$ satisfies the right one, or both
(Appendix~\ref{app:trace-ranks}).
Let $E_0$ be an isolated zero of $\mathcal B_{S_0}$ of multiplicity $m$.
In the vicinity of $E_0$, assume that the characteristic roots remain
distinct, the prefactors are bounded, and
$|\Lambda_S/\Lambda_{S_0}|\leq\rho<1$ for every $S\neq S_0$.
Dividing Eq.~\eqref{eq:expansion} by $\Lambda_{S_0}^{L+\mathcal P}$ gives
$D_L/\Lambda_{S_0}^{L+\mathcal P}=\mathcal B_{S_0}+\mathcal{O}(\rho^L)$.
Thus $m$ finite-chain eigenvalues, counted with algebraic multiplicity,
converge to the zero $E_0$ of the leading-order boundary prefactor
$\mathcal B_{S_0}$ with displacements $\mathcal{O}(\rho^{L/m})$.
Locally, the prefactor is proportional at leading order to $(E-E_0)^m$,
so a correction of order $\rho^L$ bounds $|E-E_0|$ by a constant times
$\rho^{L/m}$.
Rouch\'e's theorem gives this result because a smaller correction on a
closed contour cannot change the number of zeros enclosed.
Appendix~\ref{app:finite-length-correction} derives the general estimate,
and Appendix~\ref{app:edge-zero-counting} applies it to the two-band
example below.
As $L\to\infty$, the corresponding eigenstates are localized at the boundaries
relative to the bulk skin modes. After the amplitudes are rescaled by $r^{-x}$
with a radius $|\beta_p|<r<|\beta_{p+1}|$, the modes in $S_0$ decay away from the
left boundary and those in $S_0^{c}$ decay away from the right boundary.
In finite chains these states can still hybridize with each other or with bulk states.

\begin{figure*}[tbp]
\centering
\includegraphics[width=\textwidth]{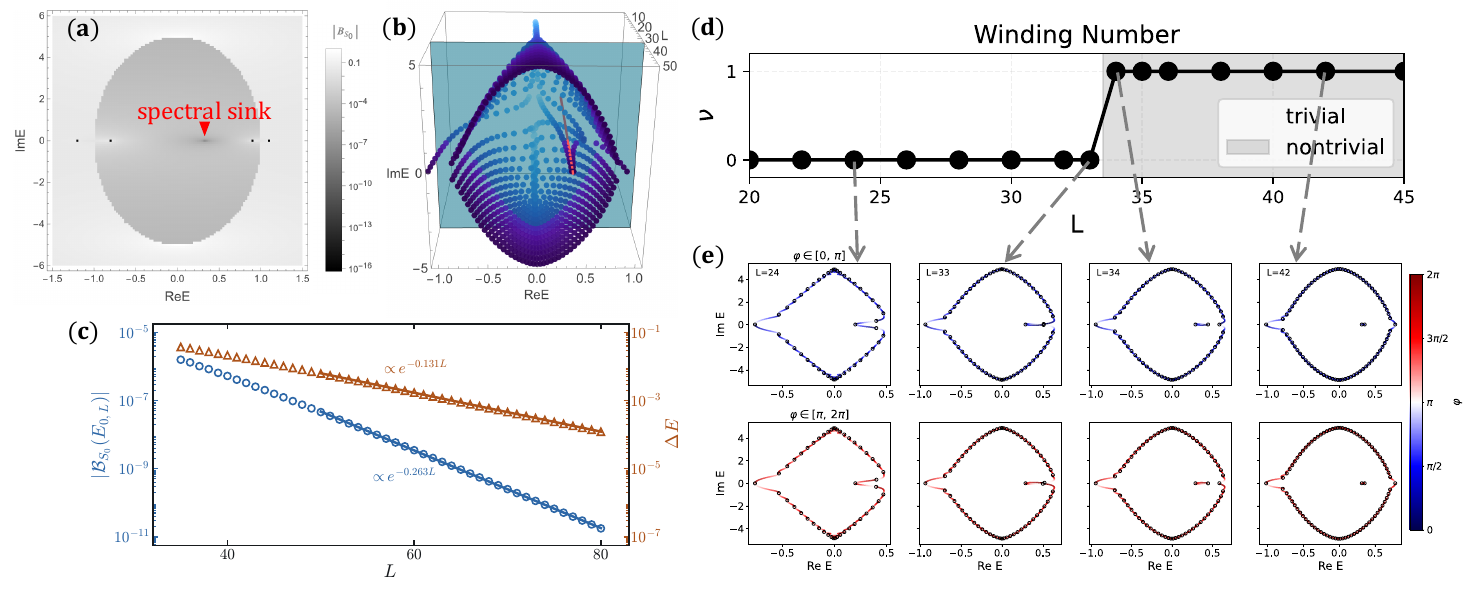}
\caption{
Edge-state convergence and flux winding in the two-band chain.
(a) Magnitude of the leading proj-GF determinant $\mathcal B_{S_0}$
[Eq.~\eqref{eq:main-proj-gf}].
The red arrow marks its double zero at $E_0=1/3$, the spectral sink.
(b) Length-resolved OBC spectra at zero coupling phase. The edge levels approach their limiting energy $E_0$ as $L$ grows (red branch).
(c) Along the real branch $E_{0,L}<E_0$, blue circles show
$|\mathcal B_{S_0}(E_{0,L})|$ (left axis) and orange triangles show
$\Delta E=|E_{0,L}-E_0|$ (right axis).  Lines show exponential fits
over $50\leq L\leq80$.
(d) At $E_{\rm ref}=E_0+i\eta$ with $\eta=0.06$, the white and gray regions denote flux winding
$\nu_L(E_{\rm ref})=0$ and $1$, respectively. The change occurs between $L=33$ and $34$.
(e) Eigenvalue trajectories at $L=24,33,34,42$ under the flux cycle
$d_x\mapsto e^{i\varphi}d_x$, colored by $\varphi$.  At $L=34$ and $42$ the
trajectories of the two edge states near $E_0$ close among themselves, detached from the
bulk loop.
The two rows cover $[0,\pi]$ and $[\pi,2\pi]$, related by
the constant orbital basis change $\mathbb I_L\otimes\sigma_z$.
The model and winding are defined in
Eqs.~\eqref{eq:main_topo_model} and \eqref{eq:winding}.
}
\label{fig:figTopo}
\end{figure*}

For a two-band example, take
\begin{equation}
\begin{aligned}
h(\beta)&=d_0(\beta)\mathbb I
+d_x(\beta)\sigma_x+d_z(\beta)\sigma_z,\\
d_0(\beta)&=-\tfrac12(\beta+\beta^{-1}),\\
d_x(\beta)&=-\tfrac1{20}-\tfrac3{40}(\beta+\beta^{-1}),\\
d_z(\beta)&=\tfrac52(\beta-\beta^{-1}).
\end{aligned}
\label{eq:main_topo_model}
\end{equation}
Here $\sigma_x,\sigma_z$ are Pauli matrices acting on the two
orbitals.  The term $d_x$ couples the orbitals, while $d_z$ gives their
opposite hopping asymmetries.  The leading-order prefactor has a double zero at $E_0=1/3$
[Fig.~\ref{fig:figTopo}(a)].  This zero is the spectral sink of
Fig.~\ref{fig:watershed-3d}(b), which pins the limiting edge-state energy.  The boundary determinants
$\det\mathcal L_{S_0}$ and $\det\mathcal R_{S_0^c}$ each have a simple zero at $E_0$,
and reflection symmetry relates the two boundary solutions
(Appendix~\ref{app:double-zero}).  At $E_0$, the selected roots
have magnitudes $|\beta_1|\approx0.7652$ and $|\beta_2|\approx0.8753$, both below one, so the
combination satisfying the left boundary condition decays into the chain.  The
relation $h(\beta^{-1})=\sigma_x h(\beta)\sigma_x$ produces its
right-boundary partner on the opposite half-chain.  In the finite chain,
reflection reverses the order of the cells and exchanges the two orbitals.
Since this reflection commutes with $H_L$ and squares to the identity,
each nondegenerate edge state is even or odd under it,
$\sigma_x\psi_{L+1-x}=\pm\psi_x$, so each has equal total weight on
the two boundary cells.  The two edge-state energies in Fig.~\ref{fig:figTopo}(b)
approach $E_0$ exponentially from opposite sides on the real axis.
The prefactor magnitude $|\mathcal B_{S_0}(E_{0,L})|$ decays exponentially on both branches.
Figure~\ref{fig:figTopo}(c) follows the real branch $E_{0,L}<E_0$.
Although the $S_0$ and $S_1$ terms in $D_L/\Lambda_{S_0}^{L+1}$ are both
exponentially small at $E_{0,L}$ for large $L$, they must cancel to
leading order because the remaining terms decay faster.  Thus
$|\mathcal B_{S_0}|\simeq|\mathcal B_{S_1}||\Lambda_{S_1}/\Lambda_{S_0}|^{L+1}$,
so $|\mathcal B_{S_0}(E_{0,L})|$ decays at the rate
$\log|\Lambda_{S_0}/\Lambda_{S_1}|\simeq0.266$ evaluated at $E_0$.
The fitted prefactor decay rate is $0.263$.  The double zero of
$\mathcal B_{S_0}$ gives an asymptotic decay rate half as large,
$\tfrac12\log|\Lambda_{S_0}/\Lambda_{S_1}|\simeq0.133$, for
$\Delta E=|E_{0,L}-E_0|$.  The fit to $\Delta E$ in
Fig.~\ref{fig:figTopo}(c) gives a decay rate of $0.131$.
The same two terms give the branch of the spectral watershed near $E_0$,
where $|T_{S_0}|=|T_{S_1}|$ [Fig.~\ref{fig:watershed-3d}(b)].
An energy is excluded from the finite-chain spectrum whenever
$|T_S|>\sum_{S'\ne S}|T_{S'}|$ for some $S$, since the terms cannot then cancel~\cite{Purbhoo2008Lopsidedness}.
The branch near $E_0$ is joined to the bulk watershed in short chains.
It first closes into a ring around $E_0$ at $L=34$, where the two edge-state energies also
traces a separate loop under the flux cycle (Sec.~\ref{sec:flux-winding}).
As $L$ grows, the ring contracts onto $E_0$ at the same asymptotic rate as $\Delta E$.

\subsection{Flux-induced spectral winding}
\label{sec:flux-winding}

The double zero of $\mathcal B_{S_0}$ fixes the limiting energy $E_0$ of
both edge states. At finite $L$, we follow the eigenvalue trajectories through
a flux cycle and measure their net winding about a reference energy near $E_0$. Introduce a coupling
phase $\varphi$ through the cycle
$d_x(\beta)\mapsto e^{i\varphi}d_x(\beta)$ in
Eq.~\eqref{eq:main_topo_model}.  The phase $\varphi$ serves as the synthetic flux.
The modulation multiplies all interorbital terms, including the onsite
coupling and hopping in both directions,
by the same phase factor in the OBC Hamiltonian $H_L(\varphi)$.
The modulation acts throughout the bulk and leaves the OBC truncation
and the diagonal orbital blocks fixed.  The matrices at
$\varphi$ and $\varphi+\pi$ are related by the constant similarity
transformation $\mathbb I_L\otimes\sigma_z$, so their characteristic
determinants are $\pi$-periodic. We choose $E_{\rm ref}=E_0+i\eta$, with real $\eta$,
to keep the reference energy offset from the finite-chain eigenvalues. A point gap at $E_{\rm ref}$
means $\det[E_{\rm ref}-H_L(\varphi)]\neq0$ throughout the cycle~\cite{ding2022nonhermitian}.
When this condition holds, define the flux winding
\begin{equation}
\nu_L(E_{\rm ref})=\frac{1}{2\pi i}\int_0^\pi d\varphi\,
\partial_\varphi\log\det[E_{\rm ref}-H_L(\varphi)].
\label{eq:winding}
\end{equation}
As $\varphi$ runs from zero to $\pi$, the nonzero complex number
$\det[E_{\rm ref}-H_L(\varphi)]$ traces a closed curve.  The
integer $\nu_L$ counts its net counterclockwise turns around the origin,
or equivalently it counts the net winding of the eigenvalue trajectories around
$E_{\rm ref}$.  The
$\pi$-periodicity makes this a complete determinant cycle even
though the Hamiltonians at its endpoints differ by a basis change.
Integrating over $0\leq\varphi\leq2\pi$ counts the determinant cycle twice,
so dividing the integral by $4\pi i$ gives the same winding.  This is a point-gap invariant of the finite-matrix family under
variation of the coupling phase
\cite{shen2018topological,gong2018topological,kawabata2019symmetry,
Song2019RealSpace,Lee2020unraveling,claes2021skin,
LiMuLeeGong2021QuantizedResponse,zhang2019correspondence}.  The invariant is stable under
deformations of this matrix family that keep its point gap open.
Spectral winding of non-Hermitian bands has been observed experimentally
\cite{Wang2021ArbitraryWindings,Zhang2021TwistedWinding,Zhao2025FermiGas,Wang2021EnergyBraiding}.

For the reference energy in Fig.~\ref{fig:figTopo}(d), the winding changes from
zero at $L=33$ to one at $L=34$. At this length the two edge-state energies trace a
separate loop and the bulk trajectories wind once around $E_{\rm ref}$ [panel (e)].
Appendix~\ref{app:flux-evaluation} gives the determinant calculation.

This delayed separation differs from edge-state endocytosis, in which a
zero of a \emph{subleading} boundary prefactor supports an isolated
edge state that is eventually absorbed into the bulk spectrum as the chain grows
\cite{Yuan2026Endocytosis}.  Here the zero belongs to the asymptotically
leading term, so the two edge states persist as $L$ increases.

\section{Conclusions and outlook}
\label{sec:conclusion}

Non-Bloch band theory gives the bulk spectrum of an open chain in the
thermodynamic limit (TDL), but the limiting spectrum alone does not
determine which spectral shapes appear at finite lengths or what sets
the length scales for their evolution.  The exact expansion of the finite-chain determinant
shows how boundary prefactors that drop out of the TDL bands can govern the spectral
evolution over a wide range of lengths.
The same expansion accounts for the logarithmic crossover lengths of the critical NHSE
and for edge-state endocytosis. It also explains how a spectral loop can contract
and re-expand, and how two edge-state energies can form a separate loop under a flux cycle
between consecutive chain lengths.
At each energy, the boundary prefactors and propagation multipliers
together determine when one term overtakes another.  The spectral watershed identifies where terms compete.  Their complex sum vanishes at an eigenvalue.  In the coupled Hatano--Nelson chain, the spectral loop grows along this watershed
toward its TDL loop.

At decoupling, $\mathcal B_S$ vanishes if one orbital block contributes
fewer roots to $S$ than its left boundary has scalar constraints.
For two blocks, a prefactor scales as $\kappa^{2d}$ when first-order coupling
restores all $d$ missing directions in each boundary determinant.
In the coupled Hatano--Nelson example the competing prefactor stays finite and nonzero at
decoupling. The power $2d$ and the positive difference $\Delta_\Lambda$ of propagation rates then fix the
slope of the logarithmic delay familiar from the critical NHSE~\cite{li2020critical,yokomizo2021scaling,qin2023universal,zhang2024observation}.
The same weak coupling can produce very different spectral behavior.
In the model of Eq.~\eqref{eq:main_fig2_direct_model},
$|\mathcal B_{S_0}|$ remains of order one at the same probe energy $E_1$,
and $S_0$ dominates there at every length.

The three-band chain makes the hierarchy of dominant terms visible in the
spectrum. Along the imaginary axis, the watershed branch where the intermediate term
competes with the term leading in short chains descends with increasing $L$, while the branch where
it competes with the asymptotic term ascends. This change explains how successive increases in the
dominant propagation rate at a fixed energy can accompany a reversal in
the imaginary extent of the spectrum.
This contraction and re-expansion can be tested by measuring the complex
admittance spectra of nonreciprocal circuits of increasing length at fixed
couplings \cite{Helbig2020Topolectrical,Su2023SizeDependentCircuit,Guo2024ScaleTailoredCircuit}.
The crossover lengths in Eq.~\eqref{eq:Lstar_def} can guide the choice of hoppings
to bring these stages within experimentally accessible chain lengths.
In a bulk gap, an isolated zero of the leading-order prefactor fixes the
limiting edge-state eigenenergy, even when the corresponding edge levels are absent
or indistinguishable from the bulk spectrum in short chains.  An isolated state supported by a zero of a subleading
prefactor can instead undergo endocytosis as the chain grows~\cite{Yuan2026Endocytosis}.

With the hoppings and OBCs fixed, we evaluate the boundary prefactors
$\mathcal B_S(E)$ and propagation multipliers $\Lambda_S(E)$ only once
at each trial energy and reuse them for every chain length in the scan.
Counting the zeros of $D_L(E)$ inside contours and refining the regions that contain them
yields the full spectrum at each length to any prescribed energy resolution
(Appendix~\ref{app:subset-numerics}).
The complete
boundary matrix then gives the mode profiles at the predicted eigenvalues.
For the clean finite-range block-Toeplitz Hamiltonians considered here,
continuation of the assembled determinant extends the spectral equation
to root degeneracies and singular longest-range hoppings.

The layer construction~\cite{Cobanera2018Interfaces,Yokomizo2023TwoDimensional} used in the generalized Fermi surface framework
\cite{zhang2025algebraic} makes the higher-dimensional application direct.
With a finite transverse section of any size, the block-Toeplitz structure
preserves the determinant expansion for the open sample along the
remaining direction.  Changing the transverse width can itself reverse the direction
of skin accumulation~\cite{YangLee2026TransverseSwitch}.  When all sample dimensions grow together, the blocks
also grow. How the boundary prefactors and the differences of propagation rates scale in that limit,
where the skin effect can become algebraic~\cite{zhang2025algebraic}, remains open.

As the chain grows, bulk levels follow the competition between terms of comparable
magnitude. In a bulk gap, the leading term becomes small near an isolated zero of its
prefactor. Its cancellation against the subleading terms sets how fast the edge levels approach that energy.
Both forms of spectral scaling thus originate in how boundary matching and bulk
propagation set the relative weights and phases of the terms in the finite-chain spectral equation.

\begin{acknowledgments}
S.-Y. Y. thanks Albrecht Böttcher for bringing Widom’s classical work on Toeplitz determinants to his attention.
The authors developed and verified the theoretical derivations and revised the manuscript with assistance from GPT-5.2, GPT-5.6, GPT-6, and Claude Opus 5.5.
They critically evaluated the suggestions provided by these tools.
\end{acknowledgments}

\appendix

\section{Derivation of the exact root-subset expansion}
\label{app:finite-section}

Matching the bulk modes at both boundaries gives $M_L(E)c=0$, where
$M_L(E)$ is the boundary matrix and $c$ contains the mode coefficients.
The eigenvalue condition is $\det M_L(E)=0$.  To recover
$D_L(E)=\det(E-H_L)$ itself, we also need the factor relating the two
determinants.

Appendix~\ref{app:finite-boundary-map} determines this factor and expands
$D_L(E)$ in minors of the left and right boundary matrices $\mathcal L$ and $\mathcal R$
[Eq.~\eqref{eq:app_exterior_boundary_matrix}].
Appendix~\ref{app:proof-equivalence} shows that for each subset $S$ the
resulting prefactor is the projected Green's function (proj-GF) determinant
$\mathcal B_S(E)=\det\mathbb G_{S,\partial}(E)$ on the boundary strip
[Eq.~\eqref{eq:sm_BLambda}].
Appendix~\ref{app:complementary-minor-proof} obtains the expansion
directly by embedding $E-H_L$ in a larger block-Toeplitz matrix and
evaluating a fixed-size minor of the larger matrix's inverse.

We work with invertible longest-range hoppings and distinct finite nonzero
roots, which permit ordinary residue formulas and a nonsingular root
basis.  The HN example in Sec.~\ref{sec:subset-expansion} checks the
normalization explicitly.  Appendix~\ref{app:degree-deficient} treats
singular longest-range hoppings and root degeneracies.

\subsection{Finite-range Hamiltonian and characteristic roots}

We use the Hamiltonian and conventions of Sec.~\ref{sec:key-concepts},
with the regularity condition
\begin{equation}
\det a_{-\mathcal P}\det a_{\mathcal Q}\neq0.
\label{eq:sm_regular}
\end{equation}
Here $H_L$ is the block-Toeplitz truncation of $h$
\cite{GohbergKaashoekLancaster1988MatrixPolynomials,
GohbergLancasterRodman2009MatrixPolynomials}.
Equation~\eqref{eq:sm_regular} ensures that all $p+q$ roots $\beta_j(E)$ of
$\det[E-h(\beta)]=0$ are finite and nonzero.  In a regular root domain where
these roots remain distinct as $E$ varies, $[E-h(\beta)]^{-1}$ has a simple pole at each $\beta_j$.  Root degeneracies are treated by
continuation in Appendix~\ref{app:root-degeneracies}.

For each $p$-element subset $S$, the counterclockwise contour
$\Gamma_S$ of Eq.~\eqref{eq:main-proj-gf} encloses the origin and exactly
the roots indexed by $S$.  The propagation multiplier $\Lambda_S(E)$ defined in
Eq.~\eqref{eq:main_Lambda_product} has the contour representation below,
shown alongside the boundary prefactor of Eq.~\eqref{eq:main-proj-gf}:
\begin{equation}
\begin{aligned}
\Lambda_S(E)
&=
\exp\!\left[
\frac{1}{2\pi i}\oint_{\Gamma_S}
\log\det\!\bigl(E-h(\beta)\bigr)\frac{d\beta}{\beta}
\right],\\
\mathcal B_S(E)
&=
\det\!\left[
\frac{1}{2\pi i}\oint_{\Gamma_S}
\beta^{\mu-\nu}\bigl(E-h(\beta)\bigr)^{-1}
\frac{d\beta}{\beta}
\right]_{\mu,\nu=0}^{\mathcal P-1}.
\end{aligned}
\label{eq:sm_BLambda}
\end{equation}
The second line is the determinant of the $p\times p$ proj-GF
$\mathbb G_{S,\partial}(E)$ on the boundary strip, so $\mathcal B_S=\det\mathbb G_{S,\partial}$.  Here $\mu$ and $\nu$ index positions along the strip, and the
$\mathcal M\times\mathcal M$ matrix in each block acts on the orbital degrees of freedom.  The contour encloses $p$ zeros of $\det[E-h(\beta)]$
and its order-$p$ pole at the origin.  Thus $\det[E-h(\beta)]$ has zero
winding along $\Gamma_S$ and admits a continuous logarithm there.
Changing that branch leaves $\Lambda_S$
unchanged.

With the proj-GF determinants $\mathcal B_S(E)$ above, Eq.~\eqref{eq:expansion} holds for
every $L\geq1$.  This is an exact finite-$L$ identity
\cite{BaxterSchmidt1961Toeplitz,Day1975RationalToeplitz,
widom1974asymptotic,widom1976asymptotic,bottcher2005banded,
bottcher2006toeplitz,BoettcherWidom2006Jacobi}.
Both proofs use right null vectors $u_j$ satisfying
$[E-h(\beta_j)]u_j=0$, with a fixed ordering of the roots.
Write $g(\beta,E)=\beta^{\mathcal P}[E-h(\beta)]$, whose constant
coefficient is $g_0=-a_{-\mathcal P}$.  Each root $\beta_j$ contributes one linear factor $1-\beta/\beta_j$
to $\det g=\det(g_0)\prod_j(1-\beta/\beta_j)$.
To evaluate $\Lambda_S$, write $\det[E-h(\beta)]=\beta^{-p}\det g$.
For each of the $p$ enclosed roots, write
$1-\beta/\beta_s=(-\beta/\beta_s)(1-\beta_s/\beta)$.
The $p$ powers of $\beta$ cancel $\beta^{-p}$.
The logarithms of $1-\beta_s/\beta$ for $s\in S$ are analytic outside
$\Gamma_S$ and vanish at infinity. Those of $1-\beta/\beta_j$ for
$j\notin S$ are analytic inside and vanish at the origin.
Their integrals against $d\beta/\beta$ therefore vanish, leaving
$\Lambda_S=(-1)^p\det(g_0)\prod_{s\in S}\beta_s^{-1}$, as in
Eq.~\eqref{eq:main_Lambda_product}.

\subsection{Proof by expansion of the boundary matrix}
\label{app:finite-boundary-map}

This proof derives the subset expansion from the boundary conditions in
three steps.  First, imposing the OBCs on a superposition of bulk modes
gives a square boundary matrix $M_L(E)$ acting on the mode coefficients.
Its determinant has the same zeros as $D_L(E)$ but differs from it by a
factor that depends on $E$ and $L$.  Second, we find this factor exactly by
computing the amplitudes on the truncated sites from the mode coefficients
in two stages.  Third, a Laplace expansion of the boundary matrix along its
left-boundary rows splits $D_L(E)$ into one term per root subset $S$, in
which $L$ enters only through $\Lambda_S^{L+\mathcal P}$.

The bulk modes $\beta_j^{\,x}u_j$ solve the bulk recurrence.  The open
boundary conditions constrain their superposition~\cite{Beam1993QuasiToeplitz}.  Write the complete bulk solution as
$\psi_x=\sum_{j=1}^{p+q}c_j\beta_j^{\,x-x_0}u_j$, where $x_0$ is an
arbitrary reference cell.  The OBCs require $\psi_x=0$ on the truncated sites at
$x=1-\mathcal P,\ldots,0$ and $x=L+1,\ldots,L+\mathcal Q$.
These boundary conditions can also be imposed using transfer matrices
\cite{Molinari1997TransferMatrices,Molinari2008BlockTridiagonal,
Alase2017,KunstDwivedi2019Transfer}.
The boundary matrix $M_L(E)$ acts on the mode coefficients $c$.
We label the left and right block rows of $M_L(E)$ by $(\ell,x)$ and $(r,x)$,
respectively.  The block column associated with $\beta_j$ is
\begin{equation}
\begin{aligned}
\bigl[M_L(E)\bigr]_{(\ell,x),j}
&=
\sum_{n=x}^{\mathcal P}
\beta_j^{\,x-n-x_0}a_{-n}u_j,
\\
\bigl[M_L(E)\bigr]_{(r,x),j}
&=
\sum_{n=L-x+1}^{\mathcal Q}
\beta_j^{\,x+n-x_0}a_nu_j .
\end{aligned}
\label{eq:app_explicit_boundary_map}
\end{equation}
The first and second lines apply to
$1\leq x\leq\mathcal P$ and
$L-\mathcal Q+1\leq x\leq L$, respectively.  Where the ranges overlap,
the two rows at the same $x$ impose separate boundary constraints.
At each physical site $x$, summing the omitted hopping terms from the left
and right gives the residual of the OBC equation there. For
$L\geq\mathcal P+\mathcal Q$ the two affected ranges are disjoint, so
each boundary row already gives the full residual at its site.
Counting each block row as $\mathcal M$ scalar rows, $M_L$ is a square
matrix of dimension $\mathcal M(\mathcal P+\mathcal Q)=p+q$.
Equation~\eqref{eq:app_MDB_relation} below shows that, in a regular root
domain, $D_L(E)=0$ if and only if $\det M_L(E)=0$.
Both growing and decaying modes enter $M_L(E)c=0$.

To find the factor between $\det M_L(E)$ and $D_L(E)$, we compute the
amplitudes on the truncated sites from the mode coefficients $c$ in two stages.
A square matrix $\Psi$ maps $c$ to the amplitudes on $\mathcal P+\mathcal Q$
consecutive cells, which fix the whole solution of the bulk recurrence.
A map $\mathcal F_L$ then propagates these amplitudes to the truncated sites
at both ends.  The reduced boundary matrix
$M_L^{\mathrm{red}}$ of Eq.~\eqref{eq:app_exterior_boundary_matrix} uses these
amplitudes directly. With the reference site at $x_0=1-\mathcal P$, it is the
product $\mathcal F_L\Psi$.
Its determinant therefore splits into $\det\Psi$, which does not depend on $L$,
and $\det\mathcal F_L$, which we relate to $D_L(E)$ by evaluating one
determinant in two ways.

We first write the
amplitudes of the bulk modes on the $\mathcal P+\mathcal Q$ consecutive
cells $x=x_0,\ldots,x_0+\mathcal P+\mathcal Q-1$ as the columns of the square matrix
\begin{equation}
\Psi(E)=\left[\beta_j^\mu u_j\right]_{
\substack{\mu=0,\ldots,\mathcal P+\mathcal Q-1\\
j=1,\ldots,p+q}}.
\label{eq:app_complete_root_frame}
\end{equation}
Since $a_{\mathcal Q}$ is invertible, the bulk equation at $x$ determines
$\psi_{x+\mathcal Q}$ from the preceding $\mathcal P+\mathcal Q$ amplitudes.
This defines a linear map that advances $\mathcal P+\mathcal Q$ consecutive
amplitudes by one cell.  The map multiplies column $j$ of $\Psi$ by $\beta_j$,
so the columns are its eigenvectors with distinct eigenvalues, and $\Psi$ is invertible.

To relate $\det\mathcal F_L$ to $D_L(E)$, we evaluate one determinant in
two ways, imposing either the OBCs or the bulk recurrence first.
A finite-chain eigenstate must satisfy both the boundary conditions and
the recurrence on the $L$ physical cells.
The residual at cell $x$ is $E\psi_x-\sum_{n=-\mathcal P}^{\mathcal Q}a_n\psi_{x+n}$.
We keep the amplitudes on the truncated sites as variables and form a
square matrix whose rows give, in order, the amplitudes on the left truncated sites,
the $L$ residuals, and the amplitudes on the right truncated sites, with columns in
cell order.  Imposing the OBCs first sets the amplitudes on the truncated sites to
zero, so the $L$ residuals are just $(E-H_L)(\psi_x)_{x=1}^{L}$.
Expanding along the rows that copy the amplitudes on the truncated sites leaves precisely $\det(E-H_L)=D_L(E)$.

Boundary matching instead imposes the recurrence first.  The amplitudes on
cells $1-\mathcal P,\ldots,\mathcal Q$, which we call the initial amplitudes,
determine all subsequent amplitudes through
\begin{equation}
\psi_{x+\mathcal Q}
=a_{\mathcal Q}^{-1}\!\left[
(E-a_0)\psi_x
-\!\sum_{\substack{n=-\mathcal P\\n\neq0}}^{\mathcal Q-1}
a_n\psi_{x+n}\right].
\label{eq:app_bulk_forward_recurrence}
\end{equation}
Define $\mathcal F_L$ by evaluating this solution on the truncated sites $1-\mathcal P\le x\le 0$ and $L+1\le x\le L+\mathcal Q$,
\begin{equation}
\mathcal F_L\,(\psi_x)_{x=1-\mathcal P}^{\mathcal Q}
=\begin{pmatrix}
(\psi_x)_{x=1-\mathcal P}^{0}\\[2pt]
(\psi_x)_{x=L+1}^{L+\mathcal Q}
\end{pmatrix}.
\label{eq:app_exterior_amplitude_map}
\end{equation}
The map $\mathcal F_L$ copies the amplitudes at $1-\mathcal P\le x\le 0$.
It obtains those at $L+1\le x\le L+\mathcal Q$ by advancing the window
$1-\mathcal P,\ldots,\mathcal Q$ by $L$ cells with
Eq.~\eqref{eq:app_bulk_forward_recurrence} and keeping its last $\mathcal Q$ cells.
To factor the square matrix above, first keep the initial amplitudes and
replace the remaining $L$ amplitudes by the $L$ residuals.  The last cell
entering the residual at $x$ is $\psi_{x+\mathcal Q}$, with coefficient
$-a_{\mathcal Q}$, so this triangular map has determinant $\det(-a_{\mathcal Q})^L$.
Next replace the initial amplitudes by the amplitudes on the truncated sites in Eq.~\eqref{eq:app_exterior_amplitude_map} while keeping
the residuals fixed.  Variations of the amplitudes then obey the homogeneous
recurrence, so this step contributes $\det \mathcal F_L$.  Moving the rows for $L+1\le x\le L+\mathcal Q$ past the $L$ residuals restores the original row order
and contributes $(-1)^{\mathcal M L\mathcal Q}$.
Equating the two evaluations gives
\begin{equation}
\det\mathcal F_L=(-1)^{\mathcal M L(\mathcal Q-1)}
\det(a_{\mathcal Q})^{-L}D_L(E).
\label{eq:app_exterior_map_determinant}
\end{equation}

Choose $x_0=1-\mathcal P$.  The amplitudes at $1-\mathcal P\le x\le 0$ and $L+1\le x\le L+\mathcal Q$
are then $M_L^{\mathrm{red}}c$, where the reduced boundary matrix is
\begin{equation}
\begin{aligned}
\mathcal{L}&=\left[\beta_j^\mu u_j\right]_{
\substack{\mu=0,\ldots,\mathcal P-1\\j=1,\ldots,p+q}},\\
\mathcal{R}&=\left[\beta_j^\nu u_j\right]_{
\substack{\nu=0,\ldots,\mathcal Q-1\\j=1,\ldots,p+q}},\\
M_L^{\mathrm{red}}&=\begin{pmatrix}
\mathcal{L}\\ \mathcal{R}\,\operatorname{diag}_{j}\!\left(\beta_j^{L+\mathcal P}\right)
\end{pmatrix}.
\end{aligned}
\label{eq:app_exterior_boundary_matrix}
\end{equation}
It differs from $M_L$ only by the matrices of omitted hoppings that multiply its
left and right rows [Eq.~\eqref{eq:app_boundary_hopping_factors}].
With this $x_0$, $\Psi c$ gives the initial amplitudes at $1-\mathcal P\le x\le\mathcal Q$, and applying $\mathcal F_L$ to them gives $M_L^{\mathrm{red}}c$.
Combining these maps with Eq.~\eqref{eq:app_exterior_map_determinant} gives
\begin{equation}
\begin{aligned}
M_L^{\mathrm{red}}&=\mathcal F_L\Psi,\\
D_L(E)&=(-1)^{\mathcal M L(\mathcal Q-1)}
\det(a_{\mathcal Q})^L\frac{\det M_L^{\mathrm{red}}(E)}{\det \Psi(E)}.
\end{aligned}
\label{eq:app_boundary_normalization}
\end{equation}
The generalized Laplace expansion of $\det M_L^{\mathrm{red}}$ along its
first $p$ scalar rows, which belong to $1-\mathcal P\le x\le 0$, selects a set $S$ of $p$ columns for $\mathcal L_S$.
The remaining columns form $\mathcal R_{S^c}$ after the power
$\beta_j^{L+\mathcal P}$ is taken out of each column $j\in S^c$.  Let $\pi_S$ list first the indices in $S$
and then those in $S^c$, in increasing order within each set.
Its sign is $\operatorname{sgn}(\pi_S)=(-1)^{\sum_{s\in S}s-p(p+1)/2}$,
giving
\begin{equation}
\det M_L^{\mathrm{red}}=
\sum_{|S|=p}\operatorname{sgn}(\pi_S)\det \mathcal{L}_S\det \mathcal{R}_{S^c}
\prod_{j\in S^c}\beta_j^{L+\mathcal P}.
\label{eq:app_boundary_laplace}
\end{equation}
Using the constant and leading coefficients of $\det g$ to evaluate the
product of all roots, we can also write $\Lambda_S$ as
\begin{equation}
\Lambda_S=(-1)^{\mathcal M(\mathcal Q-1)}
\det(a_{\mathcal Q})\prod_{j\in S^c}\beta_j.
\label{eq:app_boundary_multiplier}
\end{equation}
Substitution into Eq.~\eqref{eq:app_boundary_normalization} now yields
\begin{equation}
\begin{aligned}
D_L&=\sum_{|S|=p}\frac{(-1)^{\mathcal M\mathcal P(\mathcal Q-1)}
\operatorname{sgn}(\pi_S)}{\det(a_{\mathcal Q})^{\mathcal P}}\\
&\qquad\times\frac{\det \mathcal{L}_S\det \mathcal{R}_{S^c}}{\det \Psi}\,
\Lambda_S^{L+\mathcal P}.
\end{aligned}
\label{eq:app_boundary_subset_expansion}
\end{equation}
This completes the normalized root-subset expansion by boundary matching.
The prefactor of each term is independent of $L$.  Appendix~\ref{app:proof-equivalence}
identifies the prefactor of each term with the proj-GF determinant $\mathcal B_S$.

The omitted hoppings in Eq.~\eqref{eq:app_explicit_boundary_map} relate
$M_L$ to $M_L^{\mathrm{red}}$.  At $x_0=1-\mathcal P$, with the cells
ordered by increasing $x$ at each boundary, they give
\begin{equation}
 M_L=\begin{pmatrix}U_\ell&0\\0&U_r\end{pmatrix}M_L^{\mathrm{red}} .
\label{eq:app_boundary_hopping_factors}
\end{equation}
For block indices starting at zero, the nonzero triangle of $U_\ell$ has
entries $(U_\ell)_{ij}=a_{-\mathcal P+j-i}$ for $0\le i\le j<\mathcal P$,
and that of $U_r$ has entries $(U_r)_{ij}=a_{\mathcal Q+j-i}$
for $0\le j\le i<\mathcal Q$.  All other blocks vanish.
Thus $U_\ell$ is block upper triangular and $U_r$ is block lower triangular.
Their diagonal blocks $a_{-\mathcal P}$ and $a_{\mathcal Q}$ are invertible
under Eq.~\eqref{eq:sm_regular}, so $M_L c=0$ and $M_L^{\mathrm{red}}c=0$
impose the same conditions.  Taking determinants in the factorization
multiplies $\det M_L^{\mathrm{red}}$ by
$\det(a_{-\mathcal P})^{\mathcal P}\det(a_{\mathcal Q})^{\mathcal Q}$.
For an arbitrary reference cell $x_0$, column $j$ of $M_L$ acquires
the additional factor $\beta_j^{1-\mathcal P-x_0}$.  Substitution of
Eq.~\eqref{eq:app_boundary_normalization} then gives
\begin{multline}
\det M_L(E)=(-1)^{\mathcal M L(\mathcal Q-1)}
\det(a_{-\mathcal P})^{\mathcal P}\det(a_{\mathcal Q})^{\mathcal Q-L}\\
{}\times\left(\prod_{j=1}^{p+q}\beta_j^{1-\mathcal P-x_0}\right)
\det\Psi\,D_L(E).
\label{eq:app_MDB_relation}
\end{multline}
All factors multiplying $D_L$ are nonzero in the regular root domain.
Rescaling any $u_j$ or changing the reference cell $x_0$ therefore only
multiplies $\det M_L$ by a nonzero factor.  Its zeros and their
multiplicities agree with those of $D_L$ for any such choice.

\subsection{Direct proof by complementary-minor reduction}
\label{app:complementary-minor-proof}

Independently, start from the block-Toeplitz form of $E-H_L$.
To reduce the growing finite-chain determinant to a matrix of fixed size,
write $g(\beta,E)=\beta^{\mathcal P}[E-h(\beta)]
=\sum_{k=0}^{\mathcal P+\mathcal Q}g_k\beta^k$ and form the block upper triangular
matrix $\mathcal T_N[g]=(g_{j-i})_{i,j=1}^{N}$, taking $g_k=0$ outside $0\leq k\leq\mathcal P+\mathcal Q$.
Take $N=L+\mathcal P$. Since $g_{\mathcal P+n}=E\delta_{n0}-a_n$,
the first $L$ block rows and last $L$ block columns give $E-H_L$ for every
$L\geq1$. For $L\geq\mathcal P$, the lower left block lies entirely below
the diagonal and is zero.
\begin{equation}
\setlength{\arraycolsep}{2pt}
\begin{aligned}
\mathcal T_{L+\mathcal P}[g]
&=\left(\begin{array}{ccc|cccccc}
g_0&\cdots&g_{\mathcal P-1}&g_{\mathcal P}&\cdots&\cdots&g_{\mathcal P+\mathcal Q}&&0\\
&\ddots&\vdots&\vdots&g_{\mathcal P}&&&\ddots&\\
0&&g_0&\vdots&&\ddots&&&g_{\mathcal P+\mathcal Q}\\
&&&g_0&&&\ddots&&\vdots\\
&&&&\ddots&&&g_{\mathcal P}&\vdots\\
0&&&0&&g_0&\cdots&\cdots&g_{\mathcal P}\\ \hline
&&&&&&g_0&\cdots&\vdots\\
&&&&&&&\ddots&\vdots\\
0&&&0&&&0&&g_0
\end{array}\right)\\
&=\left(\begin{array}{c|c}
\ast&E-H_L\\ \hline
0&\ast
\end{array}\right).
\end{aligned}
\label{eq:app_toeplitz_embedding}
\end{equation}
The vertical line separates the first $\mathcal P$ block columns, and the
horizontal line separates the last $\mathcal P$ block rows.

Jacobi's complementary-minor identity
\cite{bump2002toeplitzminors,BoettcherWidom2006Jacobi,tracy2002toeplitzlike}
expresses the minor for $E-H_L$ through the
complementary minor of $\mathcal T_N[g]^{-1}$.  To find the blocks of this
inverse, expand $g(\beta,E)^{-1}$ about $\beta=0$.  Since
$g_0=-a_{-\mathcal P}$ is invertible, we may write
$g^{-1}=\sum_{n\geq0}f_n(E)\beta^n$, taking $f_n=0$ for $n<0$.
The constant term in $g\,g^{-1}=\mathbb I_{\mathcal M}$ gives
$f_0=g_0^{-1}$.  All higher powers have zero coefficient, so
\begin{equation}
f_n=-g_0^{-1}\sum_{k=1}^{\min(n,\mathcal P+\mathcal Q)}
g_k f_{n-k},\qquad n\geq1.
\label{eq:app_inverse_coefficient_recurrence}
\end{equation}
Place $f_0$ on the block diagonal of an upper triangular matrix, $f_1$
on the first block diagonal above it, and so on.  Multiplying on the left
by $\mathcal T_N[g]$ gives $\sum_{k=0}^{j-i}g_k f_{j-i-k}$ in block
$(i,j)$ for $j\geq i$.  This is exactly the coefficient of $\beta^{j-i}$
in $g\,g^{-1}$, so the product is the identity.  Thus block $(i,j)$ of
$\mathcal T_N[g]^{-1}$ is $f_{j-i}$.
Jacobi's identity therefore selects the unused block columns of $\mathcal T_{L+\mathcal P}[g]$
as rows of its inverse, and the unused block rows as columns. The resulting
matrix $B_L$ has block rows $1+\mu$ and block columns $L+1+\nu$ of the
inverse, with $0\leq\mu,\nu<\mathcal P$. Its $(\mu,\nu)$ block is
$f_{(L+1+\nu)-(1+\mu)}=f_{L+\nu-\mu}$.  The selected scalar columns of
$\mathcal T_{L+\mathcal P}[g]$ are shifted by $p$ from its $\mathcal M L$
selected rows, giving the sign $(-1)^{p\mathcal M L}=(-1)^{pL}$.  Hence
\begin{equation}
\begin{aligned}
D_L(E)
&=(-1)^{pL}\det(g_0)^{L+\mathcal P}\det B_L(E),\\
B_L(E)&=\left[f_{L+\nu-\mu}(E)\right]_{\mu,\nu=0}^{\mathcal P-1}.
\end{aligned}
\label{eq:app_jacobi_reduction}
\end{equation}
To express the entries $f_{L+\nu-\mu}$ of $B_L$ in terms of the bulk
roots, we use Cauchy's formula to write $f_n$ as the integral of
$\beta^{-n-1}g^{-1}\,d\beta/(2\pi i)$ on a small circle about the
origin.  For $n<0$ this integral is zero because $g^{-1}$ is analytic
there.  At infinity $g^{-1}=\mathcal O(\beta^{-\mathcal P-\mathcal Q})$
since $a_{\mathcal Q}$ is invertible.  On a large circle enclosing all roots,
the integral therefore vanishes for $n\geq1-\mathcal P-\mathcal Q$, which includes all
$n=L+\nu-\mu$ in $B_L$ for every $L\geq1$.  Deforming the small circle
into this large circle across the simple roots gives
\begin{equation}
f_n(E)
=-\sum_{j=1}^{p+q}
\beta_j^{-(n+\mathcal P+1)}
u_j\widetilde v_j^{\mathsf T}.
\label{eq:app_inverse_root_expansion}
\end{equation}
Here $u_j$ and $\widetilde v_j^{\mathsf T}$ are the right null vector and
left null row of $E-h(\beta_j)$, with $[E-h(\beta_j)]u_j=0$ and
$\widetilde v_j^{\mathsf T}[E-h(\beta_j)]=0$.  As in
Sec.~\ref{sec:main-block-balance}, the left null row is normalized by the residue,
\begin{equation}
\begin{aligned}
u_j\widetilde v_j^{\mathsf T}
&=\operatorname*{Res}_{\beta=\beta_j}[E-h(\beta)]^{-1}\\
&=\frac{\operatorname{adj}[E-h(\beta_j)]}
{\left.\partial_\beta\det[E-h(\beta)]\right|_{\beta_j}}.
\end{aligned}
\label{eq:main-root-residue}
\end{equation}
At a simple root the residue has rank one.  Here $\operatorname{adj}$ denotes the
adjugate, the derivative is taken at fixed $E$, and $\mathsf T$ denotes an
ordinary transpose.  Rescaling $u_j$ rescales $\widetilde v_j^{\mathsf T}$
inversely so that their outer product is fixed.  For each root $\beta_s$ with $s\in S$,
the right null vector supplies one column of $\mathcal L_S$ and the
residue-normalized left null row supplies the corresponding row of $R_S$.
Including the powers of $\beta_s$ on the boundary strip gives the square
trace matrices
\begin{equation}
\begin{aligned}
\mathcal{L}_S&=\left[\beta_s^\mu u_s\right]_{
  \substack{\mu=0,\ldots,\mathcal P-1\\s\in S}},\\
R_S&=\left[\beta_s^{-(\nu+1)}\widetilde v_s^{\mathsf T}\right]_{
  \substack{s\in S\\\nu=0,\ldots,\mathcal P-1}}.
\end{aligned}
\label{eq:app_trace_frames}
\end{equation}
Collecting these columns and rows for all $p+q$ roots gives the
$p\times(p+q)$ matrix $\mathcal L$ of Eq.~\eqref{eq:app_exterior_boundary_matrix}
and the $(p+q)\times p$ matrix $R$, respectively.  Equation~\eqref{eq:app_inverse_root_expansion} then gives
\begin{equation}
B_L(E)=-\mathcal L\,
\operatorname{diag}_{j}\!\left(\beta_j^{-(L+\mathcal P)}\right)R .
\label{eq:app_BL_factorization}
\end{equation}
The Cauchy--Binet formula matches the columns of $\mathcal L$ indexed by
$S$ with the corresponding rows of $R$, giving
\begin{equation}
\det B_L(E)
=\sum_{|S|=p}\det \mathcal{L}_S\,\det R_S
\prod_{j\in S}\left[-\beta_j^{-(L+\mathcal P)}\right].
\label{eq:app_cauchy_binet}
\end{equation}
To evaluate the proj-GF determinant $\mathcal B_S$ in
Eq.~\eqref{eq:sm_BLambda}, note that its block integrand at the origin is
$\beta^{\mu-\nu+\mathcal P-1}g^{-1}$.  Since
$0\leq\mu,\nu<\mathcal P$, this is analytic at $\beta=0$.
Only the residues at the roots in $S$ contribute, giving
$\mathcal B_S=\det(\mathcal L_S R_S)=\det\mathcal L_S\det R_S$.
Combining Eqs.~\eqref{eq:app_jacobi_reduction},
\eqref{eq:app_cauchy_binet}, and \eqref{eq:main_Lambda_product} gives
the expansion in Eq.~\eqref{eq:expansion}.  The net sign is
$(-1)^{pL}(-1)^p(-1)^{p(L+\mathcal P)}=(-1)^{p(\mathcal P+1)}=1$
because $p=\mathcal M\mathcal P$.

\subsection{Equivalence of the two proofs}
\label{app:proof-equivalence}

The boundary prefactor in Eq.~\eqref{eq:app_boundary_subset_expansion}
is proportional to $\det\mathcal L_S\det\mathcal R_{S^c}$.
Evaluating the contour integral for the proj-GF on $\Gamma_S$ by residues gives
$\mathcal B_S=\det\mathcal L_S\det R_S$.  To identify the two prefactors
for each $S$, we determine the factor relating $\det R_S$ to
$\det\mathcal R_{S^c}$.

The first $q$ rows of $\Psi$ in Eq.~\eqref{eq:app_complete_root_frame}
form the right boundary matrix $\mathcal R$.  If these rows annihilate $R$,
then $R=\Psi^{-1}(\Psi R)$ expresses $\det R_S$ through a single minor
of $\Psi^{-1}$, whose complement in $\Psi$ is $\mathcal R_{S^c}$.
Summing the residues from Eq.~\eqref{eq:main-root-residue} gives
\begin{equation}
(\Psi R)_{\mu\nu}
=\sum_{j=1}^{p+q}\operatorname*{Res}_{\beta=\beta_j}
\left\{\beta^{\mu-\nu-1}[E-h(\beta)]^{-1}\right\},
\label{eq:app_complete_residue_sum}
\end{equation}
where $0\leq\mu<\mathcal P+\mathcal Q$ and $0\leq\nu<\mathcal P$ are
block indices.  The integrand is regular at the origin because
$[E-h(\beta)]^{-1}=\mathcal O(\beta^{\mathcal P})$ and
$\mu-\nu-1\geq-\mathcal P$.  The residue sum therefore equals the
coefficient of $\beta^{-1}$ in the expansion at infinity.  There,
$[E-h(\beta)]^{-1}=-\beta^{-\mathcal Q}a_{\mathcal Q}^{-1}
+\mathcal O(\beta^{-\mathcal Q-1})$.
It follows that $(\Psi R)_{\mu\nu}$ vanishes for $\mu<\mathcal Q+\nu$
and equals $-a_{\mathcal Q}^{-1}$ for $\mu=\mathcal Q+\nu$.
The first $q$ rows of $\Psi R$ therefore vanish.  The last $p$ rows
form a block lower triangular matrix with diagonal blocks
$-a_{\mathcal Q}^{-1}$ and determinant $(-1)^p\det(a_{\mathcal Q})^{-\mathcal P}$.
Since $\Psi$ is invertible, $R$ has rank $p$.

Writing $R=\Psi^{-1}(\Psi R)$ gives $\det R_S$ as this determinant times the
minor of $\Psi^{-1}$ on rows $S$ and the last $p$ columns.
Jacobi's identity gives that minor as $(-1)^{pq}\operatorname{sgn}(\pi_S)\det\mathcal R_{S^c}/\det\Psi$.
Combining the two factors and using
$(-1)^{p(q+1)}=(-1)^{\mathcal M\mathcal P(\mathcal Q-1)}$ gives
\begin{equation}
\det R_S=
\frac{(-1)^{\mathcal M\mathcal P(\mathcal Q-1)}\operatorname{sgn}(\pi_S)}
{\det(a_{\mathcal Q})^{\mathcal P}}
\frac{\det \mathcal{R}_{S^c}}{\det \Psi}.
\label{eq:app_dual_minor_identity}
\end{equation}
Substituting this identity in Eq.~\eqref{eq:app_boundary_subset_expansion}
identifies its prefactor with the proj-GF determinant for each $S$,
\begin{equation}
\begin{aligned}
&\frac{(-1)^{\mathcal M\mathcal P(\mathcal Q-1)}
\operatorname{sgn}(\pi_S)}{\det(a_{\mathcal Q})^{\mathcal P}}
\frac{\det \mathcal{L}_S\det \mathcal{R}_{S^c}}{\det \Psi}\\
&\qquad=\det \mathcal{L}_S\det R_S
=\mathcal B_S.
\end{aligned}
\label{eq:app_equal_subset_coefficients}
\end{equation}
The identity also holds when either minor vanishes.
Appendix~\ref{app:trace-ranks} interprets these zeros at a single boundary.

\section{Constructing states at a single boundary and in a finite chain}
\label{app:coeff-geometry}

This appendix connects a zero of a boundary prefactor to a combination
of bulk modes that satisfies the constraints at a single boundary, then constructs
finite-chain eigenstates by matching both boundaries.  The boundary prefactor
$\mathcal B_S=\det\mathbb G_{S,\partial}$ is the determinant of the bulk
Green's function projected onto a strip of $\mathcal P$ cells.
The residue formula gives $\mathcal B_S=\det\mathcal L_S\det R_S$, which separates
the two boundaries (Appendix~\ref{app:trace-ranks}).

A finite-chain eigenstate must satisfy the constraints at both boundaries.
In Appendix~\ref{app:complete-root-reconstruction}, we therefore solve
$M_L(E)c=0$ for the coefficients of all $p+q$ bulk modes and use them
to reconstruct the state.  This construction also determines the finite-length
corrections to a single-boundary condition.  Where one multiplier is
uniformly largest, the corrections become exponentially small.  When leading
propagation multipliers have equal magnitude, their contributions remain in
the spectral equation.

We work in a regular root domain
(Appendix~\ref{app:finite-section}).

\subsection{Computing boundary prefactors from bulk roots}
\label{app:computing-boundary-coefficients}

To evaluate $\mathcal B_S$ without constructing the finite chain, use the
following Green's-function blocks $G_S^{(n)}(E)$:
\begin{equation}
G_S^{(n)}(E)
=
\frac{1}{2\pi i}\oint_{\Gamma_S}
\beta^n\bigl(E-h(\beta)\bigr)^{-1}\frac{d\beta}{\beta}.
\label{eq:contour-moment}
\end{equation}
With this notation, the proj-GF in Eq.~\eqref{eq:sm_BLambda} is
$\mathbb G_{S,\partial}=[G_S^{(\mu-\nu)}]_{\mu,\nu=0}^{\mathcal P-1}$.
Under Eq.~\eqref{eq:sm_regular}, $[E-h(\beta)]^{-1}=\mathcal O(\beta^{\mathcal P})$
at the origin.  Whenever the integrand there is regular, the residue theorem gives
\begin{equation}
G_S^{(n)}(E)
=
\sum_{s\in S}
\beta_s^{\,n-1}
\frac{\operatorname{adj}\!\bigl(E-h(\beta_s)\bigr)}
{\left.\partial_\beta
\det\!\bigl(E-h(\beta)\bigr)\right|_{\beta=\beta_s}},
\quad n\geq1-\mathcal P .
\label{eq:sm_residue_sum}
\end{equation}
This range includes every block $G_S^{(\mu-\nu)}$ entering the proj-GF in
Eq.~\eqref{eq:sm_BLambda}.  For $n\leq-\mathcal P$ the full contour
integral can also receive a residue at the origin.
For nearest-neighbor hopping, the only block is $G_S^{(0)}$.  Its
determinant gives the boundary prefactor directly,
\begin{equation}
\mathcal B_S(E)=\det\!\left[
\sum_{s\in S}
\frac{\operatorname{adj}[E-h(\beta_s)]}
{\left.\beta_s\partial_\beta\det[E-h(\beta)]\right|_{\beta_s}}
\right].
\label{eq:main-boundary-coefficient}
\end{equation}
Appendix~\ref{app:triband-subsets} uses this expression for the three-band model of
Eq.~\eqref{eq:main-triband-model}.

\subsection{When selected bulk modes can satisfy a boundary condition}
\label{app:trace-ranks}

We first ask whether a combination of the selected bulk modes can satisfy the constraints
at a single boundary.  At each simple root $\beta_s$, the residue of $[E-h(\beta)]^{-1}$ is the outer product
$u_s\widetilde v_s^{\mathsf T}$ of the right null vector and the
residue-normalized left null row [Eq.~\eqref{eq:main-root-residue}]. The block
$G_S^{(\mu-\nu)}$ sums these residues over $s\in S$ with weights $\beta_s^{\mu-\nu-1}$
[Eq.~\eqref{eq:sm_residue_sum}]. Collecting the blocks for $\mathcal P$
consecutive sites gives
\begin{equation}
\begin{aligned}
\mathbb G_{S,\partial}(E)
&=\left[G_S^{(\mu-\nu)}(E)\right]_{\mu,\nu=0}^{\mathcal P-1}
=\mathcal{L}_SR_S,\\
\mathcal B_S(E)&=\det\mathbb G_{S,\partial}(E).
\end{aligned}
\label{eq:app_trace_det}
\end{equation}
Each entry is an $\mathcal M\times\mathcal M$ block given by
Eq.~\eqref{eq:contour-moment}.  Rescaling $u_s$ multiplies its column
in $\mathcal L_S$ and the corresponding row in $R_S$ by reciprocal
factors, so $\mathcal B_S=\det\mathcal L_S\det R_S$ is independent of
the normalization of $u_s$.  The factors have a direct boundary interpretation.  If
$\det \mathcal{L}_S(E)=0$, a nontrivial linear combination of the selected
solutions $\{\beta_s^x u_s:s\in S\}$
vanishes at $x=1-\mathcal P,\ldots,0$.  The
same combination therefore solves the recurrence with left OBC truncation using only
the selected roots.  Equation~\eqref{eq:app_dual_minor_identity} gives
$\det R_S=0$ exactly when $\det \mathcal{R}_{S^c}=0$.  In that case a nonzero
combination of modes in $S^c$ vanishes at $x=L+1,\ldots,L+\mathcal Q$.
Either rank loss makes $\mathcal B_S$ vanish,
and both can occur at the same energy.  These single-boundary interpretations
apply to every subset in a regular root domain, not only to $S_0$.  A localized
semi-infinite solution additionally requires decay into the chain~\cite{Cramer2007Difference}.  Such a solution can exist
even when no sequence of finite-chain eigenvalues approaches its energy~\cite{Jezequel2026AsymptoticEigenstates}.

\subsection{Boundary poles from the projected Green's function}
\label{app:projected-green}

To determine when OBC truncation produces a boundary pole,
consider the bulk Green's function between cells $x,y\in\mathbb Z$~\cite{xue2021simple,hu2023greens,Zirnstein2021GrowingGreen}.
Translation invariance makes the $(x,y)$ block $G_S^{(x-y)}(E)$ depend
only on $x-y$ [Eq.~\eqref{eq:contour-moment}].  The contour
$\Gamma_S$ encloses the origin and the selected roots, so these blocks
satisfy the bulk Green's-function equation
\begin{equation}
E G_S^{(x-y)}-\sum_{n=-\mathcal P}^{\mathcal Q}
a_n G_S^{(x+n-y)}=\delta_{xy}\mathbb I_{\mathcal M}.
\label{eq:app_bulk_green_recurrence}
\end{equation}
Different subsets select different solutions of this equation.  For a general
$S$, the blocks $G_S^{(x-y)}$ need not define a bounded resolvent on the
infinite chain.  The contour defines the entries of $\mathbb G_{S,\partial}$ as $E$
varies with the same roots enclosed.

Choose the strip at cells $0,\ldots,\mathcal P-1$, which is equivalent
to any translated strip.  Adding an onsite potential $\lambda$ there
gives the Green's function $G_{S,\lambda}(x,y;E)$.  Summing repeated scattering from this potential gives the $T$-matrix
$\mathbb T_{S,\lambda}(E)=[\lambda^{-1}\mathbb I_p-\mathbb G_{S,\partial}(E)]^{-1}$
and the identity~\cite{KaladzhyanBena2019TMatrix,Kokkinakis2026Impurity}
\begin{equation}
\begin{aligned}
&G_{S,\lambda}(x,y;E)=G_S^{(x-y)}(E)\\
&\quad+\sum_{\mu,\nu=0}^{\mathcal P-1}G_S^{(x-\mu)}(E)
\bigl[\mathbb T_{S,\lambda}(E)\bigr]_{\mu\nu}
G_S^{(\nu-y)}(E),
\end{aligned}
\label{eq:app_strip_scattering_resolvent}
\end{equation}
where $\mu,\nu$ label the $\mathcal M\times\mathcal M$ blocks of $\mathbb T_{S,\lambda}(E)$.  Taking $|\lambda|\to\infty$ removes the strip~\cite{Roccati2021Impurity}.  For
$x\geq\mathcal P$, this gives the recurrence with OBC truncation at the
left boundary.
Where $\mathbb G_{S,\partial}$ is invertible, the $T$-matrix tends to
$-\mathbb G_{S,\partial}^{-1}$.  On a regular root domain, this limit
has a pole at each isolated solution of
\begin{equation}
\det\mathbb G_{S,\partial}(E)=\mathcal B_S(E)=0.
\label{eq:app_projected_pole_condition}
\end{equation}
At cells outside the strip, a pole appears if the blocks $G_S^{(x-\mu)}$ and
$G_S^{(\nu-y)}$ in
Eq.~\eqref{eq:app_strip_scattering_resolvent} couple those cells to the
singular part of the $T$-matrix.

The Green's-function calculation thus gives the same condition,
$\det\mathcal L_S=0$ or $\det\mathcal R_{S^c}=0$.  Neither
formulation requires the selected roots to lie inside the unit circle.  Physical localization and actual finite-chain eigenvalues also depend on
the mode growth and the opposite boundary.  Below we impose the OBCs at
both ends by solving $M_L(E)c=0$.  The single-boundary condition alone
also cannot decide whether a state supported by a zero of a subleading
prefactor persists or is absorbed into the bulk as $L$
grows~\cite{Yuan2026Endocytosis}.

\subsection{Boundary matching and finite-chain eigenvectors}
\label{app:complete-root-reconstruction}

\begin{figure}[tbp]
    \centering
    \includegraphics[width=\columnwidth]{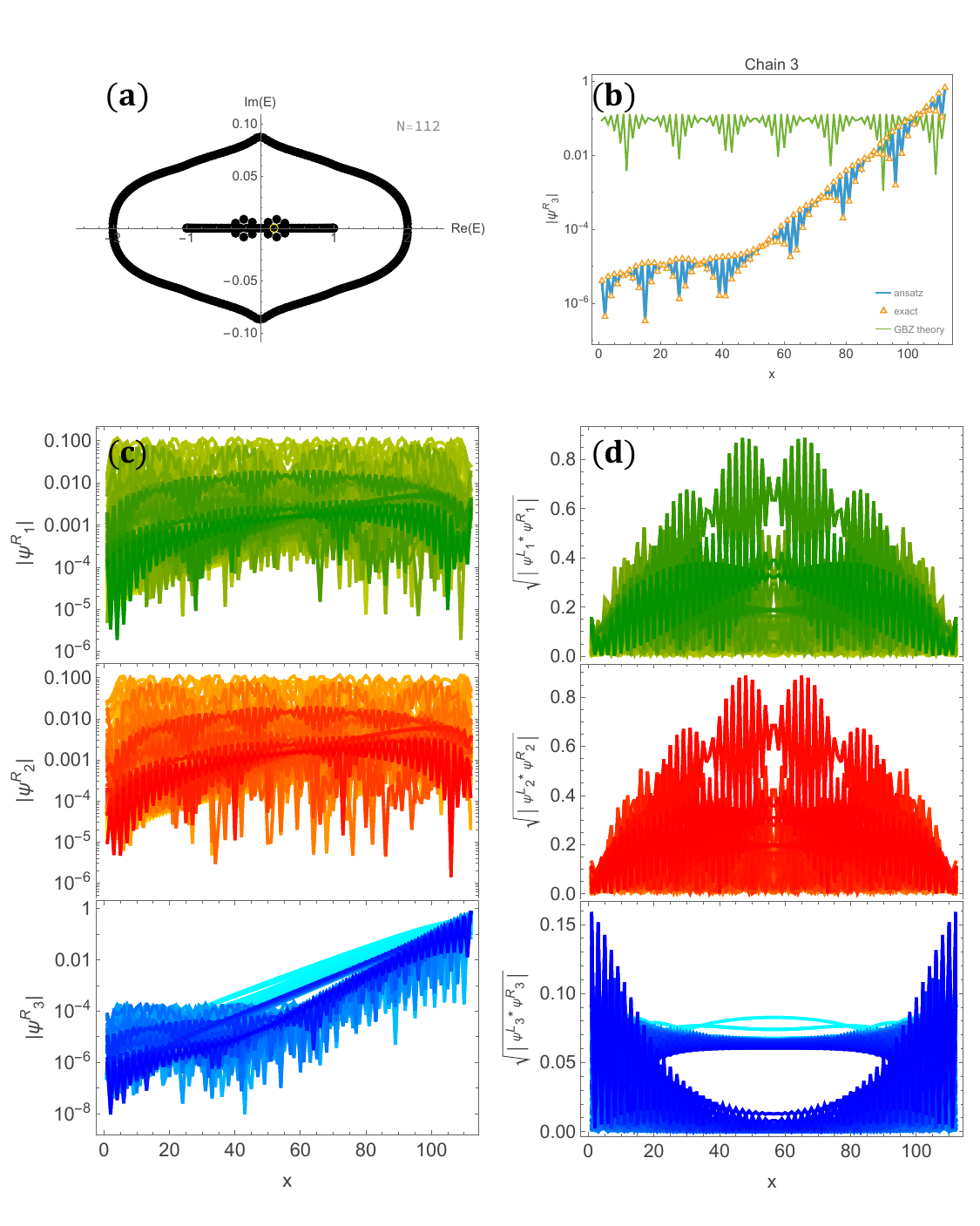}
    \caption{
Open-chain spectrum and eigenstate profiles for the three-band model
of Eq.~\eqref{eq:main-triband-model} with $L=112$ cells,
$\alpha=\gamma=1/2$, $t=17/20$, and $\varepsilon=10^{-3}$.
(a) Open-chain eigenvalues ($N=L$ in the plot). The yellow point marks
$E\simeq0.1881166461$. (b) Right-eigenvector amplitude on orbital 3
(``Chain 3'' in the plot). The blue line (``ansatz'') uses all six
modes and follows the orange triangles (``exact'', direct diagonalization).
The green line (``GBZ theory'') uses the GBZ ansatz, which retains only the
two central roots $\beta_3$ and $\beta_4$ in order of increasing magnitude.
Even with $c_3,c_4$ taken from the full six-mode solution, this two-mode
profile misses the growth in amplitude near the right boundary.
Each profile in (b) is normalized to unit norm
over the cells of orbital 3.
(c),(d) Profiles of all $336$ eigenstates, one curve per state in each
row, with right and left eigenvectors $\psi^R$ and $\psi^L$.  From top to bottom the rows show orbitals $a=1,2,3$.
Panel (c) plots $|\psi^R_{x,a}|$ on a logarithmic scale.
Panel (d) plots $\sqrt{|(\psi^L_{x,a})^*\psi^R_{x,a}|}$ on a linear
scale. In (c),(d) the full eigenvectors satisfy $\sum_{x,a}|\psi^R_{x,a}|^2=1$ and
$(\psi^L)^\dagger\psi^R=1$.
}
\label{fig:mode-reconstruction}
\end{figure}

The trace matrices $\mathcal L_S$ and $R_S$ give the boundary prefactor
$\mathcal B_S=\det\mathcal L_S\det R_S$ for one subset $S$ of $p$ roots.  An eigenvector of the complete finite chain is instead obtained
from all $p+q$ roots at once.  We give that construction here because it
also provides a direct numerical check on the bulk-mode expansion of the eigenvector in
Fig.~\ref{fig:mode-reconstruction}(b).

To reconstruct a finite-chain eigenvector from $M_L$, choose local right-null
vectors $u_j(E)$ on a simply connected regular root domain.  The $p+q$ sequences
$\beta_j^{x-x_0}u_j$ solve the bulk recurrence and span its general
solution in this energy region.  The reference cell $x_0$ is arbitrary because changing it only rescales these sequences by nonzero factors.

When the longest-range hoppings are invertible, imposing the OBCs at both
ends gives $M_L(E)c=0$ for the coefficients of all $p+q$ bulk modes
[Eq.~\eqref{eq:app_explicit_boundary_map}].
Equation~\eqref{eq:app_MDB_relation} gives the normalization relating
$\det M_L(E)$ to $D_L(E)$.

Once an eigenvalue $E_L$ is known, any nonzero vector
$c\in\ker M_L(E_L)$ gives a right eigenvector of $H_L$ at $E_L$ through
\begin{equation}
\psi_x
=\sum_{j=1}^{p+q}
c_j\beta_j(E_L)^{\,x-x_0}u_j(E_L).
\label{eq:app_exact_state_reconstruction}
\end{equation}
Here $x=1,\ldots,L$.  The reconstructed sequence already vanishes
at $x=1-\mathcal P,\ldots,0$ and $x=L+1,\ldots,L+\mathcal Q$.  If it also vanished on every
physical cell, it would be zero on at least
$\mathcal P+\mathcal Q$ consecutive cells.  The invertible matrix
$\Psi$ in Eq.~\eqref{eq:app_complete_root_frame} would then give $c=0$.
After forming
Eq.~\eqref{eq:app_exact_state_reconstruction}, one fixes the physical
normalization, for example
$\sum_{x=1}^{L}\psi_x^\dagger\psi_x=1$.  Left eigenvectors follow from
the same reconstruction applied to the transposed recurrence and can
then be used for a biorthogonal normalization
\cite{Brody2014Biorthogonal,Ashida2020NHPhysics}.

Rescaling $u_j$ rescales $c_j$ inversely, so the contribution
$c_j\beta_j^{x-x_0}u_j$ to $\psi_x$ is unchanged.  The modes are
generally nonorthogonal, so the cell intensity $\psi_x^\dagger\psi_x$
includes interference terms.  The individual $|c_j|^2$ therefore do
not give mode probabilities.

In Fig.~\ref{fig:mode-reconstruction}(b), the six-mode sum in
Eq.~\eqref{eq:app_exact_state_reconstruction} follows the directly
diagonalized profile on the third orbital, including its growth by
several orders of magnitude toward the right boundary.  The two
central roots alone miss this growth.

Exact reconstruction also requires a stable numerical convention at large
$L$, because direct powers in Eq.~\eqref{eq:app_explicit_boundary_map} can
overflow.  We normalize each $u_j$ and divide column $j$ of
$M_L$ by $d_j=\max_y|\beta_j|^{\,y-x_0}$, the maximum over the truncated sites
$y=1-\mathcal P,\ldots,0$ and $y=L+1,\ldots,L+\mathcal Q$.
A rank-revealing QR factorization or an SVD of the rescaled matrix
gives a null vector $\widetilde c$.
The coefficients in Eq.~\eqref{eq:app_exact_state_reconstruction}
are $c_j=\widetilde c_j/d_j$.  The factors $\beta_j^{\,x-x_0}/d_j$ can
be evaluated from their phases and logarithmic magnitudes.  If a common
factor is extracted before summing at a given $x$, it must be restored
before normalizing the profile over all cells.

At a repeated root $\beta_\star$, the modes in
Eq.~\eqref{eq:app_exact_state_reconstruction} can be constructed from
derivatives.  Let $u(\beta)$
be analytic near $\beta_\star$, with $u(\beta_\star)\ne0$ and
$[E-h(\beta)]u(\beta)=\mathcal{O}((\beta-\beta_\star)^m)$.
This root function of order at least $m$ yields the modes
\begin{equation}
\left.
\frac{1}{\ell!}\partial_\beta^\ell
\left[\beta^{\,x-x_0}u(\beta)\right]
\right|_{\beta=\beta_\star},
\qquad
\ell=0,\ldots,m-1 .
\label{eq:app_repeated_root_modes}
\end{equation}
For defective matrix roots, the same columns are obtained from the Jordan
chains of a polynomial linearization.  A degenerate root can have several
independent chains, whose columns must be included separately.  The resulting
generalized Bloch modes contain the expected polynomial factors in $x$.
The mode matrix $\Psi$ and the normalization in
Eq.~\eqref{eq:app_MDB_relation} must be continued together as the roots coalesce.  At the repeated root the simple-pole formula
\eqref{eq:sm_residue_sum} no longer gives the Green's-function blocks $G_S^{(\mu-\nu)}$.
One can therefore construct the modes from these chains or obtain them
by taking limits of linear combinations of modes at nearby simple roots.

\subsection{Finite-length corrections and eigenvalue convergence}
\label{app:finite-length-correction}

The equation $M_L(E)c=0$ enforces the OBCs at every finite length.
Approximating $D_L(E)$ by $\mathcal B_{S_0}\Lambda_{S_0}^{L+\mathcal P}$
requires a bound on the remaining
terms.  Consider a compact energy region where
$\max_{S\neq S_0}|\Lambda_S/\Lambda_{S_0}|\leq\rho<1$ and the
roots remain distinct.  Every $\mathcal B_S$ is bounded there.
The exact finite determinant may be normalized without approximation:
\begin{equation}
\frac{D_L}{\Lambda_{S_0}^{L+\mathcal P}}
=\mathcal B_{S_0}
+\sum_{S\neq S_0}\mathcal B_S
\left(\frac{\Lambda_S}{\Lambda_{S_0}}\right)^{L+\mathcal P}.
\label{eq:app_feedback}
\end{equation}
The sum over subleading subsets describes the finite-length coupling
between the two boundaries and is uniformly $\mathcal{O}(\rho^L)$.
Choose a simple closed curve that lies, together with its interior, in
this region.  There $\mathcal B_{S_0}$ and $\Lambda_{S_0}$ are holomorphic
and $\Lambda_{S_0}$ is nonzero.  If $\mathcal B_{S_0}$ is nonzero on
the curve, the uniform bound and Rouch\'e's theorem give the same
enclosed zero count for $D_L$ and $\mathcal B_{S_0}$ for all sufficiently
large $L$~\cite{GohbergSigal1971Rouche}.  In particular, an isolated
zero of order $m$ attracts $m$ finite-chain eigenvalues within
$\mathcal{O}(\rho^{L/m})$ of that zero.

\subsection{Separating the left and right boundary constraints}
\label{app:one-ended-reductions}

We now examine the two factors in
$\mathcal B_{S_0}=\det\mathcal L_{S_0}\det R_{S_0}$ and bound the remaining
terms in Eq.~\eqref{eq:app_feedback}.  With $|\beta_p|<|\beta_{p+1}|$, we have
$S_0=\{1,\ldots,p\}$, with complement
$S_0^c=\{p+1,\ldots,p+q\}$.  Group the bulk-mode coefficients $c_j$ into $c_{S_0}$ and $c_{S_0^c}$. The $q$
columns of $\mathcal L$ indexed by $S_0^c$ form $\mathcal L_{S_0^c}$
[Eq.~\eqref{eq:app_trace_frames}].
With the reference cell at $x_0=1-\mathcal P$ as in
Appendix~\ref{app:finite-boundary-map}, the left boundary constraints become
\begin{equation}
\mathcal{L}_{S_0}c_{S_0}+\mathcal{L}_{S_0^c}c_{S_0^c}=0.
\label{eq:app_left_trace_elimination}
\end{equation}
If $\mathcal{L}_{S_0}$ is invertible, the boundary fixes rather than removes the
smaller-magnitude modes through
$c_{S_0}=-\mathcal{L}_{S_0}^{-1}\mathcal{L}_{S_0^c}c_{S_0^c}$.
At $\det \mathcal{L}_{S_0}=0$, a nonzero combination supported entirely on
$S_0$ already satisfies the left OBC constraint.  If $\det R_{S_0}(E)\ne0$, then also
$\det\mathcal R_{S_0^c}(E)\ne0$ by Eq.~\eqref{eq:app_dual_minor_identity}.
Under this condition, Eq.~\eqref{eq:app_trace_det} therefore gives
\begin{equation}
\mathcal B_{S_0}(E)=0
\quad\Longleftrightarrow\quad
\det \mathcal{L}_{S_0}(E)=0 .
\label{eq:app_left_B_equivalence}
\end{equation}

To interpret $R_S$ at the right boundary, transpose the left null equation
$\widetilde v_s^{\mathsf T}[E-h(\beta_s)]=0$, which gives
$h(\beta_s)^{\mathsf T}\widetilde v_s=E\widetilde v_s$.  The sequence
$\beta_s^{-x}\widetilde v_s$ is then a bulk mode of the transposed chain
$H_L^{\mathsf T}$, whose hoppings reach $\mathcal P$ cells to the right.
The right OBC of $H_L^{\mathsf T}$ requires the wavefunction to vanish on the
truncated sites $x=L+1,\ldots,L+\mathcal P$. With the last site $x=L$ as the
origin for each mode, its values there are $\beta_s^{-(x-L)}\widetilde v_s$.
Row $s$ of $R_S$ lists these values for $x-L=1,\ldots,\mathcal P$.
Thus $\det R_S=0$ precisely when a nonzero combination of the selected modes
satisfies this right OBC.
By Eq.~\eqref{eq:app_dual_minor_identity}, this happens precisely when
$\mathcal R_{S^c}c_{S^c}=0$ has a nonzero solution, that is, when a nonzero
combination of the modes in $S^c$ satisfies the right OBC of $H_L$.
In the edge-state model of Sec.~\ref{sec:delayed-topology}, reflection
relates the left- and right-boundary solutions at the same energy
[Eq.~\eqref{eq:app_topo_reflection}].

At finite length the two boundaries are coupled by the subleading terms in
Eq.~\eqref{eq:app_feedback}.  Every subset other than $S_0$ replaces at least
one of the first $p$ roots by a root of larger or equal magnitude.
If $|\beta_p|<|\beta_{p+1}|$, the product formula for $\Lambda_S$
therefore gives $|\Lambda_S/\Lambda_{S_0}|\leq
|\beta_p/\beta_{p+1}|$ for $S\ne S_0$.  Equation~\eqref{eq:app_feedback}
then bounds the difference $D_L/\Lambda_{S_0}^{L+\mathcal P}-\mathcal B_{S_0}$
at this energy by
$\mathcal{O}(|\beta_p/\beta_{p+1}|^L)$.  At equal magnitudes the sum must retain
all terms with $|\Lambda_S|=|\Lambda_{S_0}|$.

\subsection{Computing and checking the subset expansion}
\label{app:subset-numerics}

At fixed $E$, the boundary prefactors $\mathcal B_S$ and propagation
multipliers $\Lambda_S$ can be computed without diagonalizing $H_L$:

\begin{enumerate}
\item In the regular case, solve the degree-$(p+q)$ polynomial
$\beta^p\det[E-h(\beta)]=0$, obtained by clearing negative powers,
and sort its finite nonzero roots by magnitude only for labeling.
\item Enumerate the $\binom{p+q}{p}$ subsets.  Evaluate
$\Lambda_S$ from Eq.~\eqref{eq:main_Lambda_product}.  Assemble the
blocks $G_S^{(\mu-\nu)}$ from Eq.~\eqref{eq:sm_residue_sum} into the proj-GF
$\mathbb G_{S,\partial}=[G_S^{(\mu-\nu)}]_{\mu,\nu=0}^{\mathcal P-1}$ and take
its determinant as in Eq.~\eqref{eq:app_trace_det} to obtain $\mathcal B_S$.
\item Retain complex values, not only their magnitudes.  Reconstruct
$D_L$ from Eq.~\eqref{eq:expansion}, and compare it with a direct
finite-matrix determinant at representative $L$.
\item Use logarithmic magnitudes only for the upper-envelope construction in
Appendix~\ref{app:dominance-bounds}.  To sum the complex terms, subtract the largest value of
$\log|\mathcal B_S\Lambda_S^{L+\mathcal P}|$ from all log magnitudes, retain
their phases, and restore the common factor after summation.
\end{enumerate}

These direct checks are essential near root degeneracies, equal-magnitude
roots, and cancellations.  A small error in an individual large term can otherwise
be amplified when several subset contributions nearly cancel.  Increase
arithmetic precision until the assembled determinant, or a contour zero
count near an eigenvalue, is stable.  Rescaling alone does not control
cancellation error. For a full spectral scan, start with a contour enclosing all
$\mathcal M L$ eigenvalues, for example a circle of radius greater than $\|H_L\|$.
The winding of $D_L(E)$ around zero along a positively oriented contour counts
the enclosed eigenvalues with multiplicity~\cite{Delves1967Zeros}. Subdivide the enclosed region,
placing boundaries away from zeros, and refine each region with a nonzero count
to the desired energy resolution~\cite{Beyn2012Integral}.

\section{Extending the determinant identity to singular hoppings and root degeneracies}
\label{app:degree-deficient}

The finite-chain determinant $D_L(E)=\det(E-H_L)$ remains well defined when a longest-range
hopping matrix is singular or characteristic roots coincide.  This
appendix explains how to evaluate the exact expansion in those cases.
As a longest-range hopping matrix becomes singular, the coefficient of
$\beta^{-p}$ or $\beta^q$ in $\chi(\beta,E)=\det[E-h(\beta)]$ can
vanish, sending roots to zero or infinity~\cite{Tisseur2001Quadratic}.
The number of finite nonzero roots can therefore change while the
boundary conditions still involve the cells $x=1-\mathcal P,\ldots,0$ and
$x=L+1,\ldots,L+\mathcal Q$.  The projected Green's function
$\mathbb G_{S,\partial}$ in $\mathcal B_S=\det\mathbb G_{S,\partial}$
therefore remains a $p\times p$ matrix, with $p=\mathcal M\mathcal P$
\cite{GohbergLancasterRodman2009MatrixPolynomials,
GohbergKaashoekLancaster1988MatrixPolynomials}.

When roots approach $\beta=0$, the residue at the origin can contribute
to the entries $G_S^{(\mu-\nu)}$ of $\mathbb G_{S,\partial}$.  Inverting
$\beta$ gives the corresponding contribution for roots that escape to infinity.

We count the roots that approach zero or infinity by perturbing the two
longest-range hopping matrices~\cite{widom1974asymptotic,Koekenbier2026SingularBlocks}.  Summing all subset terms before taking
the perturbation to zero recovers $D_L(E)$.  When finite roots coincide,
their combined contribution to a Green's-function block $G_S^{(n)}$ can be evaluated on
a fixed contour enclosing them all.

\subsection{Root counts at zero and infinity}

We first count the finite nonzero roots that remain when a hopping
matrix is singular.
A consistent root count requires an open energy region in which
$\chi(\beta,E)$ is not identically zero as a function of $\beta$, its
orders at $0$ and $\infty$ do not change, and neither $\beta=0$ nor
$\beta=\infty$ is a zero.
In such a region, define
\begin{equation}
\begin{aligned}
\widetilde p&=-\operatorname{ord}_{\beta=0}
\chi(\beta,E),\\
\widetilde q&=-\operatorname{ord}_{\beta=\infty}
\chi(\beta,E).
\end{aligned}
\label{eq:app_actual_orders}
\end{equation}
Here $\operatorname{ord}$ is the integer multiplicity of a zero,
with a negative value for a pole.
In this region, the hopping ranges $\mathcal P$ and $\mathcal Q$ imply
$0\leq\widetilde p\leq p=\mathcal M\mathcal P$ and
$0\leq\widetilde q\leq q=\mathcal M\mathcal Q$.
The inequalities can be strict because determinant-level cancellation may
remove the highest Laurent power even though individual entries retain it.
At other energies, $\chi(\beta,E)$ can have a zero at $\beta=0$ or
$\beta=\infty$, or
$\chi(\beta,E)$ can vanish identically in $\beta$, as at a flat-band
energy.  Such energies are treated by continuation through $D_L(E)$,
rather than by applying these nonnegative root counts directly.

For distinct finite roots, this zero and pole structure can be written
locally, up to
a nonzero $E$-dependent factor, as
\begin{equation}
\chi(\beta,E)\propto\beta^{-\widetilde p}
\prod_{j=1}^{\widetilde p+\widetilde q}
[\beta-\beta_j(E)],
\label{eq:app_degree_divisor}
\end{equation}
with finite, nonzero, simple roots $\beta_j$.  Thus
$\widetilde p+\widetilde q$, rather than $p+q$, is the number of such
roots.  The left boundary still imposes $p=\mathcal M\mathcal P$
scalar conditions on the amplitudes at $x=1-\mathcal P,\ldots,0$.

\subsection{Recovering the exact determinant by regularization}

Among the $\widetilde p+\widetilde q$ finite nonzero roots, choose
$\widetilde p$ with index set $S$.  Let $\Gamma_S$ enclose the origin
and precisely these roots.  The contour definitions
\eqref{eq:sm_BLambda} and \eqref{eq:contour-moment} still apply: the
$\widetilde p$ zeros balance the order-$\widetilde p$ pole, allowing a
continuous logarithm on the contour.  These contour formulas alone do not
guarantee that summing over the finite-root subsets gives $D_L(E)$ for
every $L\geq1$.

To recover the exact finite-chain determinant, choose invertible $W_-$
and $W_+$ such that $W_+^{-1}W_-$ has distinct eigenvalues.  Perturb the two longest-range hopping matrices. The resulting determinant is
\begin{equation}
\chi_\tau(\beta,E)=
\det\!\left[E-h(\beta)
+\tau(\beta^{-\mathcal P}W_-+\beta^{\mathcal Q}W_+)\right].
\label{eq:app_perturbed_characteristic_det}
\end{equation}
For sufficiently small $\tau\ne0$ the perturbed chain has $p+q$
simple roots, as shown below.  For each $L\geq1$, summing over its
$p$-root subsets and then taking $\tau\to0$ gives
\begin{equation}
D_L(E)=\lim_{\tau\to0}\sum_{|S|=p}
\mathcal B_{S,\tau}(E)\Lambda_{S,\tau}(E)^{L+\mathcal P}.
\label{eq:app_reduced_degree_sum}
\end{equation}
Here $\mathcal B_{S,\tau}$ and $\Lambda_{S,\tau}$ are the prefactor and
multiplier of the perturbed chain.  The perturbation preserves the hopping ranges
and hence the exponent $L+\mathcal P$.  The determinant in each $\mathcal B_{S,\tau}$ is still $p\times p$.

For each sufficiently small $\tau\ne0$, the expansion in
Appendix~\ref{app:finite-section} equals the determinant of the perturbed
finite chain.  That determinant is polynomial in the hopping entries and
therefore tends to $D_L$ as $\tau\to0$.

\subsection{Root counts under the hopping perturbation}

To use the simple-root expansion as $\tau\to0$, we need the roots of
$\beta^p\chi_\tau(\beta,E)$ to be distinct for all sufficiently small
nonzero $\tau$.  At fixed $E$ its discriminant is a polynomial in $\tau$,
so one value with distinct roots suffices to rule out an identically
vanishing discriminant.  Such a value is easiest to find at large $|\tau|$, where
$\tau^{-\mathcal M}\beta^p\chi_\tau(\beta,E)$ tends coefficientwise to
$\det(W_-+\beta^{\mathcal P+\mathcal Q}W_+)$.  Its limiting roots are
the $(\mathcal P+\mathcal Q)$th roots of the distinct nonzero eigenvalues
of $-W_+^{-1}W_-$.  The discriminant of $\beta^p\chi_\tau$ and its
constant and leading coefficients are therefore nonzero polynomials in
$\tau$.  For all sufficiently small $\tau\ne0$ the perturbed chain has
invertible longest-range hoppings and simple roots.

The first question is how many roots this regularization adds near the origin.
The argument principle gives the count without labeling individual roots.
Choose $r>0$ so that
$\chi(\beta,E)$ has no zero in $0<|\beta|\leq r$, uniformly on a
compact subset of the energy region in which
Eq.~\eqref{eq:app_actual_orders} holds.  If $N_0(\tau)$ counts the zeros of
$\chi_\tau$ in $|\beta|<r$, then
\begin{equation}
\begin{aligned}
N_0(\tau)-p
&=\frac{1}{2\pi i}\oint_{|\beta|=r}
\partial_\beta\log\chi_\tau(\beta,E)\,d\beta\\
&\longrightarrow
\frac{1}{2\pi i}\oint_{|\beta|=r}
\partial_\beta\log\chi(\beta,E)\,d\beta
=-\widetilde p .
\end{aligned}
\label{eq:app_degree_origin_count}
\end{equation}
Because both sides are integers, for all sufficiently small nonzero
$\tau$, $N_0(\tau)=p-\widetilde p$. These roots collapse to the
origin.  Applying the same calculation in the variable $1/\beta$
near $1/\beta=0$ shows that exactly
$q-\widetilde q$ roots escape to infinity.  The remaining
$\widetilde p+\widetilde q$ roots converge to the finite roots
$\beta_j$ of Eq.~\eqref{eq:app_degree_divisor}.

This root count explains why the continuation must use a fixed contour.
For a chosen $S$, the contour $\Gamma_S$ encloses the entire
$(p-\widetilde p)$-root cluster created near the origin and the
regularized roots converging to the roots indexed by $S$.  Uniform convergence of the
regularized Bloch Hamiltonian on $\Gamma_S$ then gives the contour limits in
Eqs.~\eqref{eq:sm_BLambda} and \eqref{eq:contour-moment}.  No contour has to pass between roots whose
separation vanishes with $\tau$.

\subsection{Why the subset terms must be summed before the limit}

It is tempting to retain only those regularized $p$-root subsets that
contain every collapsing root and no escaping root.  Each such subset
selects $\widetilde p$ finite roots in the limit $\tau\to0$.
The other subsets can still contribute at fixed $L$.
By the root-product formula, $\Lambda_{S,\tau}\to0$ if $S$ omits a
collapsing root or includes an escaping root.  Its prefactor
$\mathcal B_{S,\tau}$ is built from
residues at roots approaching $\beta=0$ or $\beta=\infty$ and can
contain compensating negative Puiseux powers, that is, negative powers
in fractional-power expansions in $\tau$~\cite{Kato1995Perturbation}.  The individual subset term
can therefore leave a finite contribution or fail to have a finite limit
at fixed $L$.  In Eq.~\eqref{eq:app_reduced_degree_sum}, summing
$\mathcal B_{S,\tau}\Lambda_{S,\tau}^{L+\mathcal P}$ over all subsets
allows any divergent pieces to cancel.  The limit $\tau\to0$ then gives
$D_L(E)$ independently of the choice of $W_-$ and $W_+$.

\subsection{The residue at the origin in the projected Green's function}

To evaluate $\mathcal B_S=\det\mathbb G_{S,\partial}$ from the
$\widetilde p$ selected finite roots, we must also account for the
residue at the origin.  By the residue theorem, each Green's-function block $G_S^{(n)}$ in
Eq.~\eqref{eq:contour-moment} decomposes as
\begin{equation}
\begin{aligned}
G_S^{(n)}
&=\operatorname*{Res}_{\beta=0}
\left\{\beta^{n-1}[E-h(\beta)]^{-1}\right\}\\
&\quad+
\sum_{s\in S}
\operatorname*{Res}_{\beta=\beta_s}
\left\{\beta^{n-1}[E-h(\beta)]^{-1}\right\}.
\end{aligned}
\label{eq:app_degree_origin_moment}
\end{equation}
Under Eq.~\eqref{eq:sm_regular}, the first line vanishes for
$n=\mu-\nu$, $0\leq\mu,\nu<\mathcal P$, and the finite-root
factorization in Appendix~\ref{app:coeff-geometry} follows.  When
$a_{-\mathcal P}$ is singular, the residue at $\beta=0$ can be nonzero.
In that case the finite-root sum in the second line gives only part of
$G_S^{(\mu-\nu)}$.  Both lines are needed to form $\mathbb G_{S,\partial}$
before taking its determinant.

The same reasoning treats roots that escape to infinity.  After
$\beta\mapsto\beta^{-1}$, $\widetilde q$ plays the role of $\widetilde p$,
and the residue at $\beta^{-1}=0$ gives the contribution of the
$q-\widetilde q$ escaping roots to the Green's-function blocks in the coordinate $1/\beta$.
This makes the continuation symmetric between the two boundaries even though
the blocks $G_S^{(\mu-\nu)}$ are evaluated on the left boundary strip.

\subsection{Root degeneracies and changes in root count}
\label{app:root-degeneracies}

The finite-chain determinant $D_L(E)$ remains well defined at a root degeneracy,
where two or more characteristic roots coincide.  If the degenerate roots
remain separated from $0$ and $\infty$, evaluating the Green's-function block $G_S^{(n)}(E)$ on a fixed contour
enclosing all the coalescing roots gives a function analytic in $E$.
At coalescence their combined contribution is given by the residue
of the integrand at the common root.  A root-subset
contour that separates roots within the cluster cannot be retained at the
degeneracy.  We therefore sum the subset terms
$\mathcal B_S\Lambda_S^{L+\mathcal P}$ before taking $E$ to the
degeneracy.  When propagation multipliers coincide, their combined
contribution can acquire a polynomial factor in $L$.  For example,
the scalar HN chain with $t_R=t_L=t$ has a double root at $E=2t$, where
Eq.~\eqref{eq:scalar-two-subsets} gives
$D_L(2t)=(L+1)t^L$ when we add the two terms and take $E\to2t$.

At fixed $L$, the finite-chain determinant $D_L(E)=\det(E-H_L)$ is a polynomial
in $E$ and is analytic even where either pole order $\widetilde p$ or $\widetilde q$ changes.
Compute the orders from Eq.~\eqref{eq:app_actual_orders} in each region where
they are constant. Choose contours enclosing complete root clusters, evaluate
the Green's-function blocks $G_S^{(n)}$ for the perturbed chain, and take the
limit of the sum in
Eq.~\eqref{eq:app_reduced_degree_sum}.  The result is verified against
$\det(E-H_L)$.  Sorting roots by magnitude alone is insufficient near
such a transition because it does not identify the complete cluster
collapsing to zero or escaping to infinity.

\section{Dominant-term approximation and thermodynamic limit}
\label{app:envelope}
\label{sm:envelope}

How far apart must the two largest terms
$T_S=\mathcal B_S\Lambda_S^{L+\mathcal P}$ be in magnitude for the leading
term to approximate $D_L(E)$ to a given accuracy?  The upper envelope $\max_S\mathcal H_S(E,L)$ of Sec.~\ref{sec:finite-geometry}
gives the largest log magnitude at each length.  Its separation from the second largest bounds the error and gives a necessary
condition for cancellation at an eigenvalue.  Away from the limiting
bulk spectrum and prefactor zeros, we then distinguish the last crossover
length $L^\ast_{\rm last}(E)$ from the length required for the spectral
potential $\Phi_L(E)$ to come within a given tolerance of its TDL value $\Phi_\infty(E)$.

\subsection{Finding dominance intervals and bounding the approximation error}
\label{app:dominance-bounds}

The logarithmic magnitude of each term is $\mathcal H_S=\log|T_S|$, as in
Eq.~\eqref{eq:HS_def}.
If $\mathcal B_S=0$, we set $\mathcal H_S=-\infty$.

Let $\mathcal H_{(1)}\geq\mathcal H_{(2)}$ be the two largest log
magnitudes at $(E,L)$.  For a nonzero term $T_S$ of largest magnitude,
the triangle inequality bounds the error relative to $|T_S|$ by
\begin{equation}
\frac{|D_L-T_S|}{|T_S|}
\leq \left[\binom{p+q}{p}-1\right]
e^{\mathcal H_{(2)}-\mathcal H_{(1)}}.
\label{eq:sm_gap_bound}
\end{equation}
At an eigenvalue $D_L=0$, the left-hand side equals one.  A necessary
condition for cancellation is therefore
\begin{equation}
\mathcal H_{(1)}(E,L)-\mathcal H_{(2)}(E,L)
\leq\log\!\left[\binom{p+q}{p}-1\right].
\label{eq:main-inclusion}
\end{equation}

For two subsets with distinct slopes, Eq.~\eqref{eq:Lstar_def}
gives the length at which the two log magnitudes are equal.  Only
intersections on the upper envelope change which term is largest.

To find the lengths at which each term dominates, sort the nonvanishing terms by increasing
$\log|\Lambda_S|$.  Among parallel lines, keep the highest intercept,
retaining every subset label if several lines coincide there.  Build
the envelope from left to right.  Intersect each new line with the last
line on the envelope.  If their crossing precedes the length where that
last line first dominates, remove the last line and repeat.  Otherwise,
append the new line at the crossing.  The resulting intervals, restricted
to physical integer lengths, identify the largest individual terms.
Coincident lines have equal magnitudes throughout their interval, but each
term still enters the determinant with its own phase.

\subsection{Complex cancellation and eigenvalues}

Let $S_*$ and $S_*'$ label the two largest terms in magnitude at a given
$(E,L)$, with $|T_{S_*}|\geq|T_{S_*'}|$ and $T_{S_*}\ne0$.  At an eigenvalue, isolating $T_{S_*'}$ in
Eq.~\eqref{eq:main-subset-cancellation} bounds the error in the
two-term cancellation,
\begin{equation}
\left|1+\frac{T_{S_*'}}{T_{S_*}}\right|
\leq \epsilon_2,\qquad
\epsilon_2=\sum_{S\notin\{S_*,S_*'\}}\frac{|T_S|}{|T_{S_*}|}.
\label{eq:sm-two-term-remainder}
\end{equation}
For $\epsilon_2<1$, the ratio $T_{S_*'}/T_{S_*}$ lies in the disk
of radius $\epsilon_2$ centered at $-1$.  Its magnitude is at least
$1-\epsilon_2$, and its phase differs from $\pi$ by at most
$\arcsin\epsilon_2$ modulo $2\pi$.  Thus a small total weight of the
remaining terms controls both approximations.  If only two terms are
nonzero, $\epsilon_2=0$ and their cancellation is exact.

Equal slopes require separate care.  If a group of terms shares a common
multiplier magnitude $|\Lambda_S|$, factoring out $|\Lambda_S|^{L+\mathcal P}$ leaves a finite,
length-dependent phase sum.
At a particular $L$ these terms can cancel.  Their individual magnitudes,
and hence the upper envelope, are unaffected by this cancellation.

\subsection{The spectral potential in the thermodynamic limit}
\label{app:ronkin-limit}

The dominance bounds also control the approach of the spectral potential $\Phi_L(E)=L^{-1}\log|D_L(E)|$ to its TDL
value $\Phi_\infty(E)$.  To obtain its correction at finite length, suppose
$S_0=\{1,\ldots,p\}$ and
$\max_{S\neq S_0}|\Lambda_S/\Lambda_{S_0}|\leq\rho<1$ throughout a
compact energy region.
Assume the roots are distinct, the prefactors are bounded, and
$\mathcal B_{S_0}$ is bounded away from zero.  The subleading sum in
Eq.~\eqref{eq:app_feedback} is then uniformly $\mathcal{O}(\rho^L)$.
Taking the logarithm gives
\begin{equation}
\begin{aligned}
\Phi_L(E)&=\log|\Lambda_{S_0}(E)|+\frac{\mathcal P\log|\Lambda_{S_0}(E)|+\log|\mathcal B_{S_0}(E)|}{L}\\
&+\mathcal{O}(\rho^L/L).
\end{aligned}
\label{eq:main-potential-correction}
\end{equation}
Thus $\Phi_L\to\log|\Lambda_{S_0}|$, while the boundary prefactor
remains in the leading $1/L$ correction.  A small nonzero prefactor
requires the subleading sum to become small relative to it before this
expansion is accurate.  The $\mathcal O(\rho^L/L)$ remainder bounds the
error after the explicit $1/L$ correction is included.  To guarantee a
given tolerance for $|\Phi_L-\Phi_\infty|$ throughout the compact region,
one must bound the sum of that correction and the remainder.
The resulting convergence length can differ from a two-term magnitude crossing.

The Vi\`ete relation gives
$\prod_{j=1}^{p+q}|\beta_j|=|\det a_{-\mathcal P}/\det a_{\mathcal Q}|$.
Substitution into Eq.~\eqref{eq:main_Lambda_product} yields
\begin{equation}
\log|\Lambda_{S_0}(E)|
=
\log|\det a_{\mathcal Q}|
+\sum_{j=p+1}^{p+q}\log|\beta_j(E)|.
\label{eq:sm_TDL_roots}
\end{equation}
Under Eq.~\eqref{eq:sm_regular}, Jensen's formula identifies
$\log|\Lambda_{S_0}(E)|$ with the one-dimensional Ronkin minimum over the logarithmic radius
$\eta=\log|\beta|$ at every $E$.  Where $|\Lambda_{S_0}|>|\Lambda_S|$ for all
$S\ne S_0$ and
$\mathcal B_{S_0}\neq0$, this minimum also gives the limit
\begin{equation}
\Phi_\infty(E)
=\min_{\eta\in\mathbb R}\frac{1}{2\pi}\int_0^{2\pi}
\log\left|
\det\!\bigl(E-h(e^{\eta+i\theta})\bigr)
\right|d\theta.
\label{eq:sm_Ronkin}
\end{equation}
This connects the characteristic-root construction to the spectral
potential in the TDL and its Laplacian
\cite{schmidt1960toeplitz,Hirschman1967Spectra,Tilli1998,
bottcher2006toeplitz,DuitsKuijlaars2007Equilibrium,
Delvaux2011BlockToeplitz,basor2019modified,
ForsbergPassareTsikh2000Amoebas,PassareRullgard2004Amoebas,
xiong2024graph,wang2024amoeba}.

To establish the minimization directly, factor the characteristic Laurent
polynomial into its $p+q$ roots and its order-$p$ pole at the origin.
Jensen's formula evaluates the angular average explicitly:
\begin{equation}
\begin{aligned}
&\frac{1}{2\pi}\int_0^{2\pi}
\log\left|\det[E-h(e^{\eta+i\theta})]\right|d\theta\\
&\qquad=\log|\det a_{\mathcal Q}|-p\eta
+\sum_{j=1}^{p+q}\max\{\eta,\log|\beta_j|\}.
\end{aligned}
\label{eq:app-ronkin-root-average}
\end{equation}
At each $\eta=\log|\beta_j|$, the slope increases by the number of roots with
that magnitude, counted with multiplicity.  Between the $p$th and $(p+1)$th
magnitudes the enclosed-root count is $p$, canceling the pole contribution,
so the slope is zero and the convex average attains its minimum.  When
these two adjacent root magnitudes are equal, this interval contracts to a point,
with the same minimum by continuity.  Evaluating the root factors gives
Eq.~\eqref{eq:sm_TDL_roots}.

This Ronkin minimum equals the spectral potential $\Phi_\infty(E)$ wherever
the leading multiplier is unique in magnitude and its prefactor is nonzero.  At an
isolated zero of the leading-order prefactor, the pointwise limit must be
treated separately.  If that prefactor vanishes identically in a
decoupled model, the surviving terms with largest multiplier magnitude must
be retained with their phases.  In multiband systems one must therefore
check $\mathcal B_{S_0}$ before identifying the Ronkin minimum with
$\Phi_\infty(E)$.  Reference~\cite{KaneshiroPeters2026WienerHopf} analyzes the
amoeba formulation of multiband chains through Wiener--Hopf factorization.
Pointwise convergence of the logarithm away from zeros is distinct from
convergence of the spectral measure: a fixed number of isolated edge states has vanishing weight per cell, while the potential can remain
singular at their energies.  Even a group of real eigenvalues whose number grows as
$\sqrt L$ can have vanishing weight per cell~\cite{Li2026MesoscopicRealSpectra}.
At fixed $E$ each nonzero prefactor gives
a term $\log|\mathcal B_S|/L$ that vanishes in the TDL and controls part of
the finite-length correction.

\subsection{The GBZ condition and caveats for the envelope}
\label{sm:caveats}

Where the subsets
$\{1,\ldots,p\}$ and $\{1,\ldots,p-1,p+1\}$ have nonzero prefactors, equality of their multiplier magnitudes $|\Lambda_S|$
gives
\begin{equation}
|\beta_p(E)|=|\beta_{p+1}(E)|.
\label{eq:main-gbz-condition}
\end{equation}
This is the usual GBZ condition
\cite{yao2018edge,yokomizo2019non,YokomizoMurakami2020PTEP,
yang2020nonhermitian,wang2025topology,Xu2026GBZSpectralApproach}.  At finite length the spectral equation
$D_L(E)=0$ depends on the relative magnitudes and phases of the full
terms $T_S$.

Equal-magnitude roots can remain distinct complex numbers.  Degenerate roots
coincide in value and require a different treatment.  The following
distinctions are important when applying the envelope:

\begin{enumerate}
\item Equal-magnitude leading multipliers, associated generically with
$|\beta_p|=|\beta_{p+1}|$, remove the unique asymptotically dominant
subset and require all terms with that leading magnitude to be kept.
\item Root degeneracies invalidate the simple-residue expression
\eqref{eq:sm_residue_sum}.  At a degeneracy, $D_L(E)$ is obtained by
adding the subset terms before taking the limit from nearby simple roots.
\item At fixed energy, a small nonzero $|\mathcal B_S|$ lowers the
intercept of the corresponding line.  If $\mathcal B_S=0$, the term
drops out of $D_L(E)$ at every length.
\item The product $\mathcal B_S=\det\mathcal L_S\det R_S$ assumes distinct roots and
\eqref{eq:sm_regular}.  Singular longest-range hopping matrices instead use
the actual zero and pole orders and the contour continuation of
Appendix~\ref{app:degree-deficient}.
\end{enumerate}

\section{Coupling-dependent prefactors and crossover lengths}
\label{app:triband}
\label{sm:triband}

We derive which boundary prefactors $\mathcal B_S=\det\mathcal L_S\det R_S$
vanish when orbital blocks decouple, how
weak coupling between blocks restores them, and which crossover lengths result.
At decoupling, the residue $u_s\widetilde v_s^{\mathsf T}$ of
$[E-h(\beta)]^{-1}$ at each simple root $\beta_s$ has support only in its
orbital block.  If a subset supplies too few roots to one block, both
$\mathcal L_S$ and $R_S$ lose rank.  Coupling between blocks can supply the missing directions in
both matrices.  For longer-range hopping, each orbital
contributes one direction per cell in the boundary strip.

The two-band prefactor table supplies the cHN data used in
Sec.~\ref{sec:subset-expansion} and its crossover in
Sec.~\ref{sec:finite-geometry}.  The three-band model then provides
a quantitative application with a weakly coupled scalar block.  The
parameter sweeps identify which changes preserve the successive dominance of
$S_5$, $S_2$, and $S_0$ at the probe energy.

\subsection{Which subset terms survive at decoupling}
\label{app:block-balance}

At the decoupled point of Eq.~\eqref{eq:main-reducible-blocks},
$\det[E-h(\beta,0)]$ factorizes into the $N_{\rm b}$ block determinants
$\det[E-h^{(j)}(\beta)]$.  Each simple root therefore belongs to a definite block, and its rank-one
residue has support only in that block.

For the prefactor to be nonzero, each block must supply enough independent
columns of $\mathcal L_S$ and rows of $R_S$.  In Eq.~\eqref{eq:app_trace_frames}, the orbitals of block $j$ occupy
$m_j\mathcal P$ rows of $\mathcal L_S$ and $m_j\mathcal P$ columns of
$R_S$, while the roots in $S^{(j)}$ supply $|S^{(j)}|$ columns of
$\mathcal L_S$ and $|S^{(j)}|$ rows of $R_S$.  Both determinants can be
nonzero only if $|S^{(j)}|=m_j\mathcal P$ for every block $j$
[Eq.~\eqref{eq:main-block-balance}].

Because $\sum_j|S^{(j)}|=p=\sum_jm_j\mathcal P$, a deficit in one block is
necessarily accompanied by an excess in another.  If
Eq.~\eqref{eq:main-block-balance} fails, at least one diagonal block of
$\mathcal{L}_SR_S$ is rank deficient, so $\mathcal B_S(E,0)=0$.
If it holds, ordering the roots and orbitals by block makes $\mathcal{L}_S$
and $R_S$ block diagonal with square blocks, and the boundary prefactor
factorizes,
\begin{equation}
\mathcal B_S(E,0)
=\prod_{j=1}^{N_{\rm b}}
\mathcal B^{(j)}_{S^{(j)}}(E).
\label{eq:app_block_factorization}
\end{equation}
Here $\mathcal B^{(j)}_{S^{(j)}}$ is the boundary prefactor for the isolated
block $h^{(j)}$.  Thus only subsets with the required number of roots from
every block can contribute at decoupling.

The two-orbital example in Sec.~\ref{sec:main-block-balance} follows
immediately.  This rule is invariant under a constant similarity
transformation because it concerns the rank of the projected Green's
function $\mathbb G_{S,\partial}=\mathcal L_S R_S$.

\subsection{How weak coupling between blocks lifts the rank deficiency}
\label{app:block-underfill}
\label{sm:reducible}

To determine how a vanishing boundary prefactor reappears away from the
decoupled point, weakly couple the blocks.  For two blocks, write
\begin{equation}
E-h(\beta,\kappa)=
\begin{pmatrix}
E-h^{(1)}(\beta)&\kappa V_{12}(\beta)\\
\kappa V_{21}(\beta)&E-h^{(2)}(\beta)
\end{pmatrix},
\label{eq:app_weak_blocks}
\end{equation}
where the second block has dimension $m_2$.  The case
$\mathcal P=1$ makes the scaling transparent.  Track a subset continuously
to $\kappa=0$ that contains $m_2-d$ roots of the $E-h^{(2)}$
factor, with $d>0$.  At the decoupled point the selected residues span at
most $m_2-d$ directions in the second block.

The missing directions in the second block must come from roots of the
first block.  To find the power of $\kappa$ that each such root supplies,
evaluate the right and left null equations at a simple root
$\beta_s(\kappa)$ continued from the first block.  Write
$A_2=E-h^{(2)}(\beta_s)$.
Since the second block is invertible at $\beta_s(0)$, $A_2^{-1}$ stays
bounded as $\kappa\to0$.  The residue of $[E-h(\beta)]^{-1}$ at $\beta_s$ is
$u_s\widetilde v_s^{\mathsf T}$, with right and left null equations
$[E-h(\beta_s)]u_s=0$ and $\widetilde v_s^{\mathsf T}[E-h(\beta_s)]=0$.
Write $u_s^{(j)}$ and $\widetilde v_s^{(j)}$ for their components in block $j$.  The second block row of the
right equation and the second block column of the left equation give
\begin{equation}
\begin{aligned}
u_s^{(2)}&=-\kappa A_2^{-1}V_{21}u_s^{(1)},\\
\widetilde v_s^{(2)\mathsf T}
&=-\kappa\widetilde v_s^{(1)\mathsf T}V_{12}A_2^{-1}.
\end{aligned}
\label{eq:app_block_inverse}
\end{equation}
With a smooth normalization of $u_s$, the block-2 components of its column
in $\mathcal L_S$ and of the corresponding row in $R_S$ are both
$\mathcal O(\kappa)$.  Only $m_2-d$ selected roots come from the second
block.  In each term of the determinant expansion for $\mathcal L_S$, at least $d$ of
the $m_2$ second-block rows must therefore take entries from first-block
roots.  The same count applies to the second-block columns of $R_S$.
Each determinant is $\mathcal O(\kappa^d)$, giving
$\mathcal B_S=\mathcal O(\kappa^{2d})$ by Eq.~\eqref{eq:app_equal_subset_coefficients}.
The leading power is $2d$ when the coefficients of $\kappa^d$ in both
determinants are nonzero.  Symmetry can force either coefficient to vanish.

The same counting extends to several blocks and to
$\mathcal P>1$.  For both $\det\mathcal L_S$ and $\det R_S$ to be nonzero, coupling between
blocks must supply the missing directions in each matrix. At decoupling, block
$j$ lacks at least $m_j\mathcal P-|S^{(j)}|$ directions when it supplies fewer
than $m_j\mathcal P$ roots.  If all matrix elements between blocks
scale with a common $\kappa$, then
$\mathcal B_S=
\mathcal{O}\!\left(\kappa^{2\sum_j\max\{m_j\mathcal P-|S^{(j)}|,0\}}\right)$.
If two blocks couple only through intermediate blocks, each step between
blocks contributes a factor of $\kappa$.  For directed couplings the number
of steps can differ for $\det\mathcal L_S$ and $\det R_S$, so their powers
must be counted separately.  Different subsets can thus have very
different boundary prefactors even when their root magnitudes are comparable.

At $\kappa=0$, the term of a subset $S$ that is not block-complete, one that
violates Eq.~\eqref{eq:main-block-balance}, is absent from the upper envelope.  For a prefactor with leading power $2d$,
the line $\mathcal H_S$ reappears with intercept $\log|\mathcal B_S|=2d\log|\kappa|+\mathcal O(1)$.
A block-complete term $S_j$ whose prefactor remains nonzero at decoupling has a
finite intercept.  If the difference in slopes
$\log|\Lambda_S/\Lambda_{S_j}|$ tends to a finite positive limit as $\kappa\to0$,
Eq.~\eqref{eq:main-structural-delay} gives a crossing length for the two
terms proportional to $\log(1/|\kappa|)$.

\subsection{Supplemental details for the two-band model}
\label{app:chn-coefficients}

The cHN illustration in Sec.~\ref{sec:subset-expansion} is evaluated
directly from Eq.~\eqref{eq:main_fig1_model}.  Multiplying its
characteristic equation by $\beta^2$ gives the quartic equation for $\beta$
\begin{equation}
\begin{aligned}
&\left[(E-\tfrac12)\beta-\tfrac12\beta^2-1\right]\\
&\quad\times\left[(E+\tfrac12)\beta-\beta^2-\tfrac12\right]
-\delta^2\beta^2=0.
\end{aligned}
\label{eq:main-chn-roots}
\end{equation}
Order the four roots of Eq.~\eqref{eq:main-chn-roots} by magnitude.
For each two-root subset $S$, the propagation
multiplier is $\Lambda_S=1/(2\prod_{s\in S}\beta_s)$, and
Eq.~\eqref{eq:main-boundary-coefficient} gives its boundary prefactor.
Summing $\mathcal B_S\Lambda_S^{L+1}$ gives the finite determinant.
In particular, the complete sum yields $D_1(E)=E^2-1/4-\delta^2$.

At $\delta=0$ and $E_1=0.5+0.25i$, roots 1,2 belong to the
second orbital and roots 3,4 to the first.  The prefactors of
$\{1,2\}$ and $\{3,4\}$ therefore vanish.  Table~\ref{tab:chn-subsets}
gives all six prefactor and multiplier magnitudes after restoring the
weak coupling $\delta=10^{-3}$.  The magnitude ratio of the
$\{1,2\}$ term to the $\{1,3\}$ term is
$2.726\times10^{-5}$ at $L=12$ and $3.943\times10^3$ at $L=80$.
Comparison with all six terms confirms the dominant subsets used in
Sec.~\ref{sec:subset-expansion}.

\afterpage{%
\begin{table}
\caption{Magnitudes of the boundary prefactors and propagation multipliers for the six
subsets of Eq.~\eqref{eq:main_fig1_model} at $\delta=10^{-3}$ and
$E_1=0.5+0.25i$.  Root indices are ordered by increasing magnitude.}
\label{tab:chn-subsets}
\begin{ruledtabular}
\begin{tabular}{ccc}
$S$&$|\mathcal B_S|$&$|\Lambda_S|$\\
\hline
$\{1,2\}$&$4.82311\times10^{-7}$&$0.999999$\\
$\{1,3\}$&$0.642569$&$0.758568$\\
$\{1,4\}$&$0.642569$&$0.533626$\\
$\{2,3\}$&$0.642569$&$0.468493$\\
$\{2,4\}$&$0.642569$&$0.329568$\\
$\{3,4\}$&$4.82311\times10^{-7}$&$0.250000$
\end{tabular}
\end{ruledtabular}
\end{table}
}%

\subsection{Determining the three-band dominance sequence}
\label{app:triband-subsets}

The two-band prefactors illustrate one delayed crossover.  To resolve
the successive crossovers of the three-band Hamiltonian in
Eq.~\eqref{eq:main-triband-model}, take
$\alpha=\gamma=1/2$, $t=17/20$, and $\varepsilon=10^{-3}$.
Here $\mathcal M=3$ and
$\mathcal P=\mathcal Q=1$, so the six roots generate
$\binom63=20$ subset terms.  At $E_{\rm b}=0.087\,i$, the roots ordered by
magnitude are
\begin{equation}
\begin{aligned}
\beta_1&\simeq-0.916791i, & \beta_2&\simeq-0.957430i,\\
\beta_3&\simeq 1.04446i,  & \beta_4&\simeq 1.09075i,\\
\beta_5&\simeq-1.12641i,  & \beta_6&\simeq 1.22876i.
\end{aligned}
\label{eq:sm_triband_roots}
\end{equation}

Of the twenty terms, the three subsets in
Eq.~\eqref{eq:main-triband-subsets} support the upper envelope.
Their boundary prefactors $\mathcal B_S$ and propagation multipliers
$\Lambda_S$ determine the ranges of chain length
$L\leq61$, $62\leq L\leq111$, and $L\geq112$ used in
Sec.~\ref{sec:triband-dominance}:

\begin{equation}
\begin{aligned}
|\Lambda_{S_5}|&\simeq0.545369,&
|\mathcal B_{S_5}|&\simeq6.58252\times10^1,\\
|\Lambda_{S_2}|&\simeq0.594946,&
|\mathcal B_{S_2}|&\simeq2.79531\times10^{-1},\\
|\Lambda_{S_0}|&\simeq0.641623,&
|\mathcal B_{S_0}|&\simeq5.62719\times10^{-5}.
\end{aligned}
\label{eq:sm_triband_BLambda}
\end{equation}
Equation~\eqref{eq:Lstar_def} gives $L_1^\ast\simeq61.7719$ and
$L_2^\ast\simeq111.6798$, so the dominant subset changes at the integer
sizes $L=62$ and $L=112$, as shown in Fig.~\ref{fig:fig3}(b).

The subscripts give the positions of these subsets in decreasing
$|\Lambda_S|$, counted from zero.  The observed dominance sequence therefore cannot be
inferred from adjacent entries in a list sorted by
$|\Lambda_S|$.  Only the upper envelope including all boundary prefactors gives the
correct sequence.

The small prefactor $|\mathcal B_{S_0}|$ follows from the decoupled limit.
At $\varepsilon=0$, the third orbital decouples from the
upper $2\times2$ block.  The roots selected by $S_0$ all approach roots of
that block.  Their weighted residue sum $G_{S_0}^{(0)}$ has support only in
the two-orbital block, so its determinant $\mathcal B_{S_0}$ vanishes
[Eq.~\eqref{eq:main-boundary-coefficient}].

Weak coupling restores this term only at second order.  For small nonzero
$\varepsilon$, the three roots in $S_0$ supply the scalar-block component only through
coupling to the two-orbital block.  Equation~\eqref{eq:main-rank-defect-scaling}, with
$\kappa=\varepsilon$ and $d=1$, gives the quadratic suppression
reported in Sec.~\ref{sec:triband-dominance}.
Each of $S_2$ and $S_5$ contains one scalar-block root and two
roots from the two-orbital block.  Their prefactors remain nonzero at
$\varepsilon=0$.  At $\varepsilon=10^{-3}$, Eq.~\eqref{eq:sm_triband_BLambda}
gives $|\mathcal B_{S_5}/\mathcal B_{S_0}|\simeq1.17\times10^6$,
while $|\Lambda_{S_0}/\Lambda_{S_5}|\simeq1.18$.  Section~\ref{sec:breathing-spectra}
uses the complex sum in Eq.~\eqref{eq:expansion} to follow the spectral
contraction and re-expansion at these parameters.

\begin{figure}[!t]
    \centering
    \includegraphics[width=\columnwidth]{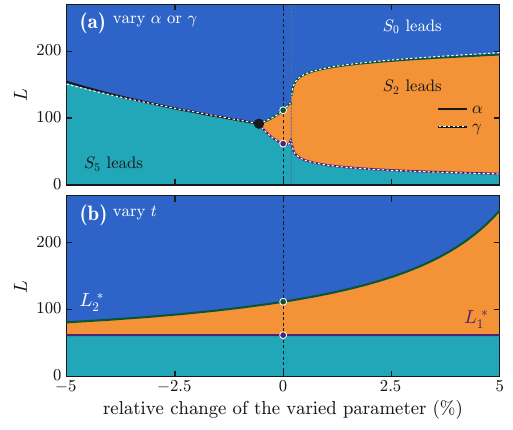}
    \caption{
Crossover lengths at $E_{\rm b}=0.087i$ when one parameter of
Eq.~\eqref{eq:main-triband-model} varies about $\alpha=\gamma=1/2$,
$t=17/20$, with $\varepsilon=10^{-3}$.
(a) Decreasing $\alpha$ (solid) or $\gamma$ (white dashes) closes the
$S_2$ interval at the black dots. Near the dotted line ($+0.19\%$),
the interval closes and reopens below the resolution of (a)
(Appendix~\ref{app:triband-stability}).
(b) As $t$ varies, $S_2$ first dominates at $L=62$ throughout the sweep. The first
integer length at which $S_0$ dominates ranges from $81$ to $249$. Cyan, orange, and blue mark the short-,
intermediate-, and long-chain regimes. At $0\%$ change, the dominant
subsets in these regimes are $S_5$, $S_2$, and $S_0$, respectively,
and the colored dots mark the two crossovers. A color also covers terms that tie
throughout a dominance interval.
Purple and green curves bound the $S_2$ interval. The black curve marks
the direct crossover to $S_0$. The curves show
continuous crossover lengths obtained from all twenty terms.
}
\label{fig:parameter-sweeps}
\end{figure}

\subsection{Which parameter changes preserve successive crossovers}
\label{app:triband-stability}

To determine which parameter changes preserve the sequence $S_5\to S_2\to S_0$,
we start from $\alpha=\gamma=1/2$ and $t=17/20$ and vary one parameter
at a time by up to $5\%$ in either direction.
We compare all twenty term magnitudes as functions of $L$ at fixed
$E_{\rm b}=0.087i$ and $\varepsilon=10^{-3}$. Root degeneracies satisfy $\chi=\partial_\beta\chi=0$, with
$\chi(\beta,E)=\det[E-h(\beta)]$ as in Appendix~\ref{app:degree-deficient}.

Decreasing either $\alpha$ or $\gamma$ by about $0.56\%$ closes the
intermediate $S_2=\{1,2,5\}$ interval. At each closure, the terms for
$\{1,3,5\}$, $S_2$, and $S_0$ have equal magnitude between $L=91$ and $L=92$.
The first integer length at which $S_0$ dominates is then $L=92$.
Varying $t$ preserves the $S_2$ interval and moves its upper end [Fig.~\ref{fig:parameter-sweeps}(b)].

Increasing either $\alpha$ or $\gamma$ by about $0.19\%$ also closes the
$S_2$ interval, but only briefly [Fig.~\ref{fig:parameter-sweeps}(a)].
While the interval is closed, the central roots $\beta_3$ and $\beta_4$
coalesce, bringing $E_{\rm b}$ onto the TDL curve. The inner roots
$\beta_1$ and $\beta_2$ coalesce next. As the parameter increases further,
$S_2$ again dominates over a finite range of $L$ while $E_{\rm b}$
remains on the TDL curve.

\subsection{How coupling controls the intermediate dominance interval}
\label{app:triband-coupling-windows}

The separate sweeps above keep the weak coupling $\varepsilon$ between the
third orbital and the two-orbital block fixed.
Varying that coupling reveals how the intermediate dominance interval opens
and closes.  Figure~\ref{fig:triband-coupling-windows} follows the twenty subset terms
as $\varepsilon$ varies at the same probe energy $E_{\rm b}=0.087i$.
The prefactor $|\mathcal B_{S_0}|$ scales quadratically with
$\varepsilon$, while $|\mathcal B_{S_2}|$ and
$|\mathcal B_{S_5}|$ approach nonzero constants.  The differences in
propagation rates $\log|\Lambda_{S_0}/\Lambda_{S_2}|$ and
$\log|\Lambda_{S_2}/\Lambda_{S_5}|$ remain finite and positive over
the coupling range shown.

\afterpage{%
\begin{figure}[!t]
\centering
\includegraphics[width=\columnwidth]{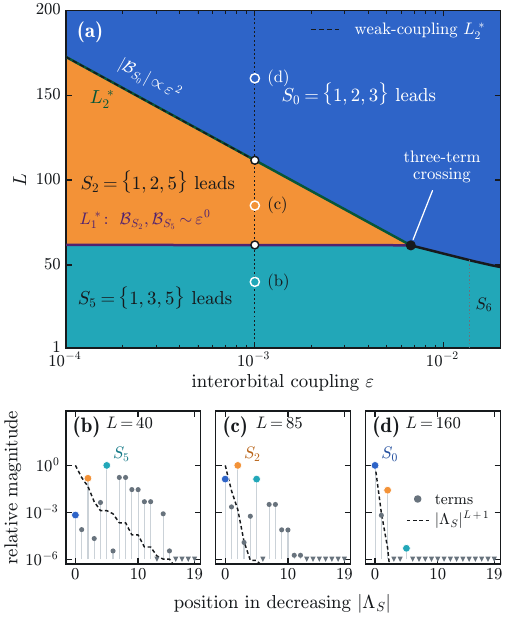}
\caption{Width of the intermediate dominance interval versus interorbital coupling
$\varepsilon$ for Eq.~\eqref{eq:main-triband-model} at
$\alpha=\gamma=1/2$, $t=17/20$, and $E_{\rm b}=0.087i$.
(a) Shading identifies the largest of the twenty terms.  Subset labels
rank $|\Lambda_S|$ at each coupling, starting at zero.  At the gray
dotted segment ($\varepsilon\simeq1.37\times10^{-2}$), the subset
$\{1,3,5\}$ that dominates in short chains changes rank from $S_5$ to $S_6$.
The $S_5$--$S_2$ (purple) and $S_2$--$S_0$ (green) curves meet at the black point,
$\varepsilon\simeq6.70\times10^{-3}$. The crossing lies between $L=61$
and $L=62$, so at this coupling $S_0$ first dominates an integer-length
chain at $L=62$.
For larger $\varepsilon$ the solid black curve marks
the direct crossover from $\{1,3,5\}$ to $S_0$.
The black dashed curve is the weak-coupling prediction for $L_2^\ast$
from Eq.~\eqref{eq:Lstar_def}, an increase of about 61 cells per decade
of decreasing $\varepsilon$.  Open circles mark the crossovers at $\varepsilon=10^{-3}$.
(b)--(d) At the three colored points on the line $\varepsilon=10^{-3}$ in (a) ($L=40,85,160$), dots
show $|\mathcal B_S\Lambda_S^{L+1}|$ and dashed curves show
$|\Lambda_S|^{L+1}$, each divided by its own maximum over subsets.
Colors identify the three subsets that lead along this line.  Downward
triangles mark values below $10^{-6}$.}
\label{fig:triband-coupling-windows}
\end{figure}
}

For the three-subset sequence, $S_2$ dominates between
$L_1^\ast$ and $L_2^\ast$.  Its interval exists only when
$L_1^\ast<L_2^\ast$, with the full upper envelope also checking that
none of the remaining seventeen terms overtakes it.  As
$\varepsilon\to0$, the $S_5$-to-$S_2$ crossing approaches
$L_1^\ast\simeq61.78$, while the final crossing grows as
$\log(1/\varepsilon)$.  Their difference therefore grows with the
same logarithmic slope $2/\Delta_\Lambda\simeq26.47$, where
$\Delta_\Lambda=\lim_{\varepsilon\to0}\log|\Lambda_{S_0}/\Lambda_{S_2}|$
[Eq.~\eqref{eq:main-structural-delay}].
The dashed curve in Fig.~\ref{fig:triband-coupling-windows}(a) checks the
corresponding weak-coupling prediction for $L_2^\ast$ against the
full upper envelope.

Increasing $\varepsilon$ shrinks the intermediate interval.  At its closure,
$\mathcal H_{S_5}=\mathcal H_{S_2}=\mathcal H_{S_0}$ at the common crossover,
and every other term has smaller magnitude.  For larger $\varepsilon$ in the
displayed scan, the envelope switches directly from $\{1,3,5\}$ to $S_0$.

At $\varepsilon=10^{-3}$,
Fig.~\ref{fig:triband-coupling-windows}(b)--(d) resolves the term magnitudes
at one length in each interval.  The dominant term moves from $S_5$ at
$L=40$ to
$S_2$ at $L=85$, then to $S_0$ at $L=160$.  In each panel the two
largest term magnitudes are separated by a finite gap.  Since the
magnitudes vary continuously with the model parameters, small changes
preserve the dominant subset at each of these lengths.
The multiplier magnitude is largest for $S_0$, but the boundary
prefactors delay its dominance and allow the intervening subset to lead.

Thus the boundary prefactors control the number of dominance intervals
even while the three bulk multipliers remain ordered.  This is a
fixed-energy statement about term competition.  The spectrum follows from
$D_L(E)=0$.

\section{Edge-state convergence and flux winding}
\label{app:topology}
\label{sm:topology}

In the two-band model of Eq.~\eqref{eq:main_topo_model}, the left and right
boundary determinants $\det\mathcal L_{S_0}$ and $\det\mathcal R_{S_0^c}$
each have a simple zero at $E_0=1/3$.  Together they give a double zero of
the leading-order prefactor $\mathcal B_{S_0}$.  Near $E_0$, $|\Lambda_{S_0}|$
is uniformly larger than the other multiplier magnitudes, so two finite-chain
eigenvalues approach the double zero.  The largest subleading term in the normalized determinant
$D_L/\Lambda_{S_0}^{L+1}$ sets their rate of approach.  For the flux winding $\nu_L(E_{\rm ref})$ of Sec.~\ref{sec:flux-winding}, we follow the full finite-chain determinant
as the coupling phase varies and check that the point gap at $E_{\rm ref}$
stays open throughout the cycle.

\subsection{Boundary DOS and bulk DOS}
\label{app:boundary-coefficient-charge}

To count isolated zeros of $\mathcal B_{S_0}$ with their multiplicities,
we take the Laplacian of its logarithmic magnitude.  In an
energy region where the roots are simple, $\mathcal B_{S_0}\not\equiv0$, and $|\Lambda_{S_0}|$ is uniformly
larger than every other $|\Lambda_S|$, define the boundary DOS
\begin{equation}
\rho_{\mathcal B}(E)
\coloneqq
\frac{1}{2\pi}\nabla_E^2
\log|\mathcal B_{S_0}(E)|.
\label{eq:app_boundary_weight_density}
\end{equation}
An isolated zero of multiplicity $m$ contributes weight $m$ to
$\rho_{\mathcal B}$.  Because the roots are simple in this region, the
prefactor is analytic and has no poles.
If a different subset has the largest $|\Lambda_S|$ in a neighboring
region, evaluate Eq.~\eqref{eq:app_boundary_weight_density} separately
using the prefactor of the leading subset in each region.  Taking the
Laplacian across a curve where the leading multiplier changes can produce
a contribution along that curve even if neither prefactor vanishes there.
At a root degeneracy the Green's-function block $G_S^{(n)}$ can be continued on
a fixed contour enclosing all the coalescing roots, as in
Appendix~\ref{app:root-degeneracies}.

\begin{figure*}
    \centering
    \includegraphics[width=\textwidth]{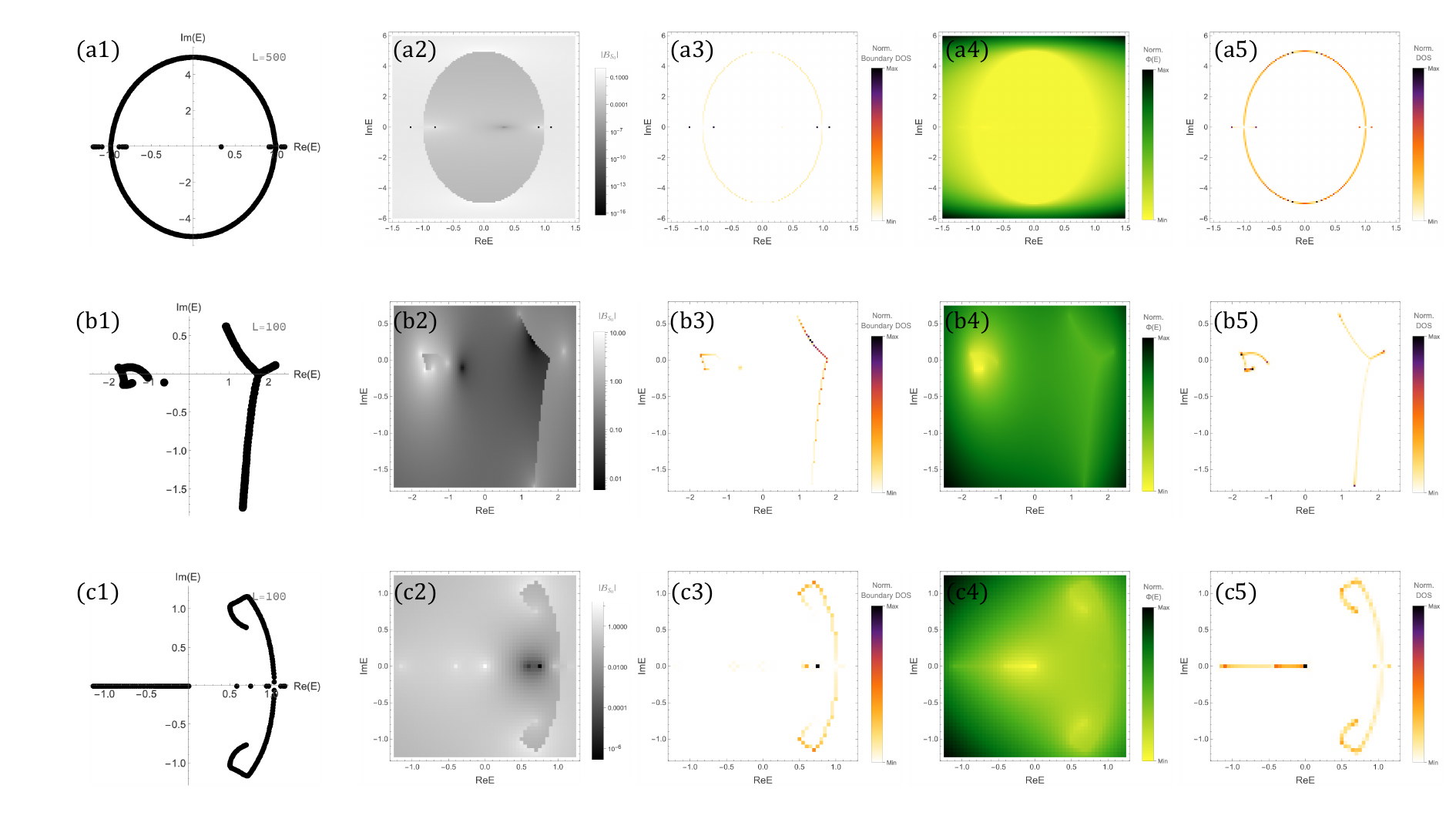}
    \caption{
Zeros of the leading proj-GF determinant and bulk DOS in three non-Hermitian chains.
From left to right, the columns give the finite-chain OBC spectrum,
$|\mathcal B_{S_0}|$, the normalized boundary DOS $\rho_{\mathcal B}(E)$
[Eq.~\eqref{eq:app_boundary_weight_density}], and the normalized spectral
potential and DOS in the TDL.
Row (a) shows Eq.~\eqref{eq:main_topo_model} in a basis related by a
constant orbital rotation, with $L=500$ and an isolated double prefactor zero at
$E_0=1/3$.  Rows (b),(c) use Eqs.~\eqref{eq:app_fig8_modelII} and
\eqref{eq:app_fig8_modelIII}, respectively, with $L=100$.
In (a2), (a3), and (a5), the real-axis arcs end at double
characteristic roots, with $\beta=+1$ at $E=-1.2,-0.8$ and $\beta=-1$
at $E=0.9,1.1$.
The normalized intensities allow only qualitative comparison.
}
\label{fig:boundary-coefficient-charge}
\end{figure*}

The two densities describe different aspects of the spectrum.
The support of the bulk DOS, $(2\pi)^{-1}\nabla_E^2\Phi_\infty$, gives the
limiting bulk spectrum. The density $\rho_{\mathcal B}$ counts isolated zeros
of the leading-order boundary prefactor $\mathcal B_{S_0}$ in the region defined
above.  Figure~\ref{fig:boundary-coefficient-charge}
compares the finite spectra and the corresponding maps for three
representative Bloch Hamiltonians.  Where $\mathcal B_{S_0}(E)$ is analytic, isolated spectral points can be
compared with its zeros.
The normalized map intensities do not give quantitative zero counts.  Those follow from the local analytic prefactor and the finite determinant.
In particular, curves produced by changing the selected subset should
not be interpreted as an edge-state DOS.
Rows (a)--(c) correspond to Models I--III, respectively.
Model I is related to Eq.~\eqref{eq:main_topo_model} by the constant
orbital rotation $\exp(i\pi\sigma_x/4)$, which replaces $\sigma_z$
by $\sigma_y$.  This basis change preserves $D_L(E)$ and the prefactors
$\mathcal B_S(E)$, so row (a) uses the same spectral
problem and isolated energy $E_0=1/3$ in the TDL.
In the hopping convention of Eq.~\eqref{eq:bloch_h}, Model II in row (b)
has the matrices
\begin{equation}
\begin{aligned}
a_{-1}&=
\begin{pmatrix}
\tfrac{37}{50}-\tfrac{13i}{100}&-\tfrac{79}{100}-\tfrac{21i}{25}\\
-\tfrac{43}{100}-\tfrac{2i}{25}&\tfrac{1}{100}+\tfrac{3i}{5}
\end{pmatrix},\\
a_0&=
\begin{pmatrix}
-\tfrac{9}{50}+\tfrac{8i}{25}&-\tfrac{11}{25}-\tfrac{21i}{25}\\
-\tfrac{33}{100}+\tfrac{7i}{10}&\tfrac{21}{100}-\tfrac{37i}{50}
\end{pmatrix},\\
a_1&=
\begin{pmatrix}
\tfrac{51}{100}+\tfrac{2i}{5}&-\tfrac{43}{50}+\tfrac{2i}{5}\\
-\tfrac{11}{25}+\tfrac{19i}{50}&-\tfrac{43}{50}-\tfrac{3i}{100}
\end{pmatrix}.
\end{aligned}
\label{eq:app_fig8_modelII}
\end{equation}
Model III in row (c) has three orbitals and the matrices
\begin{equation}
\begin{aligned}
a_{-1}&=
\begin{pmatrix}
0&\tfrac{4}{25}+\tfrac{3i}{8}&-\tfrac{3i}{8}\\
-\tfrac{4}{25}-\tfrac{3i}{8}&0&-\tfrac25\\
\tfrac{3i}{8}&-\tfrac25&0
\end{pmatrix},\\
a_0&=
\begin{pmatrix}
1&-\tfrac{17}{50}&-\tfrac12\\
\tfrac{17}{50}&0&-\tfrac25\\
\tfrac12&-\tfrac25&0
\end{pmatrix},\\
a_1&=
\begin{pmatrix}
0&\tfrac{4}{25}-\tfrac{3i}{8}&\tfrac{3i}{8}\\
-\tfrac{4}{25}+\tfrac{3i}{8}&0&-\tfrac25\\
-\tfrac{3i}{8}&-\tfrac25&0
\end{pmatrix}.
\end{aligned}
\label{eq:app_fig8_modelIII}
\end{equation}
The finite-chain spectra use $L=500$ for Model I and $L=100$
for Models II and III.
Although Green's-function methods can encode topology in other
settings \cite{EssinGurarie2011Green,Slager2015,Zirnstein2021Green,Peng2017BoundaryGreen}, integrating $\rho_{\mathcal B}$ over a disk here counts the enclosed
zeros of $\mathcal B_{S_0}$ when that prefactor is analytic and
nonzero on the circle.

Under the condition $|\Lambda_S/\Lambda_{S_0}|\leq\rho<1$ of Sec.~\ref{sec:edge-criterion}, the
multiplicity of an isolated prefactor zero counts the finite-chain
eigenvalues that approach it.

\subsection{Identifying the two edge states}
\label{app:double-zero}

For an explicit example of a leading-order prefactor zero (Sec.~\ref{sec:edge-criterion}), return to the
two-band model of Eq.~\eqref{eq:main_topo_model}.  In hopping-matrix form it has
\begin{equation}
\begin{aligned}
a_{-1}&=-\frac12\mathbb I-\frac3{40}\sigma_x-\frac52\sigma_z,\\
a_0&=-\frac1{20}\sigma_x,\\
a_1&=-\frac12\mathbb I-\frac3{40}\sigma_x+\frac52\sigma_z.
\end{aligned}
\label{eq:sm_topo_blocks}
\end{equation}
Both longest-range hopping matrices are invertible, with
$\det a_{-1}=\det a_1=-9609/1600=-6.005625$.
Thus $\mathcal M=2$, $\mathcal P=\mathcal Q=1$, and all
$\binom42=6$ terms enter the exact root-subset expansion of $D_L(E)$ in Eq.~\eqref{eq:expansion}.

We evaluate the leading proj-GF determinant $\mathcal B_{S_0}(E)$ near its
zero at $E_0=1/3$.  The
four roots, ordered by magnitude, are
\begin{equation}
\begin{aligned}
\beta_1(E_0)&\simeq 0.76523978, & \beta_2(E_0)&\simeq-0.87530132,\\
\beta_3(E_0)&\simeq-1.14246372, & \beta_4(E_0)&\simeq 1.30677995.
\end{aligned}
\label{eq:sm_topo_roots}
\end{equation}
The subset $S_0=\{1,2\}$ has the largest $|\Lambda_S|$.
Evaluation with Eq.~\eqref{eq:main-boundary-coefficient} gives
\begin{equation}
\mathcal B_{S_0}(E_0)=0,
\qquad
\partial_E\mathcal B_{S_0}(E_0)=0,
\qquad
\partial_E^2\mathcal B_{S_0}(E_0)\neq0,
\label{eq:sm_topo_double_zero}
\end{equation}
so $E_0$ is a second-order prefactor zero.  In the product $\mathcal B_{S_0}=\det\mathcal L_{S_0}\det R_{S_0}$, each
determinant has a simple zero at $E_0$.

To identify the two boundary contributions separately, use the transpose
symmetry $h(\beta)^\mathsf T=h(\beta)$ and choose
\begin{equation}
u_s=
\begin{pmatrix}
d_x(\beta_s)\\
E-d_0(\beta_s)-d_z(\beta_s)
\end{pmatrix}.
\label{eq:app_topo_gauge}
\end{equation}
For $\mathcal P=1$, Eq.~\eqref{eq:app_trace_frames} shows that
$R_{S_0}$ is obtained from $\mathcal{L}_{S_0}^{\mathsf T}$ by multiplying row
$s$ by
$\beta_s^{-1}/\{u_s^{\mathsf T}
[\partial_\beta(E-h)]_{\beta_s}u_s\}$, for $s=1,2$.
Both row multipliers are finite and nonzero at $E_0$.  With $u_s$ chosen as in Eq.~\eqref{eq:app_topo_gauge}, direct evaluation gives
$\det \mathcal{L}_{S_0}(E_0)=0$ and
$\partial_E\det \mathcal{L}_{S_0}|_{E_0}\simeq-0.616978\neq0$.
Thus $\det \mathcal L_{S_0}$ and $\det R_{S_0}$ each have a simple zero,
giving a double zero of their product $\mathcal B_{S_0}$.  Equation~\eqref{eq:app_dual_minor_identity} then gives a simple zero
of $\det\mathcal R_{S_0^c}$ at the same energy as $\det\mathcal L_{S_0}$.  In addition,
\begin{equation}
h(\beta^{-1})
=\sigma_xh(\beta)\sigma_x,
\label{eq:app_topo_reflection}
\end{equation}
which exchanges the left and right boundary solutions associated with
$\det\mathcal L_{S_0}=0$ and $\det\mathcal R_{S_0^c}=0$, respectively.
Since $|\beta_1|,|\beta_2|<1$ at $E_0$, the combination satisfying the left boundary condition decays away from the left boundary, and reflection gives the
right-boundary solution.

At $E_0$, the subset $S_1=\{1,3\}$ has the largest $|\Lambda_S|$ among $S\ne S_0$,
with $|\Lambda_{S_1}/\Lambda_{S_0}|=|\beta_2/\beta_3|\simeq0.766$.
Its prefactor remains nonzero at $E_0$, with $|\mathcal B_{S_1}(E_0)|\simeq0.0414$.
Near $E_0$ and at large $L$, the largest subleading term in $D_L/\Lambda_{S_0}^{L+1}$ is
$\mathcal B_{S_1}(\Lambda_{S_1}/\Lambda_{S_0})^{L+1}$.
At either edge-state energy, $\mathcal B_{S_0}$ cancels this correction to leading
order. Its quadratic zero then fixes how fast both energies approach $E_0$.

\begin{table*}[!tbp]
\caption{Finite-length phenomena that the thermodynamic limit (TDL) does not describe.
The third column gives a concrete measure from the examples of this work, and the last column
names the origin of each phenomenon in the root-subset expansion, Eq.~\eqref{eq:expansion}.
The leading-order prefactor $\mathcal B_{S_0}$ belongs to the term with the largest $|\Lambda_S|$. Here $L^\ast$
is the equal-magnitude length for the two competing terms, $\kappa$ is the coupling between
orbital blocks, and $d$ is the number of orbital directions missing at a boundary.}
\label{tab:phenomena}
\setlength{\tabcolsep}{5pt}
\setlength{\tabw}{\dimexpr\textwidth-6\tabcolsep\relax}
\begin{tabular}{@{}p{0.18\tabw}p{0.17\tabw}p{0.37\tabw}p{0.28\tabw}@{}}
\toprule
Phenomenon & TDL & Finite chains & Origin in the expansion\tabularnewline
\midrule
Delayed convergence, as in the critical NHSE~\cite{li2020critical,yokomizo2021scaling,qin2023universal}
 & non-Bloch bands, with no length scale
 & in the coupled HN chain at $\delta=10^{-3}$ and $E_1$, $T_{S_0}$ first dominates at $L=51$.  At $L=150$ the spectral potential is still about $0.1$ below its TDL value [Fig.~\ref{fig:fig2}(g),(h)]
 & the leading-order prefactor scales as $|\kappa|^{2d}$ and the difference of propagation rates tends to $\Delta_\Lambda>0$, giving a slope $2d/\Delta_\Lambda$ for $L^\ast$ versus $\log(1/|\kappa|)$ [Eq.~\eqref{eq:main-structural-delay}]\tabularnewline
Growth along a watershed (this work)
 & ---
 & the loop grows along contours of equal crossover length for $L=40$--$100$ (Sec.~\ref{sec:delayed-selection})
 & spectral watershed, where two or more terms tie for the largest magnitude (Sec.~\ref{sec:hull-control})\tabularnewline
Spectral breathing (this work)
 & \mbox{$\max|\operatorname{Im}E|=0.163$}
 & three-band chain: $\max|\operatorname{Im}E|=0.158$ at $L=24$, $0.074$ near $L=84$, and $0.103$ at $L=148$ (Sec.~\ref{sec:breathing})
 & the competing terms change at a junction of the watershed\tabularnewline
Edge levels approaching a spectral sink (this work)
 & isolated energy $E_0=1/3$
 & the two edge-state energies approach $E_0$ exponentially. For the branch below $E_0$, the fitted decay rate is $0.131$ (predicted $0.133$) [Fig.~\ref{fig:figTopo}(b),(c)]
 & cancellation between the $S_1$ term and the leading term near the double zero of $\mathcal B_{S_0}$ at $E_0$\tabularnewline
Size-dependent flux winding (this work)
 & ---
 & at the reference energy in Fig.~\ref{fig:figTopo}(d), the winding changes from zero at $L=33$ to one at $L=34$
 & over one flux cycle, $0\leq\varphi\leq\pi$, the phase of $\det[E_{\rm ref}-H_L(\varphi)]$ gains an extra $2\pi$ [Eq.~\eqref{eq:winding}]\tabularnewline
Edge-state endocytosis~\cite{Yuan2026Endocytosis}
 & no edge state
 & an isolated state at short lengths is absorbed into the bulk
 & zero of a subleading prefactor\tabularnewline
\bottomrule
\end{tabular}
\end{table*}

\subsection{Counting converging finite-chain eigenvalues}
\label{app:edge-zero-counting}

To count the finite-chain eigenvalues approaching the double zero
$\mathcal B_{S_0}(E_0)=0$, choose a sufficiently small closed disk around $E_0$ on which the roots $\beta_j(E)$ can be chosen analytically and $|\Lambda_S/\Lambda_{S_0}|\leq\rho<1$ for every
$S\ne S_0$.
The difference between $D_L/\Lambda_{S_0}^{L+\mathcal P}$ and
$\mathcal B_{S_0}$ obeys a uniform bound on this disk:
\begin{equation}
\left|\frac{D_L(E)}{\Lambda_{S_0}(E)^{L+\mathcal P}}
-\mathcal B_{S_0}(E)\right|\leq C\rho^L,
\label{eq:sm_topo_bound}
\end{equation}
with $C>0$ independent of $L$.
Choose a smaller circle $\Gamma$ in the energy plane enclosing $E_0$ but no
other zero of $\mathcal B_{S_0}$.  For sufficiently large $L$,
the left-hand side of Eq.~\eqref{eq:sm_topo_bound} is smaller than
$|\mathcal B_{S_0}|$ on $\Gamma$.  Rouch\'e's theorem therefore
preserves the enclosed zero count.  The power $\Lambda_{S_0}^{L+\mathcal P}$ is analytic
and nonzero on the disk, so the normalized and full determinants have the
same zeros.  Hence
\begin{equation}
\frac{1}{2\pi i}\oint_\Gamma d\log D_L(E)
=
\frac{1}{2\pi i}\oint_\Gamma
d\log\mathcal B_{S_0}(E)
=2.
\label{eq:sm_topo_zero_count}
\end{equation}
The two finite-chain eigenvalues inside $\Gamma$ converge to $E_0$.
For either eigenvalue $E_{0,L}$, the double zero implies
\begin{equation}
|E_{0,L}-E_0|=\mathcal{O}(\rho^{L/2}),
\qquad
|\mathcal B_{S_0}(E_{0,L})|=\mathcal{O}(\rho^L).
\label{eq:sm_topo_convergence}
\end{equation}
Figure~\ref{fig:figTopo}(b) shows the two levels approaching $E_0$, and
panel (c) follows the real branch $E_{0,L}<E_0$.
This argument counts zeros of the finite-chain determinant $D_L(E)$. The zeros
of $\det\mathcal L_{S_0}$ and $\det\mathcal R_{S_0^c}$ identify the two
boundary solutions.

The zero count does not by itself establish topological protection, which
requires additional structure~\cite{kunst2018biorthogonal,Herviou2019SVD,Bergholtz2021Exceptional,Sirker2026Toeplitz,Hou2022TwoBand}.  In
nearest-neighbor two-band models, Zhong \emph{et al.} count edge states
using a winding number defined by the bulk eigenvector degeneracies at
complex wavevectors \cite{zhong2025topological}.  This winding number has been measured
in an asymmetric acoustic lattice~\cite{Qiu2026GapClosingFree}.  The direction of a
two-component eigenvector is specified locally by one component ratio.
For $\mathcal M$ orbitals, it takes $\mathcal M-1$ such ratios to specify
a point of $\mathbb{CP}^{\mathcal M-1}$, so a winding number built from a
single ratio does not carry over directly to $\mathcal M>2$.  Jia \emph{et al.} identify gapless chains
whose boundary states are protected by nonisolated singularities on
exceptional surfaces \cite{jia2025unconventional}.

\subsection{Computing the flux winding and checking the point gap}
\label{app:flux-evaluation}

The zero-counting argument concerns the spectrum at fixed couplings.
The flux winding $\nu_L(E_{\rm ref})$ follows $\det[E_{\rm ref}-H_L(\varphi)]$
as the synthetic flux $\varphi$ varies.  To evaluate it, multiply every
$\sigma_x$ term in
Eq.~\eqref{eq:sm_topo_blocks} by $e^{i\varphi}$ and form the corresponding
finite OBC matrix $H_L(\varphi)$.  The family obeys
$H_L(\varphi+\pi)=(\mathbb I_L\otimes\sigma_z)
H_L(\varphi)(\mathbb I_L\otimes\sigma_z)^{-1}$.
Moreover, $\det a_{\pm1}(\varphi)
=-6-(9/1600)e^{2i\varphi}\neq0$, so the regularity condition~\eqref{eq:sm_regular} holds
around the entire cycle.  The direct finite determinant and the
full six-term subset sum give the same winding, with continuation of the
assembled sum at root degeneracies.
Equation~\eqref{eq:winding} defines $\nu_L(E_{\rm ref})$ over one determinant
cycle, $0\leq\varphi\leq\pi$.

At the reference energy in Fig.~\ref{fig:figTopo}(d), dividing the phase change of
$\det[E_{\rm ref}-H_L(\varphi)]$ over one cycle by $2\pi$ gives
\begin{equation}
\nu_L=
\begin{cases}
0,&20\leq L\leq33,\\
1,&34\leq L\leq45,
\end{cases}
\label{eq:sm_topo_winding_result}
\end{equation}
over the range shown in Fig.~\ref{fig:figTopo}(d).

To determine whether the point gap stays open throughout the cycle,
order the basis by orbital and write the blocks of $H_L(0)$ as
$H_L^{ab}$, $a,b=1,2$.  Varying $\varphi$ leaves the diagonal blocks fixed and multiplies both off-diagonal blocks by $e^{i\varphi}$.
The matrices $E_{\rm ref}-H_L^{11}$ and
$E_{\rm ref}-H_L^{22}$ are invertible at the chosen reference energy.
Their determinants are independent of $\varphi$ and nonzero, so only
the remaining factor can close the point gap or contribute to the winding.
The Schur identity gives this factor as
\begin{equation}
\begin{aligned}
\det\bigl[\mathbb I_L-e^{2i\varphi}
&(E_{\rm ref}-H_L^{22})^{-1}H_L^{21}\\
&\times(E_{\rm ref}-H_L^{11})^{-1}H_L^{12}\bigr].
\end{aligned}
\label{eq:app_flux_block_check}
\end{equation}
As $\varphi$ runs from zero to $\pi$, $e^{2i\varphi}$
traverses the unit circle once.  The argument principle therefore gives
$\nu_L$ as the number of eigenvalues of the matrix multiplying
$e^{2i\varphi}$ whose magnitudes exceed one.  No eigenvalue lies on the
unit circle at the integer lengths $20\leq L\leq45$, verifying the
point gap over the entire cycle.  At $L=33$ all eigenvalues lie inside
the unit circle.  At $L=34$ one lies outside, giving the change from
$\nu_L=0$ to $\nu_L=1$ in Fig.~\ref{fig:figTopo}(d).

\section{Finite-length phenomena beyond the thermodynamic limit}
\label{app:phenomena}

Table~\ref{tab:phenomena} collects the finite-length phenomena discussed in the main text,
together with the corresponding TDL prediction, a concrete measure from the examples of this
work, and the part of the root-subset expansion that produces each of them.

\bibliography{ref}

\end{document}